\documentclass[12pt]{article}
\usepackage{mathtools}
\usepackage[margin=1in]{geometry}
\usepackage{setspace}
\usepackage{enumitem}
\usepackage{float}
\usepackage{amsmath}
\usepackage{amsfonts}
\usepackage[none]{hyphenat}
\usepackage{amssymb}
\usepackage{latexsym}
\usepackage{graphicx}
\usepackage[english]{babel}
\usepackage{cite}
\usepackage{tocloft}
\usepackage{tikz}
\usepackage{hyperref}
\hypersetup{
    colorlinks=true,
    linkcolor=blue, 
    citecolor=orange, 
    urlcolor=teal   
}
\addto\captionsenglish{
  \renewcommand{\contentsname}%
    {Contents}%
    \vspace{-1.3em}
}
\begin{document}
\hypersetup{pageanchor=false}
\input epsf

\def\p{\partial}
\def\h{{1\over 2}}
\def\be{\begin{equation}}
\def\bea{\begin{eqnarray}}
\def\ee{\end{equation}}
\def\eea{\end{eqnarray}}
\def\d{\partial}
\def\la{\lambda}
\def\eps{\epsilon}
\def\bb{\bigskip}
\def\mm{\medskip}
\newcommand{\dm}{\begin{displaymath}}
\newcommand{\edm}{\end{displaymath}}
\renewcommand{\b}{\tilde{B}}
\newcommand{\gm}{\Gamma}
\newcommand{\ac}[2]{\ensuremath{\{ #1, #2 \}}}
\renewcommand{\ell}{l}
\newcommand{\z}{\ell}
\newcommand{\newsection}[1]{\section{#1} \setcounter{equation}{0}}
\def\bb{$\bullet$}
\def\Qbar{{\bar Q}_1}
\def\QPbar{{\bar Q}_p}

\def\q{\quad}

\def\bn{B_\circ}

\let\a=\alpha \let\b=\beta \let\g=\gamma \let\d=\delta \let\e=\epsilon
\let\c=\chi \let\th=\theta  \let\k=\kappa
\let\l=\lambda \let\m=\mu \let\n=\nu \let\x=\xi \let\r=\rho
\let\s=\sigma \let\t=\tau
\let\vp=\varphi \let\vep=\varepsilon
\let\w=\omega      \let\G=\Gamma \let\D=\Delta \let\Th=\Theta
                     \let\P=\Pi \let\S=\Sigma

\def\h{{1\over 2}}
\def\t{\tilde}
\def\r{\rightarrow}
\def\nn{\nonumber\\}
\let\bm=\bibitem
\def\Kt{{\tilde K}}
\def\b{\bigskip}
\def\m{\medskip}

\let\p=\partial

\newcommand\blfootnote[1]{%
  \begingroup
  \renewcommand\thefootnote{}\footnote{#1}%
  \addtocounter{footnote}{-1}%
  \endgroup
}

\numberwithin{equation}{section}

\newcounter{daggerfootnote}
\newcommand*{\daggerfootnote}[1]{%
    \setcounter{daggerfootnote}{\value{footnote}}%
    \renewcommand*{\thefootnote}{\fnsymbol{footnote}}%
    \footnote[2]{#1}%
    \setcounter{footnote}{\value{daggerfootnote}}%
    \renewcommand*{\thefootnote}{\arabic{footnote}}%
    }

\begin{flushright}
\end{flushright}
\vspace{20mm}
\begin{center}
{\LARGE  The chaotic metric near an extremely compact object}

\vspace{18mm}
{\bf Shokoufe Faraji$^{a,c}$ and Samir D. Mathur$^{b,c}$ }

\vspace{8mm}

${}^a$ Department of Physics and Astronomy

University of Waterloo

Waterloo,
ON N2L 3G1, Canada

email: s3faraji@uwaterloo.ca

\b

${}^b$ Department of Physics

 The Ohio State University
 
Columbus,
OH 43210, USA

email: mathur.16@osu.edu

\b

${}^c$ Perimeter Institute for Theoretical Physics

Waterloo, 
ON N2L 2Y5, Canada

\b

\vspace{4mm}
 \end{center}
\vspace{10mm}
\thispagestyle{empty}
\begin{abstract}

We consider the metric outside an exotic compact object (ECO) which has a very high redshift at its surface. Far from the ECO surface, the multipole moments of the ECO are described by linear perturbations to the Schwarzschild geometry.  We argue that as we approach the ECO surface, the nonlinearity of the vacuum Einstein equations gives rise to a chaotic metric analogous to the BKL oscillations which have been conjectured for cosmology near the big bang.  An important difference from the cosmological case is that some of the potential walls in the `cosmic billiards' change sign to become `cliffs'.  The  radial evolution towards the ECO surface eventually reaches such a cliff, and results in runaway behavior with the metric in some directions squeezing to zero and in other directions expanding to infinity.    In string theory black hole microstates are expected to be very compact `fuzzballs'. We investigate how stringy effects arise when a compact direction squeezes to small radius. This BKL-type radial evolution suggests a general picture of how the metric will behave as we approach a generic fuzzball.

\end{abstract}
\vskip 1.0 true in



\newpage
\setcounter{page}{1}
\hypersetup{pageanchor=true}

\tableofcontents
 
 \section{Introduction}
 
 The classical Schwarzschild black hole in $d+1$ spacetime dimensions is described by the metric
 \be
 ds^2=-\left (1-\left ( {r_0\over r}\right)^{d-2} \right ) dt^2 + {dr^2\over 1-\left ( {r_0\over r}\right)^{d-2}}+r^2d\Omega_{d-1}^2
 \label{one}
 \ee
This geometry has a horizon at $r=r_0$, across which the geometry admits a smooth extension.

But semiclassical physics around such a background leads to Hawking's  `black hole information paradox' \cite{Hawking:1975vcx},  an argument that has now been made rigorous using results from quantum information theory \cite{Mathur:2009hf}. For this and other reasons, many people have proposed that the traditional structure (\ref{one}) be replaced by an `Exotic Compact Object' (ECO) \cite{Cardoso:2019rvt, Carballo-Rubio:2018bmu, DeLaurentisPani:2025}. In string theory one finds that black hole microstates are {\it fuzzballs}: horizon-sized quantum objects with no horizon \cite{Mathur:1997wb, Lunin:2001jy, Kanitscheider:2007wq, Lunin:2002iz, Mathur:2005zp, Bena:2017xbt, 2022arXiv220413113B, 2024arXiv241209495M}. 

Indirect arguments based on the entropy of the hole  suggest that the surface of a generic fuzzball will be a very small proper distance $s$ outside the horizon radius $r_0$ of  the classical hole \cite{Guo:2017jmi}.  We will be interested in such `extremely compact' ECOs.  This extreme compactness can be described by the requirement that the redshift at the ECO surface is
\be
z_s\gg 1
\label{onep}
\ee
Our goal is to explore the generic features of such extremely compact ECOs.  In \cite{Mathur:2023uoe, Mathur:2024mvo} it was argued that for an ECO of mass $M$, if
\be
s\ll\left ( {M\over m_p}\right ) ^{2\over (d-2)(d+1)}\l_p
\label{two}
\ee
then the thermodynamic properties of the ECO -- temperature, entropy and radiation rates -- will have to be approximately equal to the corresponding properties for the semiclassical black hole with geometry (\ref{one}). The approximation gets better the smaller the value of $s$. For fuzzballs we expect $s\sim l_p$, so the thermodynamic behavior  of the fuzzball should agree very closely with the thermodynamical properties of the semiclassical hole.  Weak coupling calculations in string theory indeed suggest that the entropy and radiation rates of bound states reproduce the entropy and radiation rates of the semiclassical hole \cite{StromingerVafa1996, DasMathur1996, MaldacenaStrominger1997}.

\begin{figure}[h]
  \center{   \includegraphics[scale=.2]{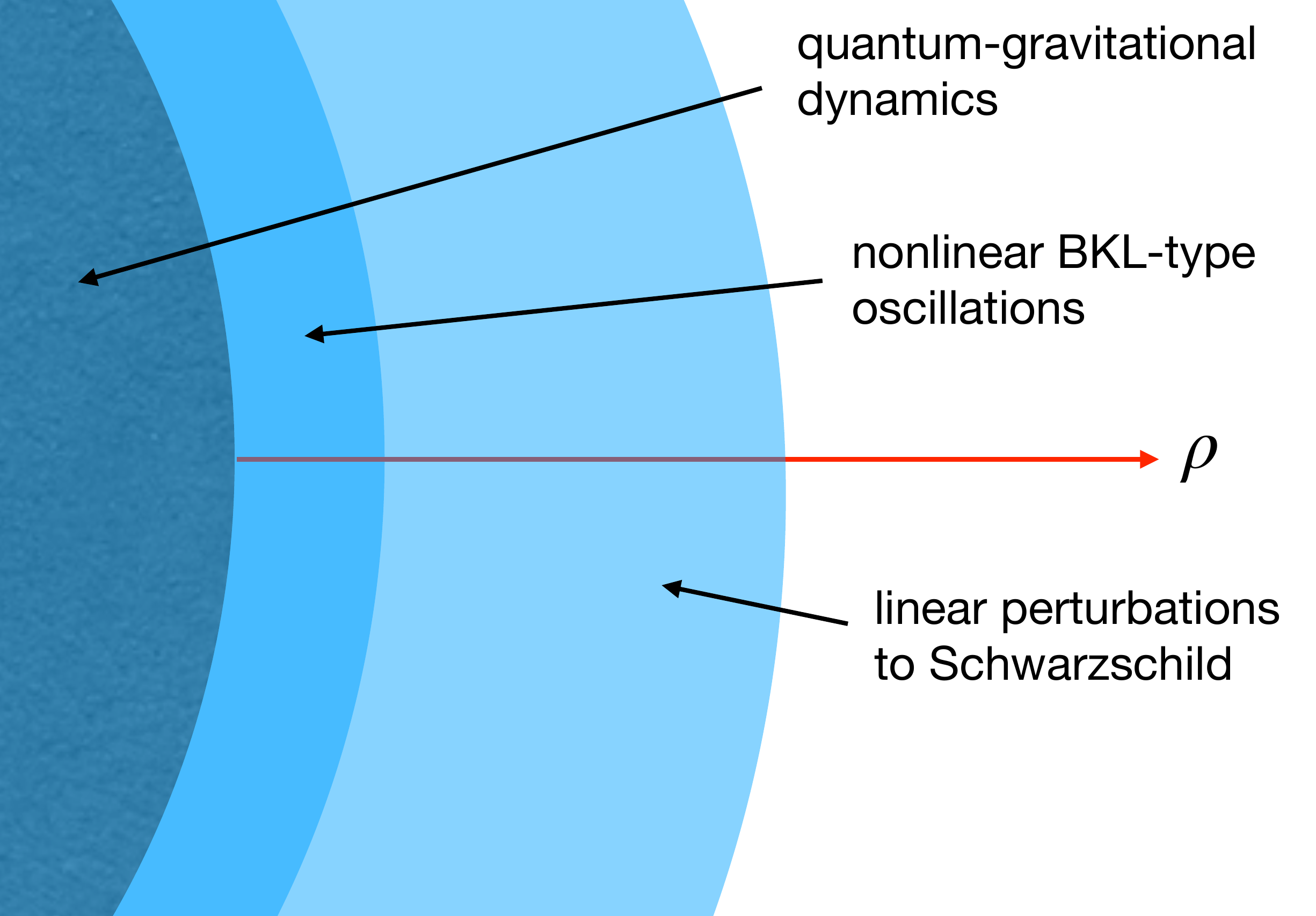}}
  \caption{The conjectured structure  of an ECO. $\rho$ denotes a radial coordinate. Far outside the ECO, the metric is given by small perturbations (\ref{three}) to the Schwarzschild geometry (\ref{one}).  As we approach the ECO, these small perturbations grow linearly for some distance. When the perturbations  reach a sufficiently large strength, they are no longer described by linear equations, and they  interact nonlinearly to produce a region with BKL-type chaos.  Further in, we reach the quantum-gravitational interior of the ECO, which cannot be described by the classical Einstein equations.      
    } \label{fig1}
\end{figure}

We will assume that our ECO has the structure depicted in fig.\ref{fig1}. Inside the radius $r=R_{ECO}$, we assume that some quantum gravitational dynamics stabilizes the ECO against collapse.  (It is  difficult to make very compact ECOs from normal matter because of results like the Buchdahl theorem \cite{Buchdahl1959}.) Far outside the ECO the spacetime is expected to rapidly approach the vacuum geometry (\ref{one}). For a linearized analysis of departures from (\ref{one}), we can expand the supergravity fields  in spherical harmonics
\be
\phi^{(S)}=\sum_{\{ l\}, k} f_{\{ l \}, k}(r) Y_{\{ l\}}(\{ \Omega\}) e^{-i\omega_{\{ l \}, k}\, t}
\label{threeqq}
\ee
where $S$ is the spin of the field, $\{ l\}$ its appropriate spherical harmonics, $\Omega_i$ the angular coordinates on $S^{d-1}$, and $k$ a radial momentum quantum number. We will restrict ourselves to time-independent solutions in this paper; thus we set $\omega=0$ and the moments of the ECO are described by\footnote{Such perturbations were studied, for example,  in \cite{RaposoPaniEmparan2019}.} 
\be
\phi^{(S)}=\sum_{\{ l\}} f_{\{ l \}}(r) Y_{\{ l\}}(\{ \Omega\}) 
\label{three}
\ee

But our interest is in the region closer to the ECO surface, where the departures from (\ref{one}) are expected to be large and  the  linearized multipole (\ref{three}) expansion will fail. We will assume that the vacuum Einstein equations $R_{ab}=0$ continue to hold to a good approximation outside the ECO surface.  In this situation, can we say something about the geometry in this near-surface region as we approach the ECO? 

In this paper we will argue that the geometry close to the ECO surface has a chaotic structure, and that this structure can be studied  by adapting an approach used in cosmology by Belinski-Khalatnikov-Lifshitz (BKL) \cite{BKL1970, Belinskii:1972sg, BKL1982}. BKL were interested in studying the   departures from homogeneity near the big bang. They argued that as $t\r 0$, the time derivatives of the metric become much larger than the space derivatives, so different points on a spatial slice evolve almost independently from each other. At any given spatial point $x$, some directions in the cosmology expand rapidly while others contract, but the rates of change and the corresponding axes vary from point to point along a spatial slice. Further, at any given spatial point $x$, the rates of change and the axes  also change with increasing rapidity as $t\r 0$. These latter changes can be described by a chaotic `cosmic billiards', where the rates of change and the corresponding axes are described by the velocity of a billiard ball bouncing between a set of confining walls \cite{DamourHenneauxNicolai2003, DamourHenneaux2000, DamourHenneaux2001, DamourHenneauxJuliaNicolai2001, HenneauxPerssonSpindel2008, DeClerckHartnollYang2025}. 

For our ECO, we will focus on  metrics that are independent of time $t$. The metric components  can, however,  vary rapidly with the {\it radial} coordinate $r$ near the ECO surface. Thus we will replace the time variations of metric coefficients in the BKL analysis with radial variations for our problem. Following the BKL conjecture in cosmology, we will investigate solutions in which radial derivatives dominate over transverse derivatives, except when particular transverse curvature terms become important. In this approximation, the radial evolution at different angular positions becomes approximately independent. For any given angular direction, we will find that as we approach the ECO surface,  some transverse directions expand, and  other transverse directions  contract. The  rate of change of these transverse metric components,  and the corresponding axes,  vary with increasing rapidity in the radial coordinate as we get closer to the ECO surface, with the variations again being described by a chaotic billiards. But we find an important difference from  the BKL analysis for cosmology.  In the case where the number of spacetime dimensions is larger than $3+1$, some of the reflecting walls of this billiards for radial evolution change sign to become `cliffs'.  When the bouncing trajectory reaches such a cliff, we get a runaway radial evolution where some spatial directions shrink monotonically towards zero size. 

In string theory the spacetime has a total dimension $9+1$. Some of these directions can be compact, and  the above runaway behavior can send the size of a compact direction towards zero. We get stringy effects when a compact circle becomes very small; for example string winding modes around this circle can become very light. Further, monopole - antimonopole pairs can easily form with this circle being the nontrivially fibered direction. These stringy effects are of the kind that arise in the description of  fuzzball microstates. Thus we find  that the classical chaotic  structure just outside the ECO surface joins naturally to the quantum stringy structure expected inside the fuzzball.

BKL-type dynamics with evolution along a spacelike coordinate has previously been investigated in the context of timelike singularities. In particular, it has been noted that some gravitational wall potentials change sign when the spacetime dimension exceeds four. In a different context, BKL-type behavior has been investigated in the interiors of black holes, where the radial coordinate becomes timelike. Our interest here is in the spacelike radial evolution of the metric outside an extremely compact horizonless object, with boundary conditions determined by the multipole moments of the object at large distances.

Before proceeding, we note that there are other contexts where the time evolution of cosmology has been replaced by a radial evolution \cite{ShaghoulianWang2016, Parnovsky1980, Klinger2016,  ParnovskyPiechocki2017, Parnovsky1990, Parnovsky2012, DeClerckHartnollSantos2024, HartnollNeogi2023, FrenkelHartnollKruthoffShi2020, HennigarPatra2026}. In particular, it has been noted that some gravitational wall potentials change sign when the spacetime dimension exceeds four. In many cases these efforts are directed towards studying the situation in interior of the semiclassical hole, as one approaches the singularity. By contrast, our interest will be in studying the geometry just outside the  surface of an ECO, as we approach (from outside) the radius where the horizon would have appeared in the semiclassical hole. 

We also note that the chaos we will find near the ECO surface is different from the chaos  argued for  in \cite{Shenker:2013pqa, Maldacena:2015waa}. In the latter computations,  one looks at the perturbative correction to the eternal AdS black hole geometry by infalling quanta, and observes the large shifts in the trajectories of outgoing null rays near the horizon. This shift maps to a large commutator between corresponding operators in the dual CFT,  which in turn signals chaos in the field theory state. By contrast,  in our case it is the metric itself that varies in a chaotic way near the surface of the ECO, and this metric is not close to the classical black hole geometry (\ref{one}). 

A brief version of the results of this paper was presented in \cite{FarajiMathur2026ECO}.

\subsection{The idea in more detail}

As mentioned above,  we will assume that the geometry outside the ECO surface is well described by the classical Einstein equations in vacuum
\be
R_{ab}=0
\label{four}
\ee
To see the nature of solutions allowed near the ECO surface, we turn to a similar situation in cosmology.  Suppose that there is no matter, so that the field equations are (\ref{four}).  If we assume homogeneity and isotropy, then the only solution is Minkowski space $ds^2=-dt^2+dx_1^2+dx_2^2+dx_3^2$. But if we relax the requirement of isotropy, we find the Kasner solutions 
\be
ds^2=-dt^2 + t^{2p_x} dx^2 + t^{2p_y} dy^2+t^{2 p_z} dz^2
\label{five}
\ee
where $p_x, p_y, p_z$ are constants satisfying
\be
p_x+p_y+p_z=1, ~~~p_x^2+p_y^2+p_z^2=1
\label{six}
\ee
The conditions (\ref{six})  imply that one of the indices satisfies $p\le 0$ and two satisfy $p\ge 0$.  A direction with $p<0$ expands to infinite size as we approach the big bang, while directions with $p>0$ contract to zero size.

The spatial slices in the geometry (\ref{five}) are homogeneous and flat. If we allow small departures from this flatness, then we encounter the BKL phenomenon.  As some spatial direction expands during an evolution of the type (\ref{five}), the components of curvature involving this direction become large, and (\ref{five}) ceases to be a good approximation.  At this point the evolution meets a `curvature wall', where the  Kasner indices $p_i$ and the corresponding axes $x^i$ suffer a sudden change.    In spacetime dimensions $D\equiv d+1 \le 10$, the reflections from these curvature walls generate a chaotic behavior \cite{DemaretHenneauxSpindel1985}.

In our setting with the ECO, we have the same vacuum equations (\ref{four}) as in the case of cosmology, so we can expect Kasner-type solutions but with  time $t$ in (\ref{five}) being replaced by a radial coordinate $\rho$ that measures radial distance from the ECO surface.  Following the BKL idea in cosmology, we expect that different angular positions $\{ \Omega_i\}$ will have in general different Kasner axes and indices, leading to a large set of vacuum solutions in the immediate vicinity of the ECO surface.

With radial evolution, the  analogue of (\ref{five}) is
\be
ds^2=d\rho^2  - \rho^{2 p_t} dt^2 + \sum_{i=1}^{d-1}\rho^{2p_i} (dx^i)^2 
\label{seven}
\ee
Substituting (\ref{seven}) in the vacuum Einstein equations (\ref{four}) gives the same constraints as in the usual Kasner case (\ref{five})
\be
p_t+\sum_{i=1}^{d-1} p_i =1, ~~~~ p_t^2+\sum_{i=1}^{d-1} p_i^2 =1
\label{eight}
\ee
To see the meaning of these indices $p_i, p_t$, first consider the Schwarzschild solution (\ref{one}). We can describe the near-horizon region using Rindler coordinates.  We define
\be
\t t =  {(d-2) \over 2r_0}\, t, ~~~~\rho =2\left ( {r_0(r-r_0)\over d-2}\right )^\h\,.
\label{nine}
\ee
 The near-horizon geometry then becomes Rindler space
\be
ds^2\approx -\rho^2 d{\t t}^{\,2} + d\rho^2 + dx_1^2+\dots + dx_{d-1}^2\,,
\label{ten}
\ee
with $x_1\dots  x_{d-1}$ describing the tangent space to the angular sphere.  Dropping the tilde on $t$,  we recognize this as a Kasner-type geometry (\ref{seven}) with 
\be
p_t=1, ~~~p_i=0, ~~~i=1\dots d-1
\label{el}
\ee
These indices  satisfy the Kasner constraints (\ref{eight}), as they must since Rindler space is a solution of the vacuum Einstein equations. The Rindler geometry can of course be continued smoothly across the horizon at $\rho=0$, giving the Kruskal geometry of the classical hole. This smoothness will not hold if we consider general values of the Kasner indices satisfying (\ref{eight}). These more general indices can describe the exterior of an ECO, where some other dynamics takes over in the limit $\rho\r 0^+$. 

To see a simple example of these other possible values of the Kasner indices, consider the family of q-metrics that describe   non-spherically symmetric vacuum geometries with vanishing angular momentum \cite{Zipoy:1966,Voorhees:1970,Quevedo:2010ii}
\bea
&&ds^2=-(1-{2M\over r})^{1+q}\, dt^2 \nn
&&+\, {1\over (1-{2M\over r})^q}\left [ \left (1+{M^2\sin^2\theta\over r^2(1-{2M\over r})}\right )^{-q(2+q)}({dr^2\over 1-{2M\over r}}+r^2d\theta^2)+r^2\sin^2\theta d\phi^2\right ]
\label{tw}
\eea
Let us go to a point with fixed $\theta, \phi$ and look at the region $r'\equiv r-2M \ll M$.  Define a new radial variable $\rho$ through $r'\sim  \rho^{2\over q^2+q+1}$. Then the geometry (\ref{tw}) takes the Kasner form (\ref{seven}) with
\be
p_t={q+1\over q^2+q+1}, ~~~p_\theta={q^2+q\over q^2+q+1}, ~~~p_\phi=-{q\over q^2+q+1}
\label{thir}
\ee
Setting $q=0$ recovers the Schwarzschild geometry (\ref{one}) with the Kasner indices (\ref{el}). 

In the metric (\ref{tw}) the Kasner indices are the same in all angular directions (away from $\theta=0, \pi$). But the BKL approach recognizes that such will not be the case in general. As we approach the ECO surface, the radial derivatives will become much larger than derivatives in transverse directions. The radial evolution in different angular directions will decouple, and the Kasner indices and axes will be different at different $\{ \theta, \phi \}$.  In the case of fuzzballs, the large number of resulting solutions will be related  to the large number of microstates of the black hole. 

For a given angular direction $\{ \theta, \phi \}$, radial evolution towards the ECO surface will have  a form that is somewhat similar to the form encountered in cosmology.  While the curvature terms remain small, we will have a  Kasner-type evolution (\ref{seven}). This radial evolution will have some Kasner indices $p_i, p_t$,  and a set of principal axes corresponding to these indices; these axes will lie in the spacetime directions orthogonal to the radial direction $\rho$. This Kasner evolution will carry us to a radial position where the curvature becomes large, and then we find a sharp change in the Kasner indices and axes. The evolution towards smaller $\rho$ then proceeds with these new indices and axes, until we meet another curvature wall, and so on.

As noted above, there is one important difference from the cosmological case. The curvature is captured by certain connection coefficients $C^a_{bc}$, where $a\ne b\ne c$ take values in the directions $x^i , t$ transverse to the radial direction $\rho$. If the spacetime dimensionality is larger than $3+1$, then we can have coefficients $C^a_{bc}$ where none of the $a,b,c$ are timelike. In this situation the curvature wall changes sign to become a `cliff'. \footnote{The existence of this change of sign has also been noted in earlier works with radial-direction BKL evolution.}The Kasner evolution, instead of reflecting to a new Kasner phase, accelerates upon reaching the cliff. Thus a direction which was shrinking continues to shrink even more rapidly than in the Kasner phase, and a direction which was expanding expands even more rapidly than in the Kasner phase. In the billiard ball description of the evolution, the ball bounces off the curvature walls until it reaches such a cliff. In string theory the shrinking direction can be one of the compact directions of the $9+1$ dimensional theory. When such a direction becomes small, we get  stringy effects that take us out of the validity of the classical dynamics (\ref{four}). The region where these stringy effects arise would be considered a region in the interior of the ECO surface. The shrinking of compact directions as we approach the ECO surface agrees well with the structure of fuzzballs which has been found in the black hole microstates  which have been constructed. The compact directions shrink to zero size at various locations  in the fuzzball interior, so that the spacetime is no longer a trivial product of a compact manifold ${\mathcal M}$ with the noncompact directions. Thus the region with nonlinear dynamics indicated in fig.\ref{fig1} acts like an intermediate region which interpolates  between the linear region (\ref{three}) which lies farther out and the quantum gravitational region in the fuzzball interior.

\subsection{List of assumptions}

We will be working with a set of assumptions, which we summarize below. It is of course not clear that an ECO in a given theory will have a region where all these assumptions hold. Thus we should regard the computations of this paper as describing an interesting set of (approximate) solutions of Einstein's equations, which may be of interest for ECOs in some theories of quantum gravity. The assumptions are the following:

\b

(1) We assume that the physics in the region of interest is given by the classical vacuum Einstein equations (\ref{four}). Thus we are ignoring semiclassical contributions to the stress tensor arising from the vacuum fluctuations  of quantum fields \cite{Candelas:1980zt}. In \cite{Mathur:2023uoe, Mathur:2024mvo} it was argued that the vacuum energy of quantum fields must cancel (to leading order) against the energy of thermal quanta arising from the temperature of the ECO. Such a cancellation supports the notion that we can assume a vanishing stress tensor $\langle T_{ab} \rangle $ even if we considered semiclassical contributions to $\langle T_{ab}\rangle$.  In any case, we will  not consider semiclassical or thermal effects in this paper, and confine ourselves to the classical Einstein equations with vanishing stress tensor. 

\b

(2) We assume that the ECO has a metric that is time-independent; i.e., the metric coefficients do not  depend on the time coordinate $t$. We {\it do} allow off-diagonal components $g_{it}$ in the metric. Such components give `frame-dragging' near the ECO surface, and if they are large enough, they can give rise to ergoregion type instabilities in the classical metric. Such ergoregion instabilities have been noted in time-independent metrics describing simple examples of fuzzballs \cite{ChowdhuryMathur2008a, ChowdhuryMathur2008b, ChowdhuryMathur2009, ChakrabartyTurtonVirmani2015}. The presence of an instability implies that if the metric is given  a slight disturbance, then it will  cease to be time-independent. We will ignore such possibilities, and stay with our assumption that the metric does not depend on $t$. 

\b

(3) Far outside the ECO surface,  the metric perturbations must take the linear form (\ref{three}). We are interested in the region near the ECO where these perturbations become nonlinear and start interacting with each other. This nonlinear region will exist only close to the ECO surface. On the other hand, the classical dynamics (\ref{four}) which we are assuming will cease to hold {\it inside} the ECO surface. Thus the region with BKL oscillations will be a narrow band in the radial coordinate (termed the BKL region  in fig.\ref{fig1}). . We assume that this band is wide enough to allow several BKL oscillations. Note that if the ECO was exactly spherically symmetric, then the linear perturbations (\ref{three}) will be zero, and there will be no nonlinear BKL oscillations either. Thus we start with the assumption that the ECO has some nonvanishing multipole moments (\ref{three}). For any given strength of these moments, we will have a significant band of BKL oscillations if the ECO is  compact enough; i.e. , the proper distance $s_{ECO}$  is sufficiently small so that we have several BKL oscillations before we enter the quantum gravitational interior of the ECO. We will assume that such is the case; this is certainly plausible for fuzzballs where $s_{ECO}\sim l_p$.

\b

It will be interesting to explore the semiclassical effects noted in (1), and the instabilities noted in (2). It will also be useful in any given model of the ECO to estimate the size of the band which has the nonlinear BKL oscillations. We will not consider these issues in this paper; we hope to return to them elsewhere.

\subsection{Outline of the paper and results}

We will proceed in the following steps:

\b

(a) In section\,\ref{sec2} we review the standard BKL formulation. We obtain the equations of motion in synchronous gauge and perform an Iwasawa decomposition of the spatial metric. We describe the standard Kasner solutions for the case of vanishing spatial curvature. We describe  the reflection off curvature walls and the reflection off symmetry walls.

\b

(b) In section\,\ref{sec3} we find the equations that describe BKL-type behavior in the radial evolution near the surface of an ECO.  We need to introduce a variable $\eta_a=\pm1$ to keep track of which of the variables in the transverse space are spacelike and which is timelike.  The reflection off curvature walls splits into different cases, depending on which variable involved at the reflection  is timelike.  The curvature wall is described by a coefficient $C^a_{bc}$. If one of the indices $a,b,c$ is timelike, then we get a reflection off the curvature wall just as in the case of cosmological BKL. But if the spacetime dimension is larger than 3+1, we can get curvature walls where  $a,b,c$ are all spacelike. In this case  the  potential at the wall changes sign to give  a `cliff', resulting in a runaway solution where the metric diverges in some directions and shrinks to zero in others.  We also look at the analogue of symmetry walls.  At these walls the evolution in the Iwasawa description becomes singular. But this singularity is just a failure of the coordinate chart, and we need to adopt a different  choice of the $\eta_a$ to continue the evolution.  We adopt a convenient notation for passing through this coordinate singularity. 

\b

(c) In section\,\ref{sec4} we set the boundary conditions for our radial evolution. Far outside the ECO, the metric is Schwarzschild, plus linear corrections that describe the multipole moments of the ECO.  In the radial evolution of the metric coefficients, we set the boundary condition that these linear corrections decay at spatial infinity. Following this linear solution inwards sets the initial conditions for the radial evolution in the nonlinear region close to the ECO surface. 

\b

(d) In section\,\ref{sec5} we apply the formalism of section\,\ref{sec4} to get a picture of the BKL-type behavior in the nonlinear region close to the ECO surface. We work out a particular example of these oscillations as an illustration. 

\b

(e) In section\,\ref{secstringy} we look at the stringy effects which arise when a compact direction becomes small. We look at the conditions under which the BKL-type evolution leads to a small compact direction. We conjecture a heuristic picture for generic black hole microstates in string theory. 

\b

(f) Section\,\ref{sec7} is a discussion. We summarize our results,  describe some limitations of such an analysis, and list a few directions for future study.

\section{Review of the BKL conjecture}\label{sec2}

We begin with a review of the standard BKL formalism for cosmology. While the relevant equations are very well described in the standard references, we collect them all here again for the following reason. When the metric coefficients depend on a spacelike variable $\rho$ instead of a timelike variable $t$, there are certain changes of signs in the evolution equations. These signs will be important to us. Thus recalling the standard treatment with evolution in time $t$ will help the reader to identify where these changes of sign take place. 

We will not recall the detailed Hamiltonian form of the effective potential governing metric coefficients; this can be found  for example in  \cite{DamourHenneauxNicolai2003}. Instead, we will illustrate the BKL idea using examples of reflections from symmetry walls and curvature walls. Hopefully this will give a physical understanding of the phenomenon that we wish to describe near the surface of an ECO.

\subsection{The metric and its evolution}

Suppose we wish to solve the vacuum Einstein equations (\ref{four}) for a cosmology. We choose the synchronous gauge
\be
ds^2=-dt^2+h_{ab}(x,t) dx^a dx^b
\label{aonepre}
\ee
The only nonvanishing connection components involving $t$ are
\be
\Gamma^t_{ab}=\h\dot h_{ab},  ~~~\Gamma^a_{tb}=\h h^{ac} \dot h_{cb}
\label{aone}
\ee
where an overdot  describes $\p_t$. The connection components $\Gamma^a_{bc}$ involve only spatial derivatives of the $h_{ab}$.  We find
\be
 R_{tt}={1\over 4}h^{ac}h^{bd} \dot h_{ab} \dot h_{cd}-\h h^{ab} \ddot h_{ab} 
 \label{atwo}
 \ee
 \be
R_{ab}= \h \ddot h_{ab}-\h h^{cd}\dot h_{ac} \dot h_{bd}+{1\over 4}h^{cd}\dot h_{cd} \dot h_{ab}+ \prescript{(d)}{}{R_{ab}}
\label{atwop}
\ee
where ${}^{(d)}R_{ab}$ is  the Ricci tensor of the hypersurface  of constant $t$ and so does not involve any time derivatives.  We have  $\sqrt{-g}=\sqrt{h}$. Integrating by parts and ignoring surface terms, we find the action
\bea
S&=&\int dt L = \int dt d^d x \sqrt{-g} R\nn
& =&\int dt d^d x\sqrt{h} \left [  {1\over 4} h^{ac}\dot h_{cd} h^{db}\dot h_{ba} -  {1\over 4}h^{ab}\dot h_{ab} h^{cd}\dot h_{cd} +\prescript{(d)}{}{R}\right ]\nn
&=&\int dt d^d x \sqrt{h} \left [ {1\over 4} tr[(\hat h^{-1}\dot {\hat h})^2] - {1\over 4}(tr[ \hat h^{-1} \dot {\hat h}])^2+\prescript{(d)}{}{R}\right ]
\label{athree}
\eea
where in the last step we have defined the matrix $\hat h= h_{ab}$.  In addition to the equations that follow from this action by varying $h_{ab}$, we have the constraint equations
\be
G_{tt}=R_{tt}-\h g_{tt} R = -{1\over 8}h^{ac}h^{bd} \dot h_{ab} \dot h_{cd} +{1\over 8}  h^{ab} \dot h_{ab}h^{cd}\dot h_{cd} + \h {}^{(d)}R=0
\label{athreepw}
\ee
\bea
G_{ta}&=&R_{ta}-\h g_{ta} R\nn
&=&\h h^{cd}\dot h_{da,c}   - \h h^{cd} \dot h_{dc,a}   -\h  h^{ce} h^{df} h_{ef,c} \dot h_{da}+ {1\over 4}  h^{cf}h_{fc,d} h^{de}\dot h_{ea}+ {1\over 4} h^{cf}  h_{fd,a} h^{de} \dot h_{ec}=0\nn
\label{athreepw2}
\eea
These relations (\ref{athreepw}),(\ref{athreepw2}) constrain the initial values allowed for $h_{ab} , \dot h_{ab}$ in the evolution found from (\ref{athree}). 

The analysis of these field equations can be done in various ways. One approach is to decompose $h_{ab}$ in Iwasawa form as in \cite{DamourHenneauxNicolai2003}; we will do this below. An alternative is to write $h_{ab}$ using Euler angles similar to the treatment of  angular momentum for  rotating bodies \cite{Belinskii:1971Rotation, Ryan:1972BKL,  Kiefer:2018BKL}.  With the Iwasawa decomposition, we can write the Hamiltonian which follows from the action above, using a convenient choice of the lapse variable.  This Hamiltonian allows one to see that the dominant parts of the curvature terms are all positive; this implies that the velocities $\dot h_{ab}$ encoded in the billiards description suffer reflections from the potential walls.  In our case these curvature terms will not all be  positive; we will get walls as well as cliffs. Partly for this reason, and partly for clarity of understanding, we will not use the Hamiltonian description. Instead, we will look at the dominant curvature terms  one by one in a convenient local choice of variables, and see when we get walls and when we get cliffs.

As mentioned above, we decompose the matrix $\hat h$ in  Iwasawa form
\be
\hat h = N^T A^2 N
\label{afour}
\ee
where $A$ is a diagonal matrix
\be
A={\rm diag} \, \{ e^{\beta_1}, \dots , e^{\beta_d} \}
\label{afive}
\ee
and $N$ is an upper-triangular matrix with its diagonal entries equal to $1$. (Note that our convention for the sign of the $\beta_a$ is opposite to that in \cite{DamourHenneauxNicolai2003}.)  Let $\alpha=\sum_a\beta_a$. Note that
\be
\sqrt{h}=e^{\sum_a\beta_a}=e^\alpha
\label{asix}
\ee
It will be convenient to define $\t \Omega=\dot N N^{-1}$. Then we find 
\be
S=\int dt d^d x \, e^\alpha \left [  \h tr[ A^{-2} {\t \Omega}^T A^2 \t \Omega]+ \sum_a \dot\beta_a^2 -  (\sum_a\dot\beta_a)^2 + {}^{(d)}R\right ]
\label{aseven}
\ee

\subsection{Introducing a logarithmic coordinate $u$}

The BKL oscillations become more and more rapid as we go back in time towards $t\r 0^+$. So it is useful to have a coordinate $u$ that behaves as $\sim \log t$ in this limit. The proper way to do this is to start with the metric containing a lapse function; i.e., in place of (\ref{aonepre}) we would write
\be
ds^2=- {\mathcal N}^2du^2+h_{ab}(x,u) dx^a dx^b  
\label{aonepreq}
\ee
and take ${\mathcal N}^2=h=Exp[2\alpha]$.  We however prefer to use $t$ as our basic variable, since its analogue $\rho$ in the ECO geometry will be a useful physical variable in our analysis. Thus for our purposes we  define a new time coordinate  $u$ through 
\be
dt=e^\alpha du
\label{asevenp}
\ee
Since $\alpha$ depends, in general, on both $t$ and the spatial coordinates $x$, we will then find that the hypersurfaces of constant $t$ will not be the hypersurfaces of constant $u$. This becomes relevant  when we write the action (\ref{aseven}) using the variable $u$.  We denote derivatives with respect to $u$ by a prime. We write $\Omega=N'N^{-1}$.  Then we get
\be
S=\int du d^d x  \left [  \h tr[ A^{-2} \Omega^T A^2 \Omega]+ \sum_a \beta'^2_a -  (\sum_a\beta'_a)^2  + e^{2\alpha}\,  {}^{(d)}R \right ]
\label{aeight}
\ee
but we have to understand  that ${}^{(d)}R$ is the curvature of a constant $t$ surface, not a surface of constant $u$. In what follows we will be using the BKL intuition of focusing close to a spatial point $x$ in the evolution, and the difference between surfaces of constant $t$ and constant $u$ will become ignorable. In the actual examples we will study, we will take the $\beta_a$ to be functions of $t$ alone. Then the surfaces of constant $t$ will be surfaces of constant $u$; in particular,  the term ${}^{(d)}R$  in (\ref{aeight}) can be computed on a surface of constant $u$.

\subsection{The Kasner cosmologies}\label{sec2.1}

To understand the solutions of (\ref{aeight}) (subject to the constraints (\ref{athreepw}), (\ref{athreepw2}), it is useful to start with simple situations and work our way to more complicated ones. We start by looking at the situation where

(a) The $h_{ab}$ are independent of the spatial coordinates $x$. Thus ${}^{(d)}R_{ab}=0$.

(b) We assume that matrix $h_{ab}(t)$ is diagonal. Thus $N$ is the identity.

In this situation the Lagrangian in (\ref{aeight}) becomes (dropping the overall volume element $\int d^d x$)
\be
 L=\sum_a \beta'^2_a -  (\sum_a\beta'_a)^2
 \label{anine}
 \ee
 The equations of motion are
 \be
 \beta''_a - (\sum_b\beta''_b)=0, ~~~a=1, \dots d
 \label{aten}
 \ee
 Adding these equations together gives $\sum_b\beta''_b=\alpha''=0$, with solution
 \be
 \alpha= c_1 u + c_2, ~~~(c_1, c_2 ~{\rm constants})
 \label{ael}
 \ee
 The equation (\ref{aten}) becomes $\beta''_a=0$, which gives
 \be
 \beta_a= v_a u + \beta_{a0}, ~~~\sum_a v_a= c_1, ~~~(v_a, \beta_{a0} ~{\rm constants})
 \label{atw}
 \ee
 The relation (\ref{asevenp}) gives $t={1\over c_1} e^{c_1 u}$ (after a convenient choice of integration constants), which gives
 \be
 e^{\beta_a}=C_a t^{p_a}, ~~~p_a={v_a\over \sum_b v_b}
 \label{athir}
 \ee
 where $C_a$ are constants.  We see that $\sum_a p_a=1$. The constraint (\ref{athreepw}) becomes
 \be
 -{1\over 2}\sum_a \beta'^2_a +\h (\sum_a\beta'_a)^2=0
 \label{afourt}
 \ee
 Using (\ref{athir}) gives 
 \be
 \sum_a p^2_a=(\sum_a p_a)^2 =1
 \label{afift}
 \ee
 Thus we obtain the Kasner cosmologies
 \be
 ds^2=-dt^2 + \sum_{a=1}^d  C_a^2  t^{2 p_a}(dx^a)^2, ~~~~\sum_a p_a=1, ~~~\sum_a p^2_a=1
 \label{asixt}
 \ee

 Note that flat Minkowski spacetime $ds^2=-dT^2+ \sum_a (dX^a)^2$ can be obtained as a special case by writing $T, X^a$ in the Milne universe form
 \be
 T=t \cosh x^1, ~~~X^1=t \sinh x^1, ~~~X^i=x^i, ~~(i=2, \dots, d)
 \label{asevent}
 \ee
 which gives
 \be
 ds^2=-dt^2 + t^2 (dx^1)^2 + \sum_{i=2}^d(dx^i)^2
 \label{aeightt}
 \ee
 This has the Kasner form with $p_1=1, ~p_i=0, ~(i=2, \dots, d)$. 
 
\subsection{The BKL conjecture}

 Let us return to the full action (\ref{aeight}). This action describes the complete dynamics of the vacuum Einstein equations (\ref{four}), so we cannot hope to analyze this action exactly. The BKL conjecture says that in the limit $t\r 0^+$,   the spatial gradients of the metric become ignorable compared to gradients in $t$, for most time intervals of the evolution. Thus  if we accept this conjecture, then we can focus  our attention near one space point $x$, and follow the evolution in a neighborhood of that point. 
 
 It is sometimes argued that the BKL approximation follows from causality. This argument goes as follows. As we go towards $t\r 0^+$, different spatial points are unable to communicate with each other due to the finiteness of the speed of light. Thus the dynamics must become local, and spatial gradients can be ignored compared to time derivatives.
 
As we will now note, such an argument is an oversimplification of the state of affairs. If causality was enough to justify the BKL approximation, then one could have obtained an immediate `proof' of the conjecture.  There is considerable evidence (both analytical and numerical \cite{BergerEtAl1998, Ringstrom2001, BergerIsenbergWeaver2001, Berger2002, UgglaEtAl2003, Garfinkle2004, ReitererTrubowitz2010, AshtekarHendersonSloan2011, Brehm2016, Ringstrom2025}) for the conjecture but there is no rigorous proof of the conjecture so far, to the best of our knowledge. Further, for related situations like Einstein gravity coupled to a scalar field, it has been argued that  one gets a somewhat different behavior:  we get a quiescent singularity in place of increasingly rapid oscillations, though we still get a decoupling of separated spatial regions as we approach the singularity \cite{BelinskiiKhalatnikov1973, AnderssonRendall2001}. 

It is important for us to note that the BKL conjecture is not simply a statement of causality. The reason for this is that  in the next section we will be interested in the case where the time direction is replaced by the spacelike radial direction. Further, the metrics we consider will be time-independent. Our goal will be to argue that as we go towards the surface of the ECO, the radial evolution of the metric decouples between different angular directions. Clearly, causality will not play a role in this situation, since there is no dependence on time anywhere. 
 
To understand the intuition behind the BKL approximation, we proceed as follows:

\b

(a) First, let us review the  action derived above. We have chosen a coordinate system  where the metric is given in the synchronous gauge (\ref{aonepre}). We have written the matrix $h_{ab}$ in the Iwasawa form (\ref{afour}). The Einstein action then takes the form (\ref{aeight}). So far there is no approximation involved, as long as we allow the $\beta_a$ and the entries of the matrix $N$ to depend on both the time $t$ and the space coordinates $x$.

\b

(b) Suppose that we can assume that the last term $ {}^{(d)}R$ in (\ref{aeight}) can be ignored. Then we see that the other terms involve time derivatives, but no space derivatives. Thus in this approximation we get an independent evolution at each space point $x$. This evolution is just the Kasner one described in sec\,\ref{sec2.1}, with the principal axes rotated by an amount encoded in the matrix $N$. This change of axis gives rise to `symmetry walls' in the evolution, but  these are just kinematic artifacts of the axes being different from the principal ones, and do not involve any spatial gradients of the metric components. Away from these symmetry walls, the evolution of the $\beta_a$ will be just linear in the variable $u$; i.e., $\beta''_a=0$.

\b

(c) Now consider the curvature term $ {}^{(d)}R$ in (\ref{aeight}).  This involves spatial derivatives but not time derivatives.  When we will derive the equations following from the action (\ref{aeight}), we will find that these curvature terms affect the evolution of the $\beta_f$ in the form
\be
\beta''_f\sim e^{2\beta_a-2\beta_b-2\beta_c+2\alpha}~\times~(slow) , ~~~a\ne b\ne c
\label{qwone}
\ee
where `slow' stands for terms that do not diverge as fast as the factors $Exp|\beta_f|$ diverge. Clearly, the curvature terms are important when the combination $2\beta_a-2\beta_b-2\beta_c+2\alpha$ becomes large for some choice of indices $a,b,c$. 

\b

(d) We will see that as we go back in time towards $t=0$, the {\it average} value of the $\beta_f$ keeps decreasing monotonically; thus 
\be
\alpha=\sum_a \beta_a \r-\infty
\label{qwtwo}
\ee
This decrease is just a manifestation of the shrinking of the overall volume of the cosmology as $t\r 0^+$. Given (\ref{qwone}), we see that the curvature terms in (\ref{qwone}) can be relevant only when the $\beta_f$ evolve to be very  {\it asymmetric}; i.e., $\beta_a$ becomes very large while $\beta_b, \beta_c$ become very small.  In all durations of the evolution where we do not have such asymmetric values of the $\beta_f$, the curvature terms can be ignored.

\b

(e) We thus get the following conjecture of the evolution, which becomes more and more accurate in the limit $t\r 0^+$.  The curvature terms can be ignored most of the time. Ignoring these terms leads to a linear drift of the $\beta_f$ with respect to the time coordinate $u$; this is just Kasner evolution  involving the Kasner indices and axes at the given space point $x$. When the $\beta_f$ reach a set of suitably asymmetric values, the curvature terms become important. Since these terms involve exponentials of the $\beta_f$, they increase very sharply with variations of the $\beta_f$, giving rise to a sharp reflection of the velocities $\beta'_f$. The motion then continues with new Kasner indices corresponding to these reflected velocities, again with ignorable effects of curvature terms, until the next curvature reflection.  For spacetime dimensions $d+1\le 10$, these reflections continue forever, while for $d+1>10$ the system can escape to a domain of Kasner parameters where the oscillations cease. 

\b

   The above steps describe  the intuition behind the BKL conjecture. As we see, the conjecture depends crucially on the nature of the evolution equations, and does not just stem from causality. We will see a similar type of behavior for the case of radial evolution studied in the next section. The symmetry walls will look a little different, but they are again a kinematic artifact and so do not involve any space derivatives. The curvature walls again involve exponentials in the manner (\ref{qwone}), but some of these exponentials will have a different sign, and will lead to cliffs rather than reflecting walls.

 \subsection{Reflection off the curvature walls}

 As noted above,  we will encounter two kinds of `walls' that will alter the Kasner evolution at any space point $x$:
 
 \b
 
 (i) `Curvature walls' arise from the term ${}^{(d)}R$ in the action.
 
 (ii) `Symmetry walls' arise from the off diagonal terms encoded in the matrix $N$.
 
 \b
 
 The Kasner behavior between the  reflections is characterized by  Kasner indices $p_a$ and the coordinate axes $x^a$ corresponding to these indices. A reflection alters the indices and the axes to new values, which persist till the next wall reflection.
 
 A general expression for the wall potential can be found in \cite{DamourHenneauxNicolai2003}.  Generically, we encounter only one kind of wall at any given point of time. Thus we can consider the two types of walls  separately.  We will not reproduce the general wall  potential here, but will instead illustrate the two kinds of walls by simple examples. These examples will be adequate to extract the general pattern of BKL reflections, and will also help us understand the modifications needed when we consider radial evolution in the next section.  
 
  In this subsection, we look at the curvature walls.   In the exact problem, the $\beta_a$ are functions of both $t$ and the spatial coordinates $x$.  To utilize the BKL approximation and focus on the neighborhood of one spatial point $x$, we write the following ansatz for the metric
 \be
 ds^2=-dt^2 + \sum_a e^{2\beta_a(t)} \omega^{(a)}(x) \otimes \omega^{(a)}(x)
 \label{atwenty}
 \ee
We focus at the origin of spatial coordinates $x=0$.  We will choose coordinates so that the matrix $N$ is the identity at this point. Let us also set the time derivatives of $N$ to vanish. 
The action (\ref{aeight}) becomes
 \be
S=\int du d^d x  \left [  \sum_a \beta'^2_a -  (\sum_a\beta'_a)^2  + e^{2\alpha}\,  {}^{(d)}R \right ]
\label{aninet}
\ee
We can get the equations of motion for the $\beta_a$ from (\ref{aninet}), but it is simpler to use  (\ref{atwo}), (\ref{atwop}). We find (there is no sum on $a$)
\be
 \beta''_a = -{}^{(d)}R^{a}{}_{a}e^{2\alpha}
 \label{aninetp}
\ee
 If we set $\omega^{(a)}=dx^a$ in (\ref{atwenty}) , we return to the situation with no spatial curvature, and recover the Kasner solutions (\ref{asixt}). To allow for spatial curvature, we take
 \be
 d\omega^{(a)}=\h \sum_{b,c} C^a_{bc}(x) \, \omega^{(b)}\wedge \omega^{(c)}
 \label{atwentyq}
 \ee 
 The curvature of the spatial slices is encoded in the $C^a_{bc}$. To focus on one curvature wall at a time, we can let
 \be
 C^1_{23}= -C^1_{32}=C
 \label{atone}
 \ee
 with other $C^a_{bc}=0$. We also wish to focus on one spatial point, which we take to be $x=0$. Then around this point we can write the metric as
 \be
 ds^2=-dt^2 + e^{2\beta_1(t)} (dx^1+ C x^2 dx^3)^2 + e^{2 \beta_2(t)}(dx^2)^2+e^{2 \beta_3(t)}(dx^3)^2+ \sum_{a=4}^d e^{2\beta_a(t)} (dx^a)^2
 \label{attwo}
 \ee
 The Ricci curvatures at $x=0$ are
 \be
 {}^{(d)}R^1{}_1= {C^2\over 2} e^{2(\beta_1-\beta_2-\beta_3)} , ~~~{}^{(d)}R^2{}_2= -{C^2\over 2} e^{2(\beta_1-\beta_2-\beta_3)} , ~~~{}^{(d)}R^3{}_3= -{C^2\over 2} e^{2(\beta_1-\beta_2-\beta_3)} 
 \label{atthree}
 \ee
 with other components vanishing.  The equations (\ref{aninetp}) then give  
 \be
 \beta_a''=0, ~~~a=4, \dots d
 \label{athreep}
 \ee
 This implies
 \be
 \beta'_a= v_a, ~~~\beta_a=v_{a} u + \beta_{a0}, ~~~a=4, \dots d
 \label{atfour}
 \ee
 where $v_{a}, \beta_{a0}$ are constants.  We also have $\beta''_1+\beta''_2=0$ and $\beta''_1+\beta''_3=0$, which give
 \be
 \beta'_1+\beta'_2=q_2, ~~~\beta'_1+\beta'_3=q_3
 \label{atfive}
 \ee
 where $q_2, q_3$ are constants. The only nontrivial equation is for $\beta_1$
 \be
 \beta''_1=-{C^2\over 2} e^{2(\beta_1-\beta_2-\beta_3)} e^{2\sum_{a=1}^d \beta_a}=-{C^2\over 2} e^{4\beta_1+2\sum_{a=4}^d \beta_a}
 \label{atsix}
 \ee
We write
\be
\beta= \beta_1 + \h \sum_{a=4}^d \beta_a
\label{atseven}
\ee
From (\ref{atfour}) and (\ref{atsix}) we then get
\be
\beta''= -{C^2\over 2}e^{4\beta}
\label{ateight}
\ee
This has the solution
\be
\beta=-\h \log \Big[ {C\over 2v} \cosh [2v (u-u_0)]\Big ]
\label{atnine}
\ee
where $v, u_0$ are constants.  Substituting this in the other relations above, we have an explicit solution for all the $\beta_a(u)$. (Note that we must choose the integration constants appearing in these relations so that they satisfy the Hamiltonian constraint (\ref{athreepw}).)

The qualitative dynamics of this solution are easy to see.  Eq.\,(\ref{ateight}) describes  $\beta$ as the position of a particle moving in a potential that has the shape of an exponential wall rising sharply at $\beta\gg 1$ and vanishing at $\beta\r-\infty$. The `velocity' of $\beta$ is obtained by differentiating (\ref{atnine})
\be
\beta'=-v\tanh \Big [ 2v (u-u_0)\Big ]
\label{athirty}
\ee
Thus $\beta'\r v$ at early times $u\ll u_0$ and $\beta'\r -v$ at late times $u\gg u_0$; i.e. we get a `reflection' off the potential wall. We can now list how all the velocities $\beta'_a$ change upon this reflection. We have at $u\ll u_0$
\bea
\beta'_1=\beta'-\h \sum_{a=4}^d \beta'_a= v -\h\sum_{a=4}^d v_{a}\equiv v_{1}, ~&&~
\beta'_2=q_2-\beta'_1=q_2-v +\h\sum_{a=4}^d v_{a}\equiv v_{2},\nn
\beta'_3=q_3-\beta'_1=q_3-v +\h\sum_{a=4}^d v_{a}\equiv v_{3},~&&~
\beta'_a=v_{a}, ~~~a=4, \dots ,d
\label{athone}
\eea
At $u\gg u_0$
\bea
\beta'_1=\beta'-\h \sum_{a=4}^d \beta'_a= -v -\h\sum_{a=4}^d v_{a}\equiv \t v_{1}, ~&&~
\beta'_2=q_2-\beta'_1=q_2+v +\h\sum_{a=4}^d v_{a}\equiv \t v_{2},\nn
\beta'_3=q_3-\beta'_1=q_3+v +\h\sum_{a=4}^d v_{a}\equiv \t v_{3},~&&~
\beta'_a=v_{a}\equiv \t v_{a}, ~~~a=4, \dots ,d
\label{athonep}
\eea
This change in the $\beta'_a$ can be summarized as a reflection in a wall in $\beta^a$ space.  The kinetic term in the action (\ref{aninet}) suggests that we define the metric on $\beta_a$ space
\be
dS^2= \sum_a d\beta_ a d\beta_ a - (\sum_a d\beta_a)^2
\label{asone}
\ee
With this metric we find that the velocity $v_a$ before the reflection and the velocity $\t v$ after the reflection have the same magnitude: $v\cdot v =\t v \cdot \t v$.  This suggests that the change $v\r \t v$ could be  either a reflection or a rotation in the space given by the metric (\ref{asone}).  From (\ref{athone}) and (\ref{athonep}) we find that 
\be
 \t v_{a}= v_{a}-2 { v\cdot w \over w\cdot w} \, w_a
 \label{aththtwo}
 \ee
 with 
 \be
\vec w =\{ w_1, \dots w_d\} = \{ 1, -1,-1, 0, \dots ,0\}
\label{athfour}
\ee
$w$ gives the normal to the plane in which the velocity $\beta'_a$ reflects upon scattering off the curvature wall given by (\ref{atone}). Following the steps (\ref{ael})-(\ref{asixt}) for the Kasner cosmologies, we find the Kasner indices before and after the reflection
\be
p_a={v_a\over \sum_{b=1}^d v_b}, ~~~~~\t p_a={\t v_a\over \sum_{b=1}^d \t v_b}
\label{athfive}
\ee

\subsection{Reflection off the symmetry walls}\label{sec2symm}
 
 Let us now consider the effect  of the off-diagonal terms of $h_{ab}$, encoded in the upper-triangular matrix $N$.  We ignore the curvature term in the  action (\ref{aeight}), obtaining
 \bea
S&=&\int du d^d x  \left [  \h tr[ A^{-2} \Omega^T A^2 \Omega]+ \sum_a \beta'^2_a -  (\sum_a\beta'_a)^2   \right ]\nn
&=&\int du d^d x  \left [  \h \sum_{a<b}  e^{2(\beta_a-\beta_b)} N'_{ac} N^{-1}_{cb } N'_{ad} N^{-1}_{db} + \sum_a \beta'^2 _a -  (\sum_a\beta'_a)^2\right ]\nn
\label{athsix}
\eea
Recalling that $\Omega=N'N^{-1}$, we see that the above action has the symmetry
\be
N\r NS
\label{athseven}
\ee
where $S$ is a constant upper-triangular matrix with unit entries along the diagonal. The  infinitesimal symmetry generated by $S=e^{\epsilon s}$ gives ($s$ is upper-triangular with zero diagonal)
\be
\delta N_{ab}=\sum_c N_{ac} s_{cb}, ~~~(a<b)
\label{atheight}
\ee
The conserved quantity corresponding to this symmetry is
\bea
J&=&\sum_{c,d}{\p L\over \p N'_{cd}}\delta N_{cd}  \nn
&=&\sum_{c,d,c',d',f}{\p L\over \p \Omega_{c'd'}} {\p \Omega_{c'd'}\over \p N'_{cd}}N_{cf}s_{fd}\nn
&=& \sum_{c,d,c',d',f} e^{2(\beta_{c'}-\beta_{d'})}\Omega_{c'd'}\delta_{cc'}N^{-1}_{dd'}N_{cf}s_{fd}\nn
&=&\sum_{c,d,d',f, f'} e^{2(\beta_{c}-\beta_{d'})}N'_{cf'}N^{-1}_{f'd'}N^{-1}_{dd'}N_{cf}s_{fd}
\label{athnine}
\eea
Thus the conserved quantity corresponding to the entry $s_{mn}, m<n$ is
\be
J_{mn}=\sum_{c,d', f'} e^{2(\beta_{c}-\beta_{d'})}N'_{cf'}N^{-1}_{f'd'}N^{-1}_{nd'}N_{cm}= [N^{T}\Pi N^{-1T}]_{mn}
\label{afourtj}
\ee
where we have written $e^{2(\beta_{a}-\beta_{b})}\Omega_{ab}\equiv \Pi_{ab}$.  

Note that  $J_{mn}=constant$ holds only as long as we ignore the curvature terms  ${}^{(d)}R$ in the action. Further, these equations are typically not easy to solve for the $N'_{ab}$. An exception is the situation where we have only one nonvanishing off diagonal component $N_{12}\equiv n$. Then we find $J_{12}=e^{2(\beta_1-\beta_2)} n'$. Setting this to a constant $c$ gives
\be
n'=c  \, e^{-2(\beta_1-\beta_2)}
\label{afone}
\ee

Let us now write the equations for the $\beta_a$ with the action (\ref{athsix}). The equation for $\beta_a$ is
\bea
\beta''_a-(\sum_b \beta''_b)&=&\h \sum_{b>a} e^{2(\beta_a-\beta_b)} N'_{ac} N^{-1}_{cb}N'_{ad} N^{-1}_{db}
-\h \sum_{b<a} e^{2(\beta_b-\beta_a)} N'_{bc} N^{-1}_{ca}N'_{bd} N^{-1}_{da}\nn
&=& \h \sum_{b>a} e^{2(\beta_a-\beta_b)}( \Omega_{ab})^2
-\h \sum_{b<a} e^{2(\beta_b-\beta_a)} (\Omega_{ba})^2
\label{aftwo}
\eea
Adding the equations, we find
\be
\sum_a \beta''_a=\alpha''=0, ~~~~\alpha= c_1 u + c_2
\label{afthree}
\ee

Note that the terms on the RHS have exponentials in the $\beta_a$ which generate sharp walls in the limit $t\r 0^+$.  The sharpness makes the coefficients of the exponentials as approximately constant during the reflection off the wall. To see the effect of such a reflection, let us consider the simple case noted above where only one off-diagonal component $N_{12}$ is nonzero. Then the equations (\ref{aftwo}) give
\be
\beta_2''=-\h e^{2(\beta_1-\beta_2)}n'^2=-\h c^2\, e^{-2(\beta_1-\beta_2)}, ~~~\beta''_1=\h c^2\, e^{-2(\beta_1-\beta_2)}, ~~~\beta''_a=0, ~~(a=3, \dots d)
\label{affour}
\ee
where we have used (\ref{afone}). Thus $\beta''_1+\beta''_2=0$. The only nontrivial equation is
\be
(\beta_1-\beta_2)''=c^2 \, e^{-2(\beta_1-\beta_2)}
\label{affive}
\ee
which has the solution
\be
e^{\beta_1-\beta_2}={c\over \tilde c}\cosh [\tilde c (u-u_0)], ~~~~~(\t c~{\rm constant})
\label{afsix}
\ee
This solution shows that $\beta_1- \beta_2>0$ both at $u\ll u_0$ and $u\gg u_0$. In contrast, if we had no off-diagonal terms, then ${\beta_1}\sim {v_1 (u-u_0)} , ~~~{\beta_2}\sim {v_2 (u-u_0)}$. In this case $ \beta_1-\beta_2$ will have {\it opposite} signs at $u\ll u_0$ and $u\gg u_0$.  In terms of the time $t$, this is just the statement that in the diagonal Kasner solution the size of the $x^1, x^2$ directions grow as $A^1\sim t^{p_1}, ~A_2\sim t^{p_2}$. Thus if $A_1\gg A_2$ at early times, then $A_2\gg A_1$ at late times. But with $N_{12}\ne 0$, we see that $\beta_1, \beta_2$ interchange roles at the `symmetry wall' generated by the  potential $e^{-2(\beta_1-\beta_2)}$.

To understand the symmetry wall better, we recall the description of this wall presented in \cite{DamourHenneauxNicolai2003}. The symmetry wall has been obtained from the action (\ref{athsix}), which has only kinetic terms. Consider any initial time $t=t_0$. At this time we can choose coordinates so that the metric around our chosen point $x$ is $h_{ab}=\delta_{ab}$. The matrix $\dot h_{ab}$ need not be diagonal, but it is symmetric. An orthogonal transformation can be now made which will leave  $h_{ab}$ unchanged, but will make $\dot h_{ab}$ diagonal. With the action (\ref{athsix}), a metric with initial conditions that are diagonal remains diagonal at all times. Thus we can set $N=I$ and not encounter a symmetry wall. 

The reason to consider non-diagonal metrics is that the coordinate frame that would make the metric diagonal will in general not be one that keeps the metric diagonal after reflection from a curvature wall.  Further, this diagonal frame may not be suitable from a physical standpoint. In our case some of the directions will be compact, and we would like to choose coordinates that take into account the periodic cycles in the geometry. But since the metric evolves as a diagonal one in some  coordinate frame (in the curvature free approximation), we can just change coordinates to see how the metric evolves when it has off-diagonal terms. 

Such a computation, performed in \cite{DamourHenneauxNicolai2003}, clarifies the role of symmetry walls.  We again take the simple case where only one non-diagonal term $N_{12}$ is nonvanishing. Then $\beta_a,\,  a=3, \dots d$ evolve just as in the Kasner calculation, and we will only describe the evolution of $h_{ab}$ for $a,b=1,2$  in what follows. 

If we diagonalize $h_{ab}$ as mentioned above, then we have the Kasner evolution
 \be
 h_{11}=t^{2p_1}, ~~h_{22}=t^{2p_2}, ~~~h_{12}=0
 \label{afseven}
 \ee
 Let us assume that  
 \be
  p_1>p_2
  \label{afeight}
 \ee
 We go to new coordinates $x', y'$  given by
 \be
 x=l_1 x'+l_2 y', ~~~y=m_1 x'+m_2 y'
 \label{afnine}
 \ee
 Then
 \be
 h=\begin{pmatrix}  t^{2p_1} l_1^2 + t^{2p_2} m_1^2 & t^{2p_1} l_1l_2+t^{2p_2}m_1m_2\\ t^{2p_1} l_1l_2+t^{2p_2}m_1m_2 & t^{2p_1} l_2^2+t^{2p_2} m_2^2\\ \end{pmatrix}
 \label{afifty}
 \ee
 The Iwasawa form of the metric $h=N^T A^2 N$ is
\be
 h=\begin{pmatrix} A_1^2 & A_1^2 N_{12}\\ A_1^2 N_{12} & A_1^2 N_{12}^2 + A_2^2\\ \end{pmatrix}
 \label{afione}
 \ee
 Comparing (\ref{afifty}) and (\ref{afione}) we get
 \be
 A_1^2= t^{2p_1} l_1^2 + t^{2p_2} m_1^2
 \ee
  \be
 N_{12}={t^{2p_1} l_1l_2+t^{2p_2}m_1m_2\over t^{2p_1} l_1^2 + t^{2p_2} m_1^2}
 \ee
 \be
 A_2^2=- {(t^{2p_1} l_1l_2+t^{2p_2}m_1m_2)^2\over t^{2p_1} l_1^2 + t^{2p_2} m_1^2} + t^{2p_1} l_2^2+t^{2p_2} m_2^2
 \ee

 Now we look at different limits. At $t\r\infty$, using (\ref{afeight}) we have $t^{2p_1}\gg t^{2p_2}$. Then we get
 \be
 A_1^2\equiv  e^{2\beta_1}\approx l_1^2 t^{2p_1}, ~~~\r ~~~
 \beta_1\approx p_1\log t
\label{afitwo}
\ee
 \be
 A_2^2\equiv e^{2\beta_2} \approx  t^{2p_2}{(m_2l_1-m_1l_2)^2 \over l_1^2} , ~~~\r~~~
\beta_2\approx p_2\log t
\label{afithree}
\ee
\be
N_{12}\r {l_2\over l_1}
\label{qwfour}
\ee

Now we look at the limit $t\r 0$. We have $t^{2p_2}\gg t^{2p_1}$.
 Then we get
 \be
 A_1^2\equiv  e^{2\beta_1}\approx m_1^2 t^{2p_2}, ~~~\r~~~
 \beta_1\approx p_2\log t
 \ee
 \be
 A_2^2\equiv e^{2\beta_2} \approx t^{2p_1}{(l_2m_1-l_1m_2)^2 \over m_1^2} , ~~~\r ~~~
\beta_2\approx p_1\log t
\ee
\be
N_{12}\r {m_2\over m_1}
\label{qwthree}
\ee
Thus we see that for large $t$, $\beta_1$ describes the growth of the direction $x^1$ and $\beta_2$ describes the growth of the direction $x^2$.  At small $t$, $\beta_2$ describes the growth of $x^1$ and $\beta_1$ describes the growth of $x^2$.  This interchange is the effect of reflection off the symmetry wall. From (\ref{afone}) we see that since $\beta_1\gg \beta_2$ for both early and late times, $n$ is approximately constant  both before and after the reflection. But this constant changes during the reflection. This change encodes the rotation of the coordinate axes that correspond to the parameters $\beta_1$ and $\beta_2$. 

To study the chaos in BKL evolution, we usually focus on the coefficients $\beta_a$ and ignore the $N_{ab}$.  The $N_{ab}$ are almost constant during the Kasner epochs and also during the reflection off curvature walls. They change sharply at the symmetry walls, but the nature of this change is known: it is given in our above example by (\ref{qwfour}),(\ref{qwthree}). 

The $N_{ab}$ hold the information about which spatial direction corresponds to the expansion rate captured by a given variable $\beta_a$. One might  wonder how we can locate the curvature walls if we do not keep track of the $N_{ab}$. The point is that we assume that all the $C^a_{bc}$ are random variables of the same order $|C^a_{bc}|\sim C$. The wall potential is of the form $F(C^a_{bc}, \beta_a, N_{ab})e^{2w_a\beta^a}$. Since the dominant part of the potential is exponential in the $\beta_a$, we can locate the reflecting wall in $\beta$ space without knowing the precise value of the function $F$. 

 \begin{figure}[h]
  \center{   \includegraphics[scale=.2]{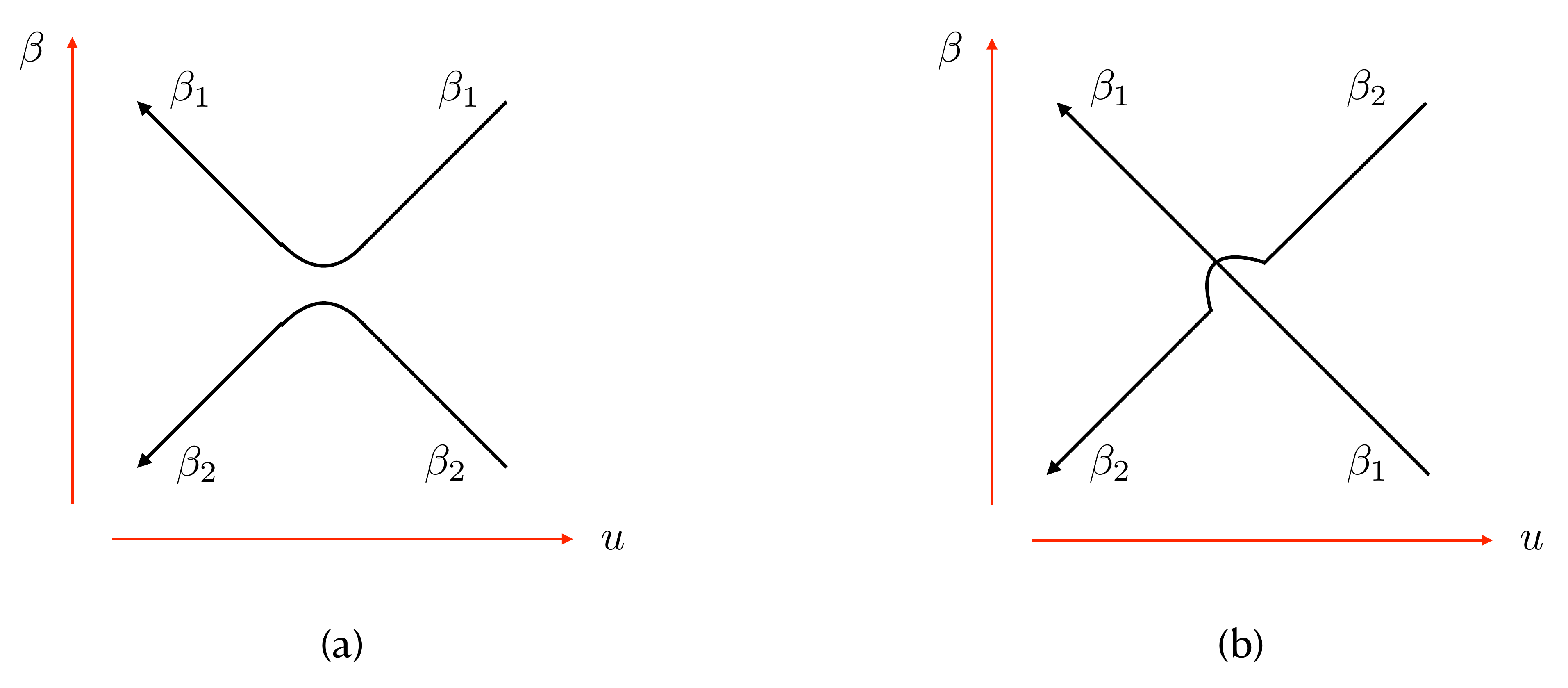}}
  \caption{ (a) The variables $\beta_1, \beta_2$ reflect at a symmetry wall so that $\beta_1>\beta_2$ both before and after the reflection. (b) We can interchange the names of these two variables (i.e., $\beta_1 \leftrightarrow \beta_2$) at the symmetry wall.  Since the velocities also interchange at the wall, in this new notation the $\beta_a$ do not notice the symmetry walls. We can then focus only on curvature walls. 
           } \label{fig2}
\end{figure}

Given the above, we can use two alternative descriptions of the evolving $\beta_a$ :

\b

(i) {\it Staying in the fundamental  Weyl chamber:} In the above evolution at a symmetry wall, we note that in both the limits $t\r \infty $ and $t\r 0^+$, we have $\beta_1>\beta_2$. In general the $\{\beta_a \}$ will evolve from their initial values until they reach the ordering $\beta_1>\beta_2\dots >\beta_d$. Further evolution maintains this ordering:  if $\beta_a$ approaches $\beta_b$ from above, then we meet a symmetry wall at $\beta_a\approx \beta_b$ and the velocities $ \beta'_a, \beta'_b$ change in such a way that we maintain $\beta_a>\beta_b$ after the system bounces off this symmetry wall (fig.\ref{fig2}) and leaves the region of the bounce. If we map the billiards problem to the language of Kac-Moody algebras,  the above ordering corresponds to staying in the `fundamental Weyl chamber'.  Note that the directions of expansion corresponding to $\beta_a, \beta_b$ are encoded in the $N_{ab}$, and since the billiard ball motion does not keep explicit track of the $N_{ab}$, we are not concerned with exactly which direction has what expansion rate. To compare with the alternative description (ii) below, we note that in this description we have chosen a fixed set of coordinates $x_1, x_2$, and a fixed ordering of coordinates so that the upper-triangular matrix $N$ has the nonzero component $N_{12}$. With this, the spatial part of the metric is written as
\be
ds^2=e^{2\beta_1}(dx_1+N_{12}dx_2)^2+ e^{2\beta_2} dx_2^2
\label{qzone}
\ee

\b

(ii) {\it Allowing passage to other Weyl chambers:} There is an alternative description of the $\beta_a$ that we can use. As noted above, at a symmetry wall $\beta_a=\beta_b$, the velocities $\beta'_a, \beta'_b$ get interchanged (to the leading order that we keep in our description of chaos). Thus we can do the following: we interchange the variables $\beta_a, \beta_b$ at the symmetry wall.  Then each of $\beta_a, \beta_b$ will retain their velocities $\beta'_a, \beta'_b$ as they pass the symmetry wall. Since we are not keeping track of which spatial  direction each $\beta$ describes, this interchange does not affect the information that we wish to retain. It does simplify the picture of the evolution in $\beta$ space: there are no symmetry walls anymore; we just have curvature walls. Since we do not maintain any given ordering of the $\beta_a$, in the language of Kac-Moody algebras we say that we allow the system to pass to all  Weyl chambers. In this description, we write the metric as (\ref{qzone}) before the symmetry wall, and as
\be
ds^2=e^{2\beta_2}(dx_1+N_{12}dx_2)^2+ e^{2\beta_1} dx_2^2
\label{qzonep}
\ee
after the symmetry wall. Note that the reflection from the symmetry wall takes a nonzero amount  of $u$ time. Thus  saying that the  $\beta_a$ interchange their values at the symmetry wall is only an approximate description; there will be a finite error created in the values of the $\beta_a$ when  we ignore the symmetry wall and assume that the $\beta_a$ continue through this wall with no change in their trajectories. It is nevertheless a useful approximation to make because as we go towards $t\r 0^+$, the curvature walls appear for more and more asymmetric values of the $\beta_a$; thus small inaccuracies in the values of the $\beta_a$ do not affect the pattern of reflections. The dynamics gets simplified considerably when we ignore the symmetry walls in this way, since we only need to keep track of curvature walls. 

\b

We will see that it is much easier to use (ii) in the case of the ECO where we have evolution in the radial coordinate $\rho$. The reason is that with radial evolution  one of the $\beta_a$ is timelike, and it {\it is} important to keep track of which $\beta$ is timelike. This task will be easier in the notation (ii), which is why we have spent some time in describing the symmetry walls and the different ways to handle them.

\section{BKL dynamics near an ECO surface}\label{sec3}

We now turn to the set-up that we are interested in: the metric just outside the surface of an extremely compact ECO (Exotic Compact Object). The traditional black hole has a smooth horizon, which can be written, in the near horizon region, as a `radial-Kasner' solution (\ref{ten}) with Kasner indices (\ref{el}). Choosing general values of the Kasner indices,  like the values (\ref{thir}) gives another  solution of the vacuum Einstein equations,  but such a solution will be singular at the horizon.  We will assume that once we get sufficiently close to the horizon radius $r_0$, some dynamics other than the vacuum Einstein equations take over and generate the interior structure of the ECO. For example in the simple example of the 2-charge extremal hole in string theory, when a compact circle becomes sufficiently small then quantum effects lead to the `pinching-off' of this circle to create  Kaluza-Klein monopole antimonopole pairs; this effect creates a fuzzball instead of the traditional black hole with horizon \cite{Lunin:2001jy, Lunin:2002iz, Kanitscheider:2007wq}. 

We will analyze the vacuum Einstein equations (\ref{four}) assuming a time-independent metric outside the ECO. The BKL conjecture in cosmology suggests that there can be an interesting behavior of this metric as we approach the ECO surface. The role of time in cosmology will now be played by a radial coordinate $\rho$, which approaches zero as we approach the horizon radius. There are some crucial changes of sign in the BKL analysis when we replace the timelike coordinate $t$ with a spacelike coordinate $\rho$. Thus in this section   we will follow closely the steps of the previous section and note these sign changes where they occur. In the next section we will begin our analysis of the physics implied by these equations.

\subsection{The metric and its radial evolution}

We wish to solve the vacuum Einstein equations (\ref{four}) outside the ECO surface. We choose the  gauge
\be
ds^2=d\rho^2+h_{ab}(x,\rho) dx^a dx^b
\label{xone}
\ee
One of the coordinates $x^a$ will now be the time $t$; thus the metric $h_{ab}$ has $d-1$ spacelike directions and one timelike direction. The only nonvanishing connection components involving $\rho$ are
\be
\Gamma^\rho_{ab}=-\h\dot h_{ab},  ~~~\Gamma^a_{\rho b}=\h h^{ac} \dot h_{cb}
\label{bone}
\ee
where now an overdot  describes $\p_\rho$. We find
\be
 R_{\rho\rho}={1\over 4}h^{ac}h^{bd} \dot h_{ab} \dot h_{cd}-\h h^{ab} \ddot h_{ab} 
 \label{btwo}
 \ee
 \be
R_{ab}=- \h \ddot h_{ab}+\h h^{cd}\dot h_{ac} \dot h_{bd}-{1\over 4}h^{cd}\dot h_{cd} \dot h_{ab}+ {}^{(d)}R_{ab}
\label{btwop}
\ee
where ${}^{(d)}R_{ab}$  is the Ricci tensor of the hypersurface  of constant $\rho$ and so does not involve any $\rho$ derivatives.  We have  $\sqrt{-g}=\sqrt{-h}$. Integrating by parts and ignoring surface terms, we find the action
\bea
S&=&\int d\rho L = \int d\rho d^d x \sqrt{-g} R\nn
& =&\int d\rho d^d x\sqrt{-h} \left [  -{1\over 4} h^{ac}\dot h_{cd} h^{db}\dot h_{ba} +  {1\over 4}h^{ab}\dot h_{ab} h^{cd}\dot h_{cd} + {}^{(d)}R\right ]\nn
&=&\int d\rho d^d x \sqrt{-h} \left [ -{1\over 4} tr[(\hat h^{-1}\dot {\hat h})^2] + {1\over 4}(tr[ \hat h^{-1} \dot {\hat h}])^2+{}^{(d)}R\right ]
\label{bthree}
\eea
where in the last step we have defined the matrix $\hat h= h_{ab}$.  In addition to the equations that follow from this action by varying $h_{ab}$, we have the constraint equations
\be
G_{\rho\rho}=R_{\rho\rho}-\h g_{\rho\rho} R = -{1\over 8}h^{ac}h^{bd} \dot h_{ab} \dot h_{cd} +{1\over 8}  h^{ab} \dot h_{ab}h^{cd}\dot h_{cd} - \h {}^{(d)}R=0
\label{bthreep}
\ee
\bea
G_{\rho a}&=&R_{\rho a}-\h g_{\rho a} R\nn
&=&\h h^{cd}\dot h_{da,c}   - \h h^{cd} \dot h_{dc,a}   -\h  h^{ce} h^{df} h_{ef,c} \dot h_{da}+ {1\over 4}  h^{cf}h_{fc,d} h^{de}\dot h_{ea}+ {1\over 4} h^{cf}  h_{fd,a} h^{de} \dot h_{ec}=0\nn
\label{bthreepw2}
\eea
These relations (\ref{bthreep}),(\ref{bthreepw2}) constrain the initial values allowed for $h_{ab} , \dot h_{ab}$ in the evolution found from (\ref{bthree}). 

 We can perform the analogous Iwasawa decomposition of $\hat h$ as follows 
\be
\hat h = N^T A\eta A N\equiv  N^T B N
\label{bfour}
\ee
where $A$ is a diagonal matrix, $\eta$ is a diagonal matrix with  $d-1$ entries $1$ and one entry $-1$, and $N$ as before is an upper-triangular matrix with its diagonal entries equal to $1$.  We have also defined $B=A\eta A$. \footnote{For a metric of indefinite signature, this decomposition with a fixed choice of $\eta$ is in general valid only on a patch of the space of metrics. We will encounter the significance of this restriction in section\,\ref{secsymm3}.} We write 
\be
A={\rm diag} \, \{ e^{\beta_1}, \dots , e^{\beta_d} \}
\label{bfive}
\ee
 Let $\alpha=\sum_a\beta_a$. Note that
\be
\sqrt{-h}=e^{\sum_a\beta_a}=e^\alpha
\label{bsix}
\ee
We define $\t \Omega=\dot N N^{-1}$. Then we find 
\be
S=\int d\rho d^d x e^\alpha \left [ - \h tr[B^{-1} {\t \Omega}^T B \t \Omega]- \sum_a \dot\beta_a^2 +  (\sum_a\dot\beta_a)^2 + {}^{(d)}R\right ]
\label{bseven}
\ee
As in section\,\ref{sec2}, we define a new radial coordinate  $u$ through 
\be
d\rho=e^\alpha du
\label{bsevenp}
\ee
 and denote derivatives with respect to $u$ by a prime. We write $\Omega=N'N^{-1}$.  Then we get
\be
S=\int du d^d x  \left [  -\h tr[ B^{-1} \Omega^T B \Omega]- \sum_a \beta'^2_a +  (\sum_a\beta'_a)^2  + e^{2\alpha}\,  {}^{(d)}R \right ]
\label{beight}
\ee
where again the term $e^{2\alpha}\,  {}^{(d)}R$ is understood as the curvature of a surface of constant $\rho$ and not a surface of constant $u$. In the example we will construct in section\,\ref{secexample} below, these two surfaces will be the same, and so we will not need to keep track of this distinction.

\subsection{The analogue of the Kasner cosmologies}\label{sec3.1}

 We again start by looking at the situation where

(a) The $h_{ab}$ are independent of the  coordinates $x$. Thus ${}^{(d)}R_{ab}=0$.

(b) We assume that matrix $h_{ab}(\rho)$ is diagonal. Thus $N$ is the identity.

In this situation the Lagrangian in (\ref{beight}) becomes (dropping the overall volume element $\int d^d x$)
\be
 L=-\sum_a \beta'^2_a +  (\sum_a\beta'_a)^2
 \label{bnine}
 \ee
 The equations of motion are
 \be
- \beta''_a + (\sum_b\beta''_b)=0, ~~~a=1, \dots d
 \label{bten}
 \ee
 Adding these equations together gives 
 \be
 \sum_b\beta''_b=\alpha''=0
 \label{xxel}
 \ee
 with solution
 \be
 \alpha= c_1 u + c_2, ~~~(c_1, c_2 ~{\rm constants})
 \label{bel}
 \ee
 The equations (\ref{bten}) become $\beta''_a=0$, which gives
 \be
 \beta_a= v_a u + \beta_{a0}, ~~~\sum_a v_a= c_1, ~~~(v_a, \beta_{a0} ~{\rm constants})
 \label{btw}
 \ee
 The relation (\ref{bsevenp}) gives $\rho={1\over c_1} e^{c_1 u}$ (with a convenient choice of integration constants), which gives
 \be
 e^{\beta_a}=C_a \rho^{p_a}, ~~~p_a={v_a\over \sum_b v_b}
 \label{bthir}
 \ee
 where $C_a$ are constants. 
 We see that $\sum_a p_a=1$. The constraint (\ref{bthreep}) becomes
 \be
 {1\over 2}\sum_a \beta'^2_a -\h (\sum_a\beta'_a)^2=0
 \label{bfourt}
 \ee
 Using (\ref{bthir}) gives 
 \be
 \sum_a p^2_a=(\sum_a p_a)^2 =1
 \label{bfift}
 \ee
 Thus we obtain the analogue of the Kasner cosmologies
 \be
 ds^2=d\rho^2 + \sum_{a=1}^d  A_{a0}^2 \eta_a  \rho^{2 p_a}(dx^a)^2, ~~~~\sum_a p_a=1, ~~~\sum_a p^2_a=1
 \label{bsixt}
 \ee
 where $A_{a0}$ are constants. 
 
 \subsection{More general solutions of Kasner type}\label{seckasner}
 
 In (\ref{bsixt}) above we have written the analogue of the Kasner solutions (\ref{asixt}). But as we will now note, in the case where the evolution is along a spacelike direction $\rho$, there are additional solutions possible under the assumption that the $h_{ab}$ are independent of the  coordinates $x$.  These additional solutions arise because the transverse space has signature $(d-1, 1)$ instead of $(d,0)$. Related classifications of vacuum solutions with commuting Killing directions have been obtained in the study of five-dimensional Kaluza–Klein cosmic strings \cite{AzregAinouClement1996}.
 
 To see the full set of such solutions, let us return to (\ref{xone}) and define the matrix $M$ 
 \be
 M^a{}_b=h^{ac} \dot h_{cb}
 \label{qzzone}
 \ee
 Ignoring the curvature term ${}^{(d)}R$ in the constraint (\ref{bthreep}) gives
 \be
G_{\rho\rho}=-{1\over 8}Tr[M^2]+{1\over 8}(Tr[M])^2=0
\label{qzztwo}
\ee
Similarly ignoring the curvature term ${}^{(d)}R_{ab}$ in (\ref{btwop}) gives for the field equation $R_{ab}=0$
\be
\dot M=- \h Tr[M] M
\label{qzzthree}
\ee
Let $h$ be the determinant of  the matrix $h_{ab}$.  Note that $h<0$ since the space transverse to $\rho$ has signature $(d-1,1)$. Then we have
\be
\dot h = h Tr[M]
\label{qzzfour}
\ee
Using this in (\ref{qzzthree}) gives $\p_\rho \left ( \sqrt{-h}\, M\right ) =0$, which has the solution
\be
\sqrt{-h} M=Q
\label{qzzfive} 
 \ee
 where $Q$ is a constant matrix.  Taking the trace of this equation and using (\ref{qzzfour}) gives $\sqrt{-h} \, h^{-1}\dot h = Tr[Q]$, with solution
 \be
 \sqrt{-h}=\h Tr[Q] \rho+ c
 \label{qzzsix}
 \ee
 
 Now we find four different cases:
 
 \b
 
 (1) Suppose that $Tr[Q]=0$.  Note that this situation is not generic for arbitrary initial conditions on the $h_{ab}$. Let the matrix $h_{ab}$ be denoted by ${\hat h}$. Since $\sqrt{-h}$ is a constant, (\ref{qzzfive}) gives
 \be
 M= {\hat h}^{-1} \dot {\hat h} = {Q\over \sqrt{-h}}\equiv Q_2
 \label{qzzseven}
 \ee
 which has the solution
 \be
 {\hat h}={\hat h}_0 e^{Q_2 \rho}
 \label{qzzeight}
 \ee
 Since ${\hat h}$ must be symmetric, we need ${\hat h}_0$ to be  symmetric and $Q_2$ to satisfy ${\hat h}_0Q_2=Q_2^T {\hat h}_0$.
 To get $\sqrt{-h}=\sqrt{-det [{\hat h}]}$ to be a constant, we need $Tr[Q_2]=0$. From (\ref{qzzseven}), we have $Tr[M]=0$, and from the constraint (\ref{qzztwo}) we see that $Tr[Q_2^2]=0$. We can get a nontrivial example using a $3\times 3$ matrix
 \be
 Q_2=\begin{pmatrix}  -2&0&0 \\ 0&1&\sqrt{3}\\ 0&-\sqrt{3}&1 \\ \end{pmatrix}, ~~~{\hat h}_0=\begin{pmatrix} 1&0&0\\ 0&1&0\\ 0&0&-1\\ \end{pmatrix}
 \label{zznine}
 \ee
which gives the metric
\be
ds^2=d\rho^2+e^{-2\rho} dx_1^2 + e^\rho [ \cos(\sqrt{3}\rho)dx_2^2-\cos(\sqrt{3}\rho) dt^2  +2 \sin(\sqrt{3}\rho)dx_2dt]
\label{qzzten}
\ee
Note that we get exponentials in $\rho$ instead of the powers of $\rho$ that we obtained in the Kasner-type solutions (\ref{bsixt}).\footnote{The metric (\ref{qzzten}) is the homogeneous vacuum solution of Petrov \cite{Petrov1962, GibbonsGielen2008}, written here in a form adapted to our radial evolution.}

\b

(2) Now we return to (\ref{qzzsix}) and assume that $tr[Q]\ne 0$. Then we can absorb $c$ into a shift of $\rho$, getting $\sqrt{-h}=\h Tr[Q] \rho$. From (\ref{qzzfive}) we get
\be
M={\hat h}^{-1}\dot {\hat h} ={2Q\over Tr[Q]}{1\over \rho}\equiv {2P\over \rho}
\label{qzzel}
\ee
where we have defined $P=Q/Tr[Q]$. By definition, we have $Tr[P]=1$. Using (\ref{qzzel}) in the constraint (\ref{qzztwo}) we get $Tr[P^2]=1$. 

Suppose $P$ can be diagonalized by a real transformation, with eigenvalues $p_a$. Then (\ref{qzzel}) has (after a rescaling of the coordinates $x_a$) the solution
\be
{\hat h}_{aa}= \eta_a \rho^{2p_a}
\label{qzztw}
\ee
which is the Kasner solution (\ref{bsixt}).

\b

(3) In the case of cosmological BKL, the matrix $h_{ab}$ had signature $(d,0)$. In that case $M$ is similar to a symmetric matrix, and  the same holds for $P$. Thus the eigenvalues of $P$ are real. In the present case of radial evolution, the eigenvalues of $P$ need not be real: they can form complex conjugate pairs. As an example we can take the solution ${\hat h}={\hat h}_0Exp[2u P]$ with
\be
P=\begin{pmatrix}\h(1+\sqrt{1+4\omega^2})&0&0&0\\ 0&\h(1-\sqrt{1+4\omega^2})&0&0 \\ 0&0&0&\omega\\ 0&0&-\omega&0\\  \end{pmatrix}, ~~~{\hat h}_0=\begin{pmatrix} 1&0&0&0\\ 0&1&0&0\\ 0&0&1&0\\ 0&0&0&-1\\ \end{pmatrix}
 \label{qzzthir}
 \ee
This gives the metric (with $u=\log \rho$)
\bea
ds^2&=&d \rho^2+e^{(1+\sqrt{1+4\omega^2})u} dx_1^2 + e^{(1-\sqrt{1+4\omega^2})u} dx_2^2 +\cos(2\omega u) dx_3^2 \nn
&&-\cos(2\omega u) dt^2 + 2 \sin(2\omega u) dx_3dt
\label{qzzfourt}
\eea
Note that the metric remains Lorentzian throughout this evolution, though the Killing vector $\partial_t$ need not remain timelike. Thus these solutions are allowed by our assumption of time independence.
We will see that the initial conditions on our radial evolution yield a matrix $P$,  which is diagonalizable over the reals, giving the usual Kasner evolution (\ref{bsixt}). More generally, when the off-diagonal evolution during curvature-wall interactions is included, we cannot exclude the possibility of reaching case (3), where $P$ has complex eigenvalues.

 \b
 
 (4) The matrix $P$ may not be diagonalizable. This is again not a generic situation, but we illustrate it with an example. Let ${\hat h}={\hat h}_0Exp[2uP]$ with
  \be
 P=\begin{pmatrix}  1&0&0 \\ 0&1&1\\ 0&-1&-1 \\ \end{pmatrix}, ~~~{\hat h}_0=\begin{pmatrix} 1&0&0\\ 0&1&0\\ 0&0&-1\\ \end{pmatrix}
 \label{qzzfift}
 \ee
 This gives the metric
 \be
 ds^2=d\rho^2+e^{2u} dx_1^2+(1+2u) dx_2^2-(1-2u)dt^2+4u dx_2dt
 \label{qzzsixt}
 \ee

\subsection{Reflection off the curvature walls in radial evolution}\label{sec3.3}
 
 To isolate the effect of the curvature walls, we neglect the radial evolution of the off-diagonal variables, so that $\Omega=0$.  We retain the dependence of the coframe on the transverse coordinates, which generates the intrinsic curvature.  The Lagrangian (\ref{beight}) becomes
 \be
S=\int du d^d x  \left [ - \sum_a \beta'^2_a +  (\sum_a\beta'_a)^2  + e^{2\alpha}\,  {}^{(d)}R \right ]
\label{bninet}
\ee
We define $\alpha=\sum_a \beta_a$.  The equations of motion are (no summation over $a$)
\be
 \beta''_a = {}^{(d)}R^{a}{}_{a}e^{2\alpha}
 \label{bninetp}
\ee
We observe an important change in the sign of the RHS as compared with (\ref{aninetp}). 

To write the metric in terms of 1-forms, we define a symbol $\eta_a$ which is $+1$ for $d-1$ values of $a$ and $-1$ for  one value of $a$.   Then we write
 \be
 ds^2=d\rho^2 + \sum_a \eta_a e^{2\beta_a(\rho)} \omega^{(a)}(x) \otimes \omega^{(a)}(x)
 \label{btwenty}
 \ee
\be
 d\omega^{(a)}=\h \sum_{b,c} C^a_{bc}(x) \omega^{(b)}\wedge \omega^{(c)}
 \label{btwentyq}
 \ee 
and again focus on one point $x$ where $C^1_{23}=C$.  We assume that we orient our coordinates so that $C>0$. 

In writing the analogue of (\ref{attwo}), we note that one of the coordinates $x^a$ will now be the time $t$.  There are a priori four possibilities:

(A) One of the coordinates $x^a, a=4, \dots d$ in (\ref{attwo}) is the time $t$

(B) the coordinate $x^1$ in (\ref{attwo}) is the time $t$

(C) the coordinate $x^2$ in (\ref{attwo}) is the time $t$

(D) the coordinate $x^3$ in (\ref{attwo}) is the time $t$

Let us consider these possibilities in turn.

\subsubsection{Case (A)} \label{sec3.3.1}

To make clear which component is the component $t$, we label the first four coordinates as $x,y,z,t$ and call the rest $x^a, a=5, \dots d$. For the present case the analogue of (\ref{attwo}) is then
\be
 ds^2=d\rho^2 + e^{2\beta_x(\rho)} (dx+ C y dz)^2 - e^{2\beta_t(\rho)} dt^2+ e^{2\beta_y(\rho)} dy^2 +  e^{2\beta_z(\rho)} dz^2+\sum_{a=5}^d e^{2\beta_a(\rho)} (dx^a)^2
 \label{bttwoa}
 \ee

 The Ricci curvatures at $x^a=0$ are
 \be
 {}^{(d)}R^x{}_x= {C^2\over 2} e^{2(\beta_x-\beta_y-\beta_z)} , ~~~{}^{(d)}R^y{}_y= -{C^2\over 2} e^{2(\beta_x-\beta_y-\beta_z)} , ~~~{}^{(d)}R^z{}_z= -{C^2\over 2} e^{2(\beta_x-\beta_y-\beta_z)} 
 \label{btthree}
 \ee
 with other components vanishing.  The equations (\ref{bninetp}) then give  
 \be
 \beta''_x+\beta''_y=0, ~~~\beta''_x+\beta''_z=0, ~~~\beta''_t=0, ~~~\beta_a''=0, ~~~a=5, \dots d
 \label{bthreep1}
 \ee
 We write
\be
\beta= \beta_x + \h \beta_t+\h \sum_{a=5}^d \beta_a
\label{btseven}
\ee
Then  from (\ref{bninetp})  we find
\be
\beta''= {C^2\over 2}e^{4\beta}
\label{bteight}
\ee
Integrating once gives
\be
 \beta'= \pm [{C^2\over 4}( e^{4\beta})+D]^\h
 \label{bteightp}
\ee
which corresponds to particle motion in the potential $V=-{C^2\over 8} e^{4\beta}$. This potential vanishes at $\beta\r-\infty$, but falls rapidly to negative infinity at large $\beta$. Thus motion in this potential can be unstable to reaching $\beta=\infty$ at a finite value of $u$. Let us see this in detail, by considering the two possible signs of $D$:

\b

{\bf The case $D>0$:}

\b

For $D>0$, we have two cases. For the positive sign of the velocity in (\ref{bteightp}) we have the solution
\be
e^{-2\beta}= {C\over 2\sqrt{D}}\sinh [2\sqrt{D} (u_0-u)]
\label{bteightpp}
\ee
Thus the solution does not exist for $u\ge u_0$.  The velocity is, in the allowed domain $u<u_0$
\be
\beta'=\sqrt{D}\coth [2\sqrt{D} (u_0-u)]>0
\label{bteightq1}
\ee
We see that as we go towards smaller $u$, we go towards smaller $\beta$, where the potential  $V=-{C^2\over 8} e^{4\beta}$ has a smaller absolute value. Thus following the solution radially inwards does not lead to falling off the potential cliff. 
 
For the negative sign of the velocity in (\ref{bteightp}) we have
\be
e^{-2\beta}= {C\over 2\sqrt{D}}\sinh [2\sqrt{D} (u-u_0)]
\label{bteightppp}
\ee
Thus the solution does not exist for  $u\le u_0$.  The velocity is, in the allowed domain $u>u_0$
\be
\beta'=-\sqrt{D}\coth [2\sqrt{D} (u-u_0)]<0
\label{bteightq2}
\ee
We see that as we go towards smaller $u$, we go towards larger $\beta$. Thus following the solution radially inwards leads to falling off the potential cliff, if some other wall does not deflect the evolution inwards before we reach the radial position $u=u_0$.

\b

{\bf The case $D<0$:}

\b

For $D<0$, we find the solution
\be
e^{-2\beta}= {C\over 2\sqrt{-D}}\cos [2\sqrt{-D} (u-u_0)]
\label{bteightpq}
\ee
and the two signs in (\ref{bteightp}) correspond to the two signs of $u-u_0$.  We see that the solution starts at large $\beta$ and returns to large $\beta$,  turning around at some minimum value of $\beta$ determined by the initial conditions. The solution becomes singular at 
\be
u-u_0=\pm {1\over 2\sqrt{-D}}{\pi\over 2}  
\label{bteightq3}
\ee
We imagine that reflection in some other wall puts the solution at radial position $0<u-u_0<{1\over 2\sqrt{-D}}{\pi\over 2}$ with $\beta'>0$. Following the solution inwards towards smaller $u$, we reach the minimum of $\beta$ at $u=u_0$. Going further inwards leads to falling off the cliff at $u-u_0=- {1\over 2\sqrt{-D}}{\pi\over 2}  $.

\b

In any of the above cases, we can find the solution for each of the $\beta_a$ from the solution for $\beta$ following steps similar to (\ref{athone})-(\ref{athfive}).

\subsubsection{Case (B)}

Suppose we replace  the variable $x$ in (\ref{attwo}) by $t$. Then the metric has the form 
\be
 ds^2=d\rho^2 - e^{2\beta_t(\rho)} (dt+ C y dz)^2 + e^{2\beta_x(\rho)} dx^2 + e^{2\beta_y(\rho)} dy^2 + e^{2\beta_z(\rho)} dz^2 +  \sum_{a=5}^d e^{2\beta_a(\rho)} (dx^a)^2
 \label{bttwoaz}
 \ee

 The Ricci curvatures at $x^a=0$ are
 \be
 {}^{(d)}R^t{}_t= -{C^2\over 2} e^{2(\beta_t-\beta_y-\beta_z)} , ~~~{}^{(d)}R^y{}_y= {C^2\over 2} e^{2(\beta_t-\beta_y-\beta_z)} , ~~~{}^{(d)}R^z{}_z= {C^2\over 2} e^{2(\beta_t-\beta_y-\beta_z)} 
 \label{btthreez}
 \ee
 with other components vanishing.  Writing
\be
\beta= \beta_t + \h \beta_x+\h \sum_{a=5}^d \beta_a
\label{btsevenz}
\ee
we find   from (\ref{bninetp})  
\be
\beta''= -{C^2\over 2}e^{4\beta}
\label{bteightz}
\ee
which corresponds to particle motion in the potential $V={C^2\over 8} e^{4\beta}$. Thus we have a repulsive wall just as in the case of the usual BKL analysis. 

\subsubsection{Case (C)}

Suppose we replace  the variable $y$ in (\ref{attwo}) by $t$. Then the metric has the form 
\be
 ds^2=d\rho^2 + e^{2\beta_x(\rho)} (dx+ C t dz)^2 + e^{2\beta_y(\rho)} dy^2 + e^{2\beta_z(\rho)} dz^2- e^{2\beta_t(\rho)} dt^2 +  \sum_{a=5}^d e^{2\beta_a(\rho)} (dx^a)^2
 \label{bttwoazz}
 \ee
This form of the metric is time-dependent, and since we have decided to focus on time-independent metrics, we do not consider this case further. (A coordinate transformation maps this metric to one of  case (D) below.)

\subsubsection{Case (D)}

Suppose we replace  the variable $z$ in (\ref{attwo}) by $t$. Then the metric has the form  
\be
 ds^2=d\rho^2 + e^{2\beta_x(\rho)} (dx+ C y dt)^2 - e^{2\beta_t(\rho)}dt^2+ e^{2\beta_y(\rho)} dy^2 + e^{2\beta_z(\rho)} dz^2 +  \sum_{a=5}^d e^{2\beta_a(\rho)} (dx^a)^2
 \label{bttwoazzzz}
 \ee

 The Ricci curvatures at $x^a=0$ are
 \be
 {}^{(d)}R^x{}_x= -{C^2\over 2} e^{2(\beta_x-\beta_y-\beta_t)} , ~~~{}^{(d)}R^y{}_y= {C^2\over 2} e^{2(\beta_x-\beta_y-\beta_t)} , ~~~{}^{(d)}R^t{}_t= {C^2\over 2} e^{2(\beta_x-\beta_y-\beta_t)} 
 \label{btthreezzz}
 \ee
 with other components vanishing.  Writing
\be
\beta= \beta_x + \h \beta_z+\h \sum_{a=5}^d \beta_a
\label{btsevenzzz}
\ee
we find   from (\ref{bninetp})  
\be
\beta''= -{C^2\over 2}e^{4\beta}
\label{bteightzzz}
\ee
which corresponds to particle motion in the potential $V={C^2\over 8} e^{4\beta}$. Thus we again have a repulsive wall.

\subsection{Symmetry walls in radial evolution}\label{secsymm3}

With radial evolution, we find a somewhat different behavior of symmetry walls.  Shaghoulian and Wang  \cite{ShaghoulianWang2016}, noted that in radial evolution some of the symmetry walls become attractive wells, and that the apparent infinite depth of these wells arises from a singularity of the Iwasawa parametrization. Using an Euler angle decomposition, they found that the corresponding symmetry walls become transparent. The singularity of the Iwasawa parametrization was also examined in section 6.1 of Klinger's thesis \cite{Klinger2018Thesis}. Here we will analyze this phenomenon directly in the Iwasawa variables and relate the different classes of solutions to those obtained in section\,\ref{seckasner}.

Consider the effect  of the off-diagonal terms of $h_{ab}$, encoded in the upper-triangular matrix $N$.  We ignore the curvature term in the  action (\ref{beight}), obtaining
 \bea
S&=&\int du d^d x  \left [ - \h tr[ B^{-1} \Omega^T B \Omega]- \sum_a \beta'^2_a +  (\sum_a\beta'_a)^2   \right ]\nn
&=&\int du d^d x  \left [ - \h \sum_{a<b}  \eta_a\eta_b e^{2(\beta_a-\beta_b)} N'_{ac} N^{-1}_{cb } N'_{ad} N^{-1}_{db} - \sum_a \beta'^2 _a +  (\sum_a\beta'_a)^2\right ]\nn
\label{bthsix}
\eea
where $\Omega=N'N^{-1}$.  We again have the symmetry $N\r NS$, where $S$ is upper-triangular with unit diagonal. 
 The conserved quantities corresponding to this symmetry are
\be
J_{mn}=-\sum_{c,d', f'} \eta_c\eta_{d'} e^{2(\beta_{c}-\beta_{d'})}N'_{cf'}N^{-1}_{f'd'}N^{-1}_{nd'}N_{cm}
\label{bfourt1}
\ee

To understand the difference between the case of radial evolution and  the case of timelike evolution, let us again examine this conservation law for the case where we have only one nonvanishing off-diagonal component $N_{xt}\equiv n$. Then we find $J_{xt}=e^{2(\beta_x-\beta_t)} n'$. Setting this to a constant $c$ gives
\be
n'=c  \, e^{-2(\beta_x-\beta_t)}
\label{bfone}
\ee

Let us now write the equations for the $\beta_a$ with the action (\ref{bthsix})
\bea
-\beta''_a+(\sum_b \beta''_b)&=&-\h \sum_{b>a} \eta_a\eta_b e^{2(\beta_a-\beta_b)} N'_{ac} N^{-1}_{cb}N'_{ad} N^{-1}_{db}\nn
&&~~~+\h \sum_{b<a} \eta_a\eta_b e^{2(\beta_b-\beta_a)} N'_{bc} N^{-1}_{ca}N'_{bd} N^{-1}_{da}\nn
&=&- \h \sum_{b>a} \eta_a\eta_b e^{2(\beta_a-\beta_b)}( \Omega_{ab})^2
+\h \sum_{b<a} \eta_a\eta_b e^{2(\beta_b-\beta_a)} (\Omega_{ba})^2
\label{bftwo}
\eea
Adding the equations, we find
\be
\sum_a \beta''_a=\alpha''=0, ~~~~\alpha= c_1 u + c_2
\label{bfthree}
\ee

Note that the factors $\eta_a\eta_b$ change the signs of some of the exponentials in the effective potential, so that we get a cliff rather than a wall.  To see the effect of such a cliff, let us consider the simple case noted above where only one off-diagonal component $N_{xt}\equiv n$ is nonzero. Then the equations (\ref{bftwo}) give
\be
\beta_t''=\h e^{2(\beta_x-\beta_t)}n'^2=\h c^2\, e^{-2(\beta_x-\beta_t)}, ~~~\beta''_x=-\h c^2\, e^{-2(\beta_x-\beta_t)}, ~~~\beta''_a=0, ~~(a=3, \dots d)
\label{bffour}
\ee
where we have used (\ref{bfone}). Thus $\beta''_x+\beta''_t=0$ and
\be
(\beta_x-\beta_t)''=-c^2 \, e^{-2(\beta_x-\beta_t)}
\label{bffive}
\ee
The above equation has the first integral
\be
(\beta'_x-\beta'_t)^2- c^2 \, e^{-2(\beta_x-\beta_t)}=\t c
\ee
There are three classes of solutions, depending on the value of $\t c$:

\b

(a) For $\t c>0$ we get
\be
e^{\beta_x-\beta_t}={c\over \sqrt{\tilde c}}\sinh [\sqrt{\tilde c} (u-u_0)], ~~~~~(\t c~{\rm constant})
\label{bfsix}
\ee
At some $u=u_0$ the RHS vanishes, which means that $\beta_x-\beta_t\r -\infty$ and the solution appears to be singular. However, this is a singularity of the Iwasawa parametrization. As we will see, the metric components in the original coordinate system remain finite and the metric remains nondegenerate. This case corresponds to case (2) of section\,\ref{seckasner} where we get the usual Kasner type solution; we will analyze the singularity of this case in more detail below.

\b

(b) For $\t c<0$ we get
\be
e^{\beta_x-\beta_t}={c\over \sqrt{-\tilde c}}\sin [\sqrt{-\tilde c} (u-u_0)], ~~~~~(\t c~{\rm constant})
\label{bfsixqqq}
\ee
This solution develops an apparent singularity at each end of a finite interval of $u$.  This solution corresponds to case (3) of section\,\ref{seckasner}. 

\b

(c) For $\t c=0$ we get
\be
e^{\beta_x-\beta_t}=c (u-u_0)
\label{bfsixqqqq}
\ee
This solution develops an apparent singularity at  $u=u_0$.  This solution corresponds to case (4) of section\,\ref{seckasner}. 

\b

Let us now study in more detail the singularity of case (a) above.  We again consider the case with just one off diagonal term $N_{xt}\equiv n$.
Then $\beta_a,\,  a=3, \dots d$ evolve just as in the Kasner calculation, and we will only describe the evolution of $h_{ab}$ for $a,b=x,t$  in what follows. 

If we diagonalize $h_{ab}$ as mentioned above, then we have the Kasner evolution
 \be
 h_{xx}=\rho^{2p_1}, ~~h_{tt}=-\rho^{2p_2}, ~~~h_{xt}=0
 \label{bfseven}
 \ee
 We go to new coordinates $x', t'$  given by
 \be
 x=l_1 x'+l_2 t', ~~~t=m_1 x'+m_2 t'
 \label{bfnine}
 \ee
 Then
 \be
 h=\begin{pmatrix} \rho^{2p_1} l_1^2 - \rho^{2p_2} m_1^2 & \rho^{2p_1} l_1l_2-\rho^{2p_2}m_1m_2\\ \rho^{2p_1} l_1l_2-\rho^{2p_2}m_1m_2 &\rho^{2p_1} l_2^2-\rho^{2p_2} m_2^2\\ \end{pmatrix}
 \label{bfifty}
 \ee
 The Iwasawa form of the metric $h=N^T A^2\eta N$ is
\be
 h=\begin{pmatrix} A_x^2 & A_x^2 n\\ A_x^2 n & A_x^2 n^2 - A_t^2\\ \end{pmatrix}
 \label{bfione}
 \ee
 with $ \eta=diag \{ \eta_x, \eta_t\} =diag\{1, -1\}$ and $A=diag \{ Exp[\beta_1], ~Exp[\beta_2] \}$; this gives in the space $x,t$
 \be
ds^2=e^{2\beta_x} (dx+N_{12} dt)^2-e^{2\beta_t} dt^2
\label{qzfive}
\ee
 Comparing (\ref{bfifty}) and (\ref{bfione}) we get
 \be
 A_x^2= \rho^{2p_1} l_1^2 - \rho^{2p_2} m_1^2
 \ee
  \be
 n={\rho^{2p_1} l_1l_2-\rho^{2p_2}m_1m_2\over \rho^{2p_1} l_1^2 - \rho^{2p_2} m_1^2}
 \ee
 \be
 A_t^2= {(\rho^{2p_1} l_1l_2-\rho^{2p_2}m_1m_2)^2\over \rho^{2p_1} l_1^2 - \rho^{2p_2} m_1^2} -\rho^{2p_1} l_2^2+\rho^{2p_2} m_2^2
 \ee

 Now we look at different limits.  Suppose that $p_1> p_2$. At $\rho\r\infty$,  we get
 \be
 A_x^2\equiv  e^{2\beta_x}\approx l_1^2 \rho^{2p_1}, ~~~\implies ~~~
 \beta_x\approx p_1\log \rho
\label{bfitwo}
\ee
 \be
 A_t^2\equiv e^{2\beta_t} \approx  \rho^{2p_2}{(m_2l_1-m_1l_2)^2 \over l_1^2} , ~~~\implies ~~~
\beta_t\approx p_2\log \rho
\label{bfithree}
\ee

Now we look at the limit $\rho\r 0$. We get
 \be
 A_x^2\equiv  e^{2\beta_x}\approx -m_1^2 \rho^{2p_2}
 \ee
We see that this is not possible for real $\beta_x$. One option is to    allow $\beta_x$ to have an imaginary part $\beta_x=\beta_x^R+ i{\pi\over 2}$ and similarly for $\beta_t$. 
In the space of such complex $\beta_a$ we can find a representation of the metric in Iwasawa variables. We will not do this, and stay with real $\beta_a$. Then we see that after the symmetry wall, we need to change $\eta \r \t \eta$ as follows
\be
\{ \eta_x=1, ~\eta_t=-1\} ~~~\r ~~~ \{ \t\eta_x=-1, ~\t\eta_t=1\} 
\label{qzthree}
\ee

Thus we see that we need to make a change to the form of the metric at a symmetry wall.  Note that we did not need to do this for the case of cosmology, where we had $\eta_a=1$ for all $a$. 

There are again two descriptions that we can use, analogous to (i), (ii) in section \ref{sec2symm}:

\b

(i) The form (\ref{bfifty}) is valid at all $\rho$, both before and after the wall. Before the symmetry wall, we had the form (\ref{qzfive}). After the wall we must use new variables, which we distinguish with a tilde.  Thus we write $h=\t N^T \t A^2\t \eta \t N$ , where $\t \eta=diag \{ \t\eta_x, \t\eta_t\}$ and $\t A=diag \{ Exp[\t\beta_1], ~Exp[\t\beta_2] \}$. Then we find  
\be
 h=\begin{pmatrix} -\t A_x^2 & -\t A_x^2 \t n\\ -\t A_x^2 \t n & -\t A_x^2 \t n^2 + \t A_t^2\\ \end{pmatrix}
 \label{bfione1}
 \ee
 which describes the metric
 \be
ds^2=-e^{2\t \beta_x} (dx+\t N_{12} dt)^2+e^{2\t \beta_t} dt^2
\label{qzfive1}
\ee
 Comparing (\ref{bfifty}) and (\ref{bfione1}) we get
 \be
 \t A_x^2= -\left ( \rho^{2p_1} l_1^2 - \rho^{2p_2} m_1^2\right )
 \label{qzseven}
 \ee
  \be
 \t n={\rho^{2p_1} l_1l_2-\rho^{2p_2}m_1m_2\over \rho^{2p_1} l_1^2 - \rho^{2p_2} m_1^2}
 \label{qzeight}
 \ee
 \be
\t  A_t^2=- {(\rho^{2p_1} l_1l_2-\rho^{2p_2}m_1m_2)^2\over \rho^{2p_1} l_1^2 - \rho^{2p_2} m_1^2} +\rho^{2p_1} l_2^2-\rho^{2p_2} m_2^2
\label{qznine}
 \ee
 
\b

(ii) We note that in the limit $\rho\r 0$, we find from (\ref{qzseven}),(\ref{qzeight}),(\ref{qznine}) that
\be
\t\beta_x\approx p_2\log \rho, ~~~\t\beta_t\approx p_1\log\rho
\label{qzten}
\ee
Comparing with (\ref{bfitwo}),(\ref{bfithree}), we see that the velocities of these two  $\beta_a$ have interchanged. Thus we can change notation after the symmetry wall by interchanging the roles of $\beta_x, \beta_t$; i.e. we write the metric as
 \be
ds^2=-e^{2\t \beta_t} (dx+\t N_{12} dt)^2+e^{2\t \beta_x} dt^2
\label{qzfive2}
\ee
Thus, as far as the asymptotic Kasner velocities are concerned, we can continue the evolution through the symmetry cliff without changing the Kasner eigenvalues, provided we relabel the corresponding frame directions.  The Iwasawa variables themselves need not remain finite during this transition. When curvature terms are subsequently included, the corresponding relabeling of the frame indices and signature factors must also be taken into account. Subject to the approximations discussed in section\, \ref{sec2symm}, we will use this simplified description in section\,\ref{secexample}.

\section{The boundary conditions from spatial infinity}\label{sec4}

We have obtained the vacuum equations for the metric in Iwasawa variables. We now consider the boundary conditions that must be imposed on the solutions of these equations.

For the BKL cosmology reviewed in section\,\ref{sec2},  there are no particular initial conditions that we must take for the evolution. At the singularity $t\r 0$ we get chaotic behavior. At larger $t$, the BKL evolution will  get modified  by the presence of matter  in the cosmology. In the Mixmaster universe \cite{Misner:1969hg}, we do not have matter but the subleading curvature terms cause a recollapse after the universe reaches a maximum size. 

For the ECO discussed in  section\,\ref{sec3} we do however have a natural boundary condition at $r\r\infty$: the spacetime should be asymptotically flat, with the metric approaching the Schwarzschild solution (\ref{one}). At $r\gg r_0$, we expect a small departure from (\ref{one}), described by linear perturbations around the Schwarzschild background. These perturbations can be decomposed into spherical harmonics as in (\ref{three}), and coupled differential equations are obtained for the radial functions $f_{\{ l\}}(r)$.  These radial equations have solutions that grow at infinity and solutions that decay at infinity. We must set the coefficients of the growing solutions to zero; this gives the required boundary conditions. Our gravitating object is extremely compact, and is expected to have structure on very small length scales. Thus we are looking at spherical harmonics of very high order, and the corresponding radial functions fall off very quickly as we go out from the ECO surface. Thus the perturbations will decay and become small much before we exit the Rindler region $(r-r_0)/r_0\ll 1$. Thus  we will focus our attention on  linear perturbations of the metric  in the Rindler region. These linear perturbations then provide the boundary conditions for the nonlinear behavior studied in sec\,\ref{sec3} as we go even closer to the ECO surface. 

We begin with a simple example which explains how the linear problem provides the boundary conditions for the nonlinear BKL-type behavior closer to the ECO surface. Then we turn to the general analysis of  the set of coupled  equations describing linear perturbations of the full $d+1$ dimensional metric in the Rindler region.

\subsection{The example of a massless scalar}\label{sec4.1}

Some of the spacelike directions $x^a$ can be compact circles.  Suppose $x^{a_1}, x^{a_2}$ are two such compact directions.  Suppose the metric on these directions has a small perturbation of the form 
\be
ds^2=(dx^{a_1})^2+(dx^{a_2})^2+2\epsilon f(x) dx^{a_1}dx^{a_2}
\label{done}
\ee
where $f(x)$ is a function only of the noncompact coordinates. The function $f$ satisfies the equation $\square f=0$. ($f$ is a minimal scalar on the Einstein metric of the dimensionally reduced spacetime, but in the linearized limit of small $\epsilon$,  this Einstein metric is obtained from the original metric by just ignoring the  compact directions.) We can expand $f$ as
\be
f=\sum_{\{ l\}, m} f_{\{ l \}, m}(r) Y_{\{ l\}}(\{ \Omega\}) e^{-i\omega_{\{ l \}, m}\, t}
\label{dtwo}
\ee
where $\{ l \}$ denote the quantum numbers of the angular harmonic, $m$ is a radial quantum number and $\{ \Omega \}$ denote the angular variables on $\Omega_{d-1}$.  Writing
\be
f_{\{ l \},m}(r)={\chi_{\{ l \},m}(r)\over r^{d-1\over 2}}\,,
\label{dthree}
\ee
the wave-equation is 
\be
- {d^2 \over d{r^*}^2}\chi_{\{ l \},m} +\left(1-{r_0^{d-2}\over r^{d-2}}\right)\left ({(d-1)^2\over 4} {r_0^{d-2}\over r^d}+ {L^2+{1\over 4}(d-1)(d-3)\over r^2} \right ) \chi_{\{ l \},m}=\omega^2 \chi_{\{ l \},m}\,,
\label{dfour}
\ee
 $L^2=l(l+d-2), \, l=0, 1, 2, \dots$ is the value of the quadratic Casimir describing angular momentum. We have defined the `tortoise' coordinate $r^*$ through
$dr^*=\left(1-{r_0^{d-2}\over r^{d-2}}\right)^{-1} dr$, which in the near horizon region gives
\be
r^*\approx {r_0\over (d-2)} \ln \left ( {r-r_0\over r_0} \right ) 
\label{dfive}
\ee
We are looking for time-independent perturbations, so we set 
\be
\omega=0
\label{zztwentyx}
\ee
Then the wave-equation (\ref{dfour}) in the region $r-r_0=r'\ll r_0$  for perturbations of high wavenumber  $l\gg 1$ is
\be
- {d^2 \over d{r^*}^2}\chi(r^*)+  {(d-2) l^2(r-r_0)\over r_0^3}\chi(r^*)=0
\label{dsix}
\ee
Using (\ref{nine}), we find ${dr^*\over d\rho}\approx {2r_0\over (d-2) \rho}$. In terms of $\rho$, (\ref{dsix}) is
\be
{d^2\chi\over d\rho^2}  + {1\over \rho}{d\chi\over d\rho}=  { l^2  \over  r_0^2}\chi
\label{dseven}
\ee

Let us relate this wave-equation to the notation of section \ref{sec3}. The equation $R_{a_1a_2}=0$ gives, from (\ref{btwop})
\be
 \ddot h_{a_1a_2}= -{1\over 2}h^{tt}\dot h_{tt} \dot h_{a_1a_2}+ 2{}^{(d)}R_{a_1a_2}
\label{deight}
\ee 
We expand the metric $h_{ab}$ in the Rindler region as
\be
h_{ab}=\bar h_{ab}+\epsilon\t h_{ab}
\label{dnine}
\ee
where the unperturbed metric  $\bar h_{ab}$ is the Rindler metric  (\ref{ten}):
\be
\bar h_{ii}=1, ~{i =1, \dots d-1}, ~~~\bar h_{tt}=-\rho^2
\label{dten}
\ee
Then we find from (\ref{deight})
\be
 \ddot {\t h}_{a_1a_2}+{1\over \rho} \dot {\t h}_{a_1a_2}= 2{}^{(d)}R_{a_1a_2}
 \label{del}
\ee
In (\ref{dseven}) we assume that the perturbation is placed in a spherical harmonic of order $l\gg 1$. In the Rindler approximation we are focusing on a small part of the angular sphere.  We can describe the spherical harmonic in this approximation as
\be
e^{ikx^1}, ~~~k={l\over r_0}
\label{dtw}
\ee
Then we find that
\be
{}^{(d)}R_{a_1a_2}=\h{l^2\over r_0^2}\t h_{a_1a_2}
\label{dthir}
\ee
and (\ref{del}) becomes
\be
 \ddot {\t h}_{a_1a_2}+{1\over \rho} \dot {\t h}_{a_1a_2}= {l^2\over r_0^2}\t h_{a_1a_2}
 \label{dfourt}
\ee
which is the same as (\ref{dseven}). We have thus related the linear perturbations of type (\ref{done})  around the Schwarzschild background to the BKL-type formalism of section\,\ref{sec3}. 

The solution of (\ref{dfourt}) is
\be
\t  h_{a_1a_2}=c_1 I_0(k\rho)+c_2 K_0(k\rho)
\label{dfift}
\ee
where $k$ is defined in (\ref{dtw}) and $I_0, K_0$ are modified Bessel functions of the first and second kind. At large argument $z$
\be
I_0(z)\r {e^z\over \sqrt{2\pi z}}(1+{1\over 8z}+\dots), ~~~K_0(z)\sim \sqrt{\pi\over 2z} e^{-z} (1-{1\over 8z} +\dots)
\label{dsixt}
\ee
Since we want the perturbation to decay at large distances, we set $c_1=0$ in (\ref{dfift}).  At small argument $z$, we have
\be
I_0(z)\r 1+O(z^2), ~~~K_0(z)\sim -\log ({z\over 2}) -\gamma +O(z^2\log z)
\label{dsevent}
\ee
where $\gamma$ is the Euler constant. Thus we get
\be
\t h_{a_1a_2}\approx c_2  [-\log ({k\rho\over 2}) -\gamma] 
\label{dfiftqq}
\ee
In (\ref{bsevenp}) we had defined a new radial coordinate $u$. In the present case at leading order we have $\alpha=\sum_a \beta_a=\beta_t=\log \rho$, which gives $u=\log\rho$. Thus we have
\be
\t h_{a_1a_2}=-c_2[ u + (\log{k\over 2}+\gamma)]
\label{dsixtq}
\ee
We recognize an evolution of the type (\ref{btw}) that we found for the $\beta_a$ in the BKL-type analysis away from the potential walls. Indeed, at small $\rho$ the effect of the curvature becomes small, as can be seen from the vanishing of the effective potential in (\ref{dfour}) at $r\r r_0$. What is important is that there is a definite relation between the constant and linear terms in (\ref{dsixtq});  this relation arises from the boundary condition that the perturbation die off at spatial infinity. 

We need relations of this type for all the components of the metric, in order to set the correct boundary conditions for the BKL-type evolution closer to the ECO surface. Note that in place of (\ref{done}) we can consider perturbation of the form 
\be
ds^2=(dx^{a_1})^2+(dx^{a_2})^2+2\epsilon f(x)[(dx^{a_1})^2-(dx^{a_2})^2]
\label{donep}
\ee
which will also yield the equation $\square f=0$, and thus a solution similar to (\ref{dsixtq}).  We can get a different evolution for components $h_{ab}$ when one or both of the indices corresponds to either of the directions $t$ or $x^1$. For $t$, the reason is that the unperturbed metric has a nontrivial component $\bar h_{tt}=-\rho^2$, and for $x^1$ the reason is the appearance of $x^1$ in the spatial dependence (\ref{dtw}) that we have assumed. Thus we now turn to a full analysis of the linear perturbations in the Rindler region.

\subsection{Full analysis of linearized perturbations in the Rindler region}\label{sec4.2}

We expand the perturbations in the Rindler region as in (\ref{dnine}),\, (\ref{dten}).  We will assume all fields to have the dependence  (\ref{dtw}) on the transverse spatial coordinates. We will use indices $a, b, \dots$ to denote the full set of $d$ directions transverse to $\rho$. We will use indices $i, j, \dots$ to denote the $d-1$ transverse directions $x^1, \dots x^{d-1}$ that do not include $x^d=t$. We will use indices $i', j', \dots$ to denote the transverse directions $x^2, \dots x^{d-1}$ that do not include $x^1$ and $t$. We will assume the summation convention over repeated indices of type $a, b, \dots$. But we will {\it not} assume the summation condition for repeated indices of type $i, j, \dots$ or $i', j', \dots$ since they do not span the full set of transverse coordinates; thus we will write summations over such indices explicitly where needed. 

Consider the Iwasawa decomposition (\ref{bfour})\, (\ref{bfive}). Consider a metric that is diagonal to leading order, plus a small perturbation:
\be
\beta_a=\bar\beta_a+ \t\beta_a, ~~~N_{ab}=\t n_{ab}, ~~{b>a}
\label{dsevent1}
\ee
where the quantities with a tilde are assumed to be small. 
Then in the expansion (\ref{dnine}), we find (no summation over $a,b$)
\be
\t h_{ab}=2\t\beta_a e^{2\bar \beta_a}\eta_a \delta_{ab}+ \t n_{ba}e^{2\bar\beta_b}\eta_b +\t n_{ab} e^{2\bar\beta_a}\eta_a
\label{deightt}
\ee
For the Rindler metric (\ref{dten}), we have 
\be
\bar  \beta_t=\log \rho, ~~~~\bar \beta_i=0, ~~~\eta_i=1, ~~~\eta_t=-1
\label{dninet}
\ee
Then we find
\bea
\t h_{ii}=2\t\beta_i, ~~\t h_{tt}= -2\rho^2 \t\beta_t, ~~
\t h_{ij}=\t n_{ij} \, (i<j), ~~\t h_{ij}=\t n_{ji} \, (i>j), ~~
\t h_{it}=\t h_{ti}=\t n_{it}\nn
\label{dtwenty}
\eea
Our task is to solve the equations  $R_{ab}=0$ with $R_{ab}$ given by (\ref{btwop}); thus these equations are
 \be
 \h \ddot h_{ab}=\h h^{cd}\dot h_{ac} \dot h_{bd}-{1\over 4}h^{cd}\dot h_{cd} \dot h_{ab}+ {}^{(d)}R_{ab}
\label{dtone}
\ee
We write ${}^{(d)}R_{ab}={}^{(d)}\bar R_{ab}+\,  {}^{(d)}\t R_{ab}$. The transverse metric is flat at leading order, so ${}^{(d)}\bar R_{ab}=0$.  For the perturbation we find 
\be
{}^{(d)}{\t R}_{ab}=\h \sum_{i=1}^{d-1}[ {\t h}_{ia, bi}+\t h_{ib, ai}-{\t h}_{ab, ii}]+{1\over 2\rho^2}{\t h}_{tt,ab}-\h \sum_{i=1}^{d-1}{\t h}_{ii, ab}
\label{dttwo}
\ee

\subsubsection{The constraints}

In addition to the above field equations we have the Hamiltonian and momentum constraints. The Hamiltonian constraint $G_{\rho\rho}=0$ implies (since $R=0$ for the vacuum Einstein equations) the equation $R_{\rho\rho}=0$. This gives, at linear order
   \be
 {\t R}_{\rho\rho}= e^{ikx^1}\Big [ -{1\over \rho^3}\dot {\t h}_{tt}+  {1\over \rho^4} {\t h}_{tt} -\h \sum_{i=1}^{d-1}\ddot {\t h}_{ii}+\h {1\over \rho^2} \ddot {\t h}_{tt}\Big ] =0
 \label{dtthree}
 \ee
 In terms of Iwasawa variables, this becomes
       \be
\ddot {\t\beta}_t =-  {2\over \rho} \dot {\t\beta}_t   - \sum_{i=1}^{d-1}\ddot {\t\beta}_i
\label{dthree2}
 \ee
 
 Now consider the momentum constraints:
 
 \b
 
 (a) We have $R_{\rho 1}=-(ik) [ \dot{\t\beta}_t+\sum_{i'=2}^{d-1}\dot{\t\beta}_{i'}+{1\over \rho}\t\beta_t]$. Setting this to zero gives 
 \be
\dot{\t\beta}_t+\sum_{i'=2}^{d-1}\dot{\t\beta}_{i'}+{1\over \rho}\t\beta_t=0
\label{dtfour}
\ee

\b

(b) We have $R_{\rho t}={ik\over 2}[ \dot {\t n}_{1t}-{2\over \rho} \t n_{1t}]$. Setting this to vanish gives
\be
 \t n_{1t}=c_{1t} \rho^2
 \label{zzxone}
 \ee
 where $c_{1t} $ is a constant. 
 
 \b
 
 (c) We have $R_{\rho i'}={ik\over 2} \dot {\t n}_{1i'}$. Setting this to vanish gives
 \be
 \t n_{1i'}=c_{1i'}
 \label{zzxtwo}
 \ee
 for some constant $c_{1i'}$

\b

We will now examine (\ref{dttwo}) at   the linearized level, for different choices of the indices $a,b$.

\subsubsection{$a=i', b=i'$}

From (\ref{dttwo}) we find  ${}^{(d)}R_{i'i'}=k^2\t\beta_{i'}$. Using this in (\ref{dtone}) for $a=i', b=i'$, and using (\ref{dtwenty}) to express the ${\t h}_{ab}$ in terms of Iwasawa variables,  we find
  \be
  \ddot{\t\beta}_{i'}=-{1\over \rho} \dot {\t\beta}_{i'}+ k^2\t\beta_{i'}
  \label{dtfive}
 \ee
This is the same equation as (\ref{dfourt}), so the solution is
\be
 \t\beta_{i'}=c_{i'} K_0(k\rho)
 \label{dtsix}
 \ee
 and for small $\rho$ we get
 \be
 \t\beta_{i'}\approx c_{i'} [-\log ({k\rho\over 2}) -\gamma]
 \label{dtseven}
 \ee
 
\subsubsection{$a=i', b=j'\ne i'$}

Let $j'>i'$ (choosing $i'>j'$ gives the same equation for $\t n_{i'j'}$).  From (\ref{dttwo}) we find  ${}^{(d)}R_{i'j'}=\h k^2\t h_{i'j'}$. Using this in (\ref{dtone}) for $a=i', b=j'$, and expressing in terms of  Iwasawa variables,  we find
 \be
  \ddot {\t n}_{i'j'}=-{1\over \rho} \dot {\t n}_{i'j'}+ k^2 \t n_{i'j'} 
  \label{dteight}
 \ee
 This is the same equation as (\ref{dfourt}), so the solution is
\be
 \t n_{i'j'}=c_{i'j'} K_0(k\rho)
 \label{dtsix11}
 \ee
 and for small $\rho$ we get
 \be
 \t n_{i'j'}\approx c_{i'j'} [-\log ({k\rho\over 2}) -\gamma]
 \label{dtseven1}
 \ee
 
 \subsubsection{$a=1, b= i'$}

 From (\ref{dttwo}) we find  ${}^{(d)}R_{1i'}=0$. Using this in (\ref{dtone}) for $a=1, b=i'$, and expressing in terms of  Iwasawa variables,  we find
 \be
  \ddot {\t n}_{1i'}=-{1\over \rho} \dot {\t n}_{1i'} 
  \label{dteight1}
 \ee
 The solution is
\be
 \t n_{1i'}=c_{1i'}^{(1)}+c_{1i'}^{(2)}\log (k\rho)
 \label{dtsix1}
 \ee
 The momentum constraint (\ref{zzxtwo}) had already restricted the form of $\t n_{1i'}$: we must have $c_{1i'}^{(2)}=0$. 
 Requiring $\t n_{1i'}\r 0$  at large $k\rho$ we get $c_{1i'}^{(1)}=0$ as well. Thus $\t n_{1i'}=0$.
 
 \subsubsection{$a=i', b=t$}

 From (\ref{dttwo}) we find  ${}^{(d)}R_{i't}=\h k^2\t n_{i't}$. Using this in (\ref{dtone}) for $a=i', b=t$,  we find
 \be
  \ddot {\t n}_{i't}={1\over \rho} \dot {\t n}_{i't}+ k^2 \t n_{i't} 
  \label{dteight2}
 \ee
 The solution is
 \be
\t n_{i't}=(k\rho) [ A I_1( k\rho) + B K_1(k\rho)]
\ee
 We have at large argument $z$
 \be
 I_1(z)\sim {e^z\over \sqrt{2\pi z}}(1-{3\over 8z}+\dots), ~~~K_1(z)\sim \sqrt{\pi\over 2z}e^{-z}(1+{3\over 8z}+\dots ..)
\ee
Thus we set $A=0$. At small $z$, we have
\be
I_1(z)\sim {z\over 2}+{z^3\over 16}+\dots, ~~~K_1(z)={1\over z}+{z\over 2}[\log {z\over 2}+\gamma-\h]+\dots
\ee
Then the solution at small $k\rho$ has the form
\be
\t n_{i't}=c_{i't}
\ee

 \subsubsection{$a=1, b= t$}

 From (\ref{dttwo}) we find  ${}^{(d)}R_{1t}=0$. Using this in (\ref{dtone}) for $a=1, b=t$, and expressing in terms of  Iwasawa variables,  we find
 \be
  \ddot {\t n}_{1t}={1\over \rho} \dot {\t n}_{1t} 
  \label{dteight3}
 \ee
 The solution is
\be
 \t n_{1t}=c_{1t}^{(1)}+c_{1t}^{(2)}\rho^2
 \label{dtsix3}
 \ee
 The momentum constraint (\ref{zzxone}) gives $c_{1t}^{(1)}=0$. Requiring $\t n_{1t}\r 0$  at large $k\rho$ we get $c_{1t}^{(2)}=0$. Thus $\t n_{1t}=0$.

 \subsubsection{$ a=1, b=1$} 
 
 From (\ref{dttwo}) we find ${}^{(d)}R_{11}=- k^2 \t\beta_1+ k^2 \sum_a \t\beta_a$. Using this in (\ref{dtone}) for $a=1, b=1$ gives
  \be
  \ddot{\t\beta}_{1}=-{1\over \rho} \dot {\t\beta}_{1}- k^2 \t\beta_1+ k^2 \sum_{a=1}^d \t\beta_a
  \label{dteight4}
 \ee
 This equation involves all the $\t\beta_a$. It is simpler to get an alternative equation for $\t\beta_1$ by using the constraints.  Differentiating the momentum constraint (\ref{dtfour}) and using this constraint again to eliminate $\dot{\t\beta}_t$ we get
  \be
\ddot{\t\beta}_t=-\sum_{i'=2}^{d-1}\ddot{\t\beta}_{i'}+{2\over \rho^2}\t\beta_t+{1\over \rho}\sum_{i'=2}^{d-1}\dot{\t\beta}_{i'}
\label{dteight5}
\ee
 Using (\ref{dtfour}) to eliminate $\dot{\t\beta}_t$ from  (\ref{dthree2}) gives
          \be
\ddot {\t\beta}_t =-  {2\over \rho} [-\sum_{i'=2}^{d-1}\dot{\t\beta}_{i'}-{1\over \rho}\t\beta_t]   - \sum_{i=1}^{d-1}\ddot {\t\beta}_i
\label{dteight6}
 \ee
 Comparing (\ref{dteight5}) and (\ref{dteight6}) we find
 \be
\ddot {\t\beta}_1={1\over \rho}\sum_{i'=2}^{d-1}\dot{\t\beta}_{i'}
\label{dteight7}
\ee
 From (\ref{dtsix}) we have
 \be
 \sum_{i'=2}^{d-1}\dot{\t\beta}_{i'}=\left ( \sum_{i'=2}^{d-1} c_{i'} \right )  {d\over d\rho}K_0(k\rho) =-k \left ( \sum_{i'=2}^{d-1} c_{i'} \right )  K_1(k\rho) \equiv -k\bar c  K_1(k\rho) 
 \label{dteight8}
 \ee
 where we have defined $\bar c=\sum_{i'=2}^{d-1} c_{i'}$. 
 Integrating, we find\footnote{Here $G$ is the MeijerG function 
 \be
G^{m,n}_{p,q}\left(
z\;\middle|\;
\begin{matrix}
a_1, \dots a_p\\
b_1,\dots b_q
\end{matrix}
\right) = {1\over 2\pi i} \int ds {\prod_{i=1}^m \Gamma[b_i-s]\prod_{j=1}^n \Gamma[1-a_j+s]\over \prod_{k=m+1}^q \Gamma[1-b_k+s]\prod_{l=n+1}^p \Gamma[a_l-s]}z^s
\ee
We can also write the particular cases we obtain in terms of Bessel and Struve functions, but the more general MeijerG form makes it easier to extract the small and large argument limits.}
 \be
 \t\beta_1=c_1^{(1)}+c_1^{(2)} k\rho +{\bar c \over 4}  G^{2,1}_{1,3}\left(
\frac{k^2\rho^2}{4}\;\middle|\;
\begin{matrix}
{3\over 2}\\
0,0,\h
\end{matrix}
\right)
 \label{dteight9}
 \ee
 At large $k\rho$, we have
 \be
  G^{2,1}_{1,3}\left(
\frac{k^2\rho^2}{4}\;\middle|\;
\begin{matrix}
{3\over 2}\\
0,0,\h
\end{matrix}
\right)\approx 2\pi k \rho + O\left (e^{-k\rho}\right )
\label{dteight10}
\ee
Thus to get vanishing of $\t\beta_1$ at large $\rho$ we need
\be
c_1^{(1)}=0, ~~~c_1^{(2)} =-{\pi\over 2}\bar c
\label{dteight11}
\ee
Thus we get
\be
 \t\beta_1= -{\pi\over 2}\bar c k\rho +{\bar c \over 4}  G^{2,1}_{1,3}\left(
\frac{k^2\rho^2}{4}\;\middle|\;
\begin{matrix}
{3\over 2}\\
0,0,\h
\end{matrix}
\right)
 \label{dteight9p}
 \ee
At small $\rho$ we have
\bea
 G^{2,1}_{1,3}\left(
\frac{k^2\rho^2}{4}\;\middle|\;
\begin{matrix}
{3\over 2}\\
0,0,\h
\end{matrix}
\right)\approx  4\Big   ( \log[{k\rho\over 2}]+\gamma+1\Big ) + O[(k\rho)^2\log(k\rho)] 
\label{dteight12}
\eea
where $\gamma$ is the Euler constant.  Thus at small $k\rho$ we get
\be
\t\beta_1\approx \bar c \left [ \log\left ( {k\rho\over 2}\right)+(\gamma+1)\right ]
\label{dteight13}
\ee
where $\bar c=\sum_{i'=2}^{d-1} c_{i'}$.

\subsubsection{$a=t, b=t$}

 From (\ref{dttwo}) we find  ${}^{(d)}R_{tt}=-k^2\rho^2 \t\beta_t$. Using this in (\ref{dtone}) for $a=t, b=t$,  we find
      \be
   \ddot {\t\beta}_t     =  -{2\over \rho} \dot{\t\beta}_t  -  {1\over \rho} (\sum_{i=1}^{d-1} \dot {\t\beta}_i) +  k^2\t\beta_t
   \label{dthone}
 \ee
 Using the  relation (\ref{dthree2}) derived from the Hamiltonian constraint, this gives
  \be
 \t\beta_t= {1\over \rho k^2} (\sum_{i=1}^{d-1} \dot {\t\beta}_i)- {1\over k^2}\sum_{i=1}^{d-1}\ddot {\t\beta}_i
 \label{dthtwo}
 \ee
 Using (\ref{dtfive}),\,(\ref{dteight7}) for $\t\beta_{i'}, \t\beta_1$ we find
     \be
   \t\beta_t={1\over k^2\rho} (\sum_{i=1}^{d-1} \dot {\t\beta}_i) - \sum_{i'=2}^{d-1}\t\beta_{i'}
   \label{dthtwo1}
 \ee
Thus we can obtain $\t\beta_t$ from the expressions for the $\t\beta_i, \, i=1,\dots (d-1)$ found above. Since these $\t\beta_i$ vanish at infinity, $\t\beta_t$  will vanish at infinity.  A simpler way to find $\t\beta_t$ is to solve  the momentum constraint (\ref{dtfour}). Requiring the exponential decay of $\t\beta_t$ at large $\rho$, we get
\be
\t\beta_t=\frac{1}{4} \bar c k \rho
   G_{1,3}^{2,1}\left({k^2\rho^2\over 4}|
\begin{array}{c}
 0 \\
 -\frac{1}{2},\frac{1}{2},-1
   \\
\end{array}
\right)-\bar c {\pi\over 2k}{1\over \rho}
\label{dfone}
\ee
At small $\rho$ we  find
\be
\t\beta_t\approx {\bar c} \Big [1 -{\pi\over 2 k\rho} \Big ]
\label{dftwo}
\ee

\subsubsection{The velocities $\dot{\t\beta}_a$}

Let us perform a simple check of our linear analysis. Rindler space has the Kasner exponents $\bar p_t=1, \, \bar p_i=0, \, i=1, \dots (d-1)$. Consider a small perturbation to these Kasner exponents
\be
p_a=\bar p_a+\epsilon \t p_a, ~~~a=1, \dots d
\label{dfthree}
\ee
The Kasner constraint $\sum_{a=1}^d p_a=1$ gives
\be
\t p_t +\sum_{i=1}^{d-1} \t p_i=0
\label{dffour}
\ee
The Kasner constraint $\sum_{a=1}^d p_a^2=1$ gives
\be
(1+\epsilon\t p_t)^2+\sum_{i=1}^{d-1}(\epsilon \t p_i)^2=1, ~~~\Rightarrow ~~~\t p_t=0
\label{dffive}
\ee
where we dropped  terms of order  $\epsilon^2$.  (\ref{dffour}) then gives
\be
\t p_1=-\sum_{i'=2}^{d-1} \t p_{i'}
\label{dfsix}
\ee
If we use (\ref{bthir}) to compute the $p_a$ from the  $\tilde \beta_a$ that we obtained in our linear analysis, then we find that (\ref{dfsix}) is satisfied.

\subsection{Summary of linear behavior}

Let us summarize the results of our analysis of the linear region. We will now define this region more precisely, and then summarize the behavior of various components of the metric in this region.

\subsubsection{The linear region}

We assume that we are working with an extremely compact ECO.  Thus the  surface of the ECO  has a radius $R_{ECO}$ that is only a little larger than the Schwarzschild radius $r_0$ for the given mass $M$ of the ECO: i.e., $R_{ECO} -r_0\ll r_0$.  We are considering a region close to the ECO surface, where the angular directions can be assumed to be planar, described by Cartesian coordinates $x^1, \dots x^{d-1}$.  We define a radial coordinate $\rho$ which measures proper distance in the radial direction,  with increasing values of $\rho$ as we go outwards.  The ECO surface is rough, and the BKL-type oscillations cause the metric to vary rapidly near this surface, so we cannot choose a convenient origin for $ \rho$ by setting $\rho=0$ at the ECO surface. Instead we choose a sphere of radius $R_{max}$ far from the surface and define $\rho=\rho_{max}$ at that sphere.  Using this radial coordinate, we set up the near surface metric in the gauge (\ref{xone}).  At leading order the origin of the coordinate $\rho$ is chosen to make the metric agree with the Rindler form (\ref{ten}). The BKL evolution looks at the metric in the infinitesimal neighborhood of a particular transverse point $x$.  We  will note in sec\,\ref{secshift} below that at any given value of the angular coordinates,   we should redefine  $\rho$ at the next order in perturbation theory by including a  small constant shift; this simplifies  the functional dependence of the fields on the variable $\rho$.  

Far from the ECO, its multipole moments generate perturbations to the Schwarzschild geometry (\ref{one})  that fall off to zero at infinity.  We assume that the surface of the ECO is rough at very small length scales, so that the typical multipole moment has an angular harmonic of order $l\gg 1$.  In this situation, the solution of the linear equations that is decaying at infinity is also, at leading order, the solution that is decaying exponentially in the Rindler region. To see this, recall the wave-equation in the Schwarzschild geometry is typically solved by a  `matching' procedure \cite{Page:1976df, Unruh:1976fm}. We solve the equation in the far region $r/r_0\gg 1$, and also in the near region $(r-r_0)/r_0\ll 1$. In each region we have a growing and a decaying solution, and we find the coefficients of these by requiring continuity of the value and the derivative of the field. For modes with $l\sim 1$ (and $\omega=0$ as we have here, or more generally $\omega$ small), we find that the decaying solution in the far region matches to a sum of  both  growing and decaying parts in the near region. But for $l\gg1$ as we have here, the decaying solution in the far region will match very closely to the decaying solution in the near region. This is the case because we can use a WKB approximation to find the solution in this case, and decaying solutions in the near region match very closely to decaying solutions in the far region. Thus we have chosen our linear solutions to decay exponentially in the Rindler region $(r-r_0)/r_0$.

In the region close to the ECO surface, we have taken the linear perturbations to the geometry to have the form
\be
f(k\rho)\, e^{ikx^1}
\label{yten}
\ee
Here $k\sim {l/ r_0}$. We focused on the dynamics in the region $k\rho\lesssim 1$. This corresponds to
\be
\rho\lesssim {1\over k}\sim {r_0\over l}\ll r_0
\label{qcfift}
\ee
Thus we see that the region of interest lies inside the domain where the Schwarzschild metric could be described by a Rindler metric.  For this linear region,  we define $u=\log(k\rho)$. (In the nonlinear BKL region, $u$ is defined through  (\ref{bsevenp}).) Thus the region $k\rho\lesssim 1$ corresponds to $u\lesssim 0$. In the region $k\rho\gtrsim 1$, which corresponds to $u\gtrsim 0$, we find that the linear perturbations decay away exponentially as we go outwards.

The perturbation has a strength described by numbers $c_a,\, c_{ab}$. We write $|c|$ as an estimate for the magnitude of these numbers.  In the linear regime the perturbations evolve as $\sim |c| (-\log(k\rho))$. If we just extrapolate this linear behavior, we will find that the evolution will  becomes nonlinear when 
$u<-1/|c|$. We thus define the linear region as
\be
-{1\over |c|}\lesssim u \lesssim 0
\label{xtwo}
\ee
In the region 
\be
u\lesssim -{1\over |c|}
\label{xthree1}
\ee
we will get the BKL-type nonlinear dynamics that we wish to analyze, starting from the boundary conditions set in the linear region.

There are a couple of exceptions that we should note for the above statement. The perturbations $\t n_{i't}$ approach constants as noted above, but their magnitude is much larger in a local orthonormal frame since $h_{tt}\approx -\rho^2$. Thus nonlinear behavior can start earlier than indicated by (\ref{xthree1}). Further, the perturbation
$\t \beta_t$ has a term $\sim 1/\rho$, which grows very rapidly at small $\rho$. We will see in section\,\ref{secshift} below that this term can be removed by a shift of the $\rho$ coordinate.

\subsubsection{Expressions for the metric components}\label{sec4.4.2}

We have assumed a plane-wave dependence (\ref{yten}) on the transverse coordinates for our linear perturbations. We summarize below the metric components of the linear perturbation  for this dependence (\ref{yten}).  In these expressions we suppress the factor $e^{ikx^1}$ for simplicity.   It is understood that the linear perturbation will in general be a superposition of such contributions for different $k$ and different directions in place of the direction $x_1$, and that we must take the  real part of these complex expressions to obtain the actual linear perturbation.   The resulting linear perturbation is the one that must be evolved into the nonlinear BKL regime as we go closer to the ECO surface. 

We summarize the  expressions we have obtained for the metric components:
\bea
\t\beta_{i'}&=&c_{i'} [-\log ({k\rho\over 2}) -\gamma], ~~~i'=2, \dots (d-1)\label{efour.1}\\
\t\beta_{1}&=&\bar c \left [ \log\left ( {k\rho\over 2}\right)+(\gamma+1)\right ], ~~~\bar c=\sum_{i'=2}^{d-1} c_{i'}\label{efour.2}\\
\t\beta_{t}&=&{\bar c} \Big [1 -{\pi\over 2 k\rho} \Big ] \label{efour.3} \\
 \t n_{i'j'}&=& c_{i'j'} [-\log ({k\rho\over 2}) -\gamma], ~~~i'<j', ~~i', j' = 2, \dots (d-1) \nn
 \t n_{1i'}&=&0, ~~~i'=2, \dots (d-1)\nn
 \t n_{i't}&=&c_{i't}, ~~~i'=2, \dots (d-1)\nn
\t n_{1t}&=&0
\label{efour.4}
\eea

\subsubsection{Shifting the coordinate $\rho$}\label{secshift}

This expression (\ref{dftwo}) for $\t\beta_t$ has a term of the form $\sim 1/\rho$, which is different from the form $a+b\log \rho$ that we have obtained for the other components of the perturbation. But as we will see now, we can remove the $1/\rho$ term by a shift of the $\rho$ coordinate.  At small $\rho$, we focus on the neighbourhood of one point in the space transverse to $\rho$. Thus the coordinate $x^1$ in (\ref{yten}) can be replaced  by a fixed value ${\bar x}^1$.   Ignoring the phase $Exp[i k {\bar x}^1]$, we have
\be
e^{2\beta_t}=e^{2\bar\beta_t+2\t\beta_t}\approx \rho^2 \Big ( 1+2{\bar c}  [1 -{\pi\over 2 k\rho}  ] \Big ) 
\label{qcten}
\ee
where we note that $\bar c\ll1$ since the perturbation $\t\beta$ is small. Let us now define a shifted  radial coordinate as
\be
\rho_{new}=\rho-\delta
\label{qcfourt1}
\ee
where $\delta$ is small. Then we get
\be
e^{2\beta_t}\approx (\rho_{new}+\delta)^2 \Big ( 1+2{\bar c}  [1 -{\pi\over 2 k\rho}  ] \Big ) \approx \rho_{new}^2\Big ( 1+{2\delta\over \rho_{new}} +2{\bar c}  [1 -{\pi\over 2 k\rho_{new}}  ] \Big ) 
\label{qcel}
\ee
where we have dropped terms of quadratic order in the small parameters. (This approximation also enabled us to replace $\rho\r\rho_{new}$ in the last term on the RHS in (\ref{qcel}).) We now see that if we choose
\be
\delta = \bar c {\pi\over 2k}
\label{qctw}
\ee
then we get
\be
e^{2\beta_t}\approx \rho_{new}^2 ( 1+2{\bar c} )
\label{qcthir}
\ee
which gives
\be
\t\beta_t=\bar c
\label{qcfourt}
\ee
This expression for $\t\beta_t$  is indeed of the form $a+b\log \rho$, with $a=\bar c$ and $b=0$. Note that the shift (\ref{qcfourt1}) does not affect the  $\beta_i$, since $\bar\beta_i=0$, and the shift (\ref{qcfourt1}) generates a change in the $\t\beta_i$ that is second order in the strength of the perturbation. 

The shift (\ref{qcfourt1}) has a simple physical interpretation. In the case of cosmology,   the metric in synchronous gauge (\ref{aonepre}) allows a shift $t\r t-\delta$; i.e., there is no natural choice of the origin of time $t$.  The Kasner solutions involve the expressions $t^{2p_i}$, and these do select a special origin of time where the solutions become singular. Similarly, for our radial BKL evolution, the metric form  (\ref{xone}) allows a shift $\rho\r\rho-\delta$. How should we choose the origin of $\rho$? We have followed the linear perturbation inwards from infinity, where  these perturbations had to vanish. Thus it would appear natural to choose the parameters $c_a, c_{ab}$ governing the strength of the linear perturbations at some given radius $r=R$ of the angular sphere, for all values of the angular coordinates $\Omega$ on this sphere. But the  surface of the ECO is `bumpy':  this surface lies at different values of $\rho$ for different angular positions. Thus the BKL type singularity will lie at a different radial position in different angular directions. The shift (\ref{qcfourt1}) tells us how much to move the radial coordinate  so that the BKL-type behavior occurs at a place determined by the location of  the local ECO surface.  Note that the linear analysis was done in the neighborhood of one angular direction, and so this shift $\delta$ depends on the angular coordinates $\{\Omega\}$. 

In what follows we will assume that the radial coordinate has been shifted as in (\ref{qcfourt1}),(\ref{qctw}). We will  drop the subscript on $\rho$, just writing $\rho$ in place of $\rho_{new}$.

\subsubsection{Correcting the velocities at second order}

The above analysis has been linear in the perturbation. We will use such a linear perturbation as an initial condition for the nonlinear BKL analysis to follow. But as we will now note, it is helpful to add a particular quadratic order correction  to these linear perturbations, and to use the corrected initial conditions for the nonlinear evolution.  

Consider the evolution in a Kasner regime.  The velocities $\beta'_a$ satisfy the constraint  (\ref{bfourt}).  The metric (\ref{asone}) on space of velocities then says that the vector $\beta'_a$ is null: $\beta'\cdot\beta'=0$.  (We have $\beta'_{a}=\dot\beta_a {d\rho\over du}$, so we also have $\dot\beta\cdot\dot\beta=0$. )

Now consider the velocities obtained in (\ref{efour.1})-(\ref{efour.4}), with the corrected value for $\t\beta_t$ in (\ref{qcfourt}). We have
\be
\beta'_{i'}=-c_{i'}, ~i'=2, \dots (d-1), ~~~\beta'_1=\bar c=\sum_{i'=2}^{d-1} c_{i'}, ~~~\beta'_t=1
\ee
We find that 
\be
\beta'\cdot \beta'=\sum_{i'=2}^{d-1} c_{i'}^2+\bar c^2\ne0
\ee
This is expected, since the linear analysis does not keep terms of order $|c|^2$.  It will be helpful to add a small correction of order $|c|^2$ to the velocities in (\ref{efour.1})-(\ref{efour.3}) to obtain $\dot\beta\cdot \dot\beta=0$.  We change $\beta'_1$ by shifting its value from $\bar c$ to $ \hat {\bar c}$ defined through
\be
 \hat {\bar c}= \sum_{i'=2}^{d-1} c_{i'}+\delta, ~~~\delta={ \sum_{i'=2}^{d-1} c_{i'}^2+\bar c^2\over 2(1-\bar c)}
\label{xthree}
\ee
With these corrected initial conditions, we will have  $\beta'\cdot \beta'=0$ in the initial conditions that we will use for evolution in the nonlinear region.  (We do not shift $\bar c$ in the values of $\t\beta_1, \t\beta_t$; such a shift would just amount to a  rescaling of $x^1, t$ coordinates.)

\section{The BKL type behavior at small $\rho$}\label{sec5}

We have set up the differential equations that govern radial evolution in section\,\ref{sec3},  and in section\,\ref{sec4} we have found the boundary conditions that arise from the requirement that the perturbations to Schwarzschild  die  off at spatial infinity. We will now turn to the nature of the metric following from our equations as we evolve  towards the ECO surface.  The details of the metric depend on the choice of multipole moments describing the perturbation in the linear region at $k\rho\gg1$;  the effect of these moments at the point under consideration is encoded in the constants $c_a, c_{ab}$ in (\ref{efour.1})-(\ref{efour.4}).  The values of these constants are arbitrary numbers for us. Thus we will begin with a qualitative discussion of the expected evolution for generic values of the constants  and then give an explicit example of the evolution for some specific choices of the constants.

Before proceeding, we make an observation about the strength of the multipole moments. We are looking at multipole moments with $l\gg1$. Such moments fall off exponentially as $Exp[-k\rho]$ in the outer part of the Rindler region, where $k\sim {r_0\over l}$. Thus the perturbations to Schwarzschild from such multipole moments is very small at $r\gtrsim r_0$, even if these moments are large close to the ECO surface. 

Now consider the situation closer to the ECO surface, at the location $k\rho\sim 1$. There are two possibilities:

\b

(i) At this location $k\rho\sim 1$, the strength of the perturbation is small; i.e., $|c_a|\ll 1, ~|c_{ab}|\ll 1$. In this case we have a linear region where the growth of the perturbation towards smaller $\rho$ is given by (\ref{efour.1})-(\ref{efour.4}). 

\b

(ii) At this location $k\rho\sim 1$, we have $|c_a|\gtrsim 1, ~|c_{ab}|\gtrsim 1$. In this case we will not have a linear region (\ref{efour.1})-(\ref{efour.4}); instead the exponential decay at $k\rho\gtrsim 1$ may join onto a nonlinear region exhibiting BKL-type oscillations. Note that the perturbation will still be small at $r\gtrsim r_0$ due to the exponential fall-off at the outer edge of the Rindler region, so this case does not contradict the fact that we need small multipole moments at infinity to match with observations of black holes.

\b

For an analytical understanding of BKL behavior near the ECO surface, it is convenient to work with small perturbations as in (i) above. But for a numerical computation of BKL bounces, we can be in either situation (i) or (ii). In the numerical example studied in section\,\ref{secexample} below, we will choose moderately large values of the $c_a$, with $|c_a|\sim 0.1$. 

\subsection{The qualitative nature of the evolution}\label{sec5.1}

We proceed in the following steps:

\b

(A) First consider the cosmological BKL evolution described by the metric (\ref{aonepre}).  Let us neglect the time evolution of the off-diagonal variables \(N_{ab}\), retaining their spatial dependence in the curvature coefficients $C^a{}_{bc}$. We thus focus on the evolution of the $\beta_a$. The $\beta_a$ evolve approximately linearly in the logarithmic time coordinate  $u$ as in (\ref{atw}), until they reach a wall in the potential created by the existence of curvature in the directions $x^a$. This curvature is encoded in the coefficients $C^a_{bc}$ defined in (\ref{atwentyq}). One assumes that these coefficients take random values, all of the same order. The coefficient $C^a_{bc}$ contributed a term to the potential which is of the form
\be
V\sim \left |C^a_{bc}\right |^2 e^{2 w\cdot\beta}, ~~~~w\cdot\beta=2\beta_a+ \sum_{f\ne a, b, c}  \beta_f
\label{eone}
\ee
When $w\cdot\beta\ll 0$, the potential is ignorable, and we have the linear evolution (\ref{atw}).  The region with $w\cdot\beta\gg 0$ is deep inside the potential wall. Thus we place a wall at the location  $w\cdot\beta= 0$, and reflect the velocities of the $\beta_a$ at this wall as described in (\ref{athone}),\,(\ref{athonep}). 

\b

(B) The situation is similar in our case where the evolution is in a radial direction $\rho$ in place of the timelike direction $t$, but with one important difference. One of the directions $x^a$ is now time $t$, which appears in the metric with a signature $\eta_t=-1$. Now we have different possible behaviors for the wall, depending on whether the timelike coordinate is one of the $a,b,c$ appearing in $C^a_{bc}$, or whether it is in the remaining set $x^f, \, f\ne a,b,c$. The former possibility still gives potential walls of the type (\ref{eone}), and are described in cases B, D considered in section\,\ref{sec3.3}. But the latter possibility, described as case A, has an {\it opposite} sign for the potential. Thus we get a potential `cliff' rather than a potential wall. If the evolution heads towards this cliff, then we get a runaway behavior for some of the  $\beta_a$, as opposed to a reflection.  Our goal is to follow the evolution until we reach this runaway behavior.  

\b

(C) Let us now recall the initial conditions for our evolution.  At  $k\rho\gtrsim 1 $, we have seen that the perturbation will die off.  Thus the metric in this region will   approach  the Schwarzschild metric (\ref{one}). For $kr_0\gg1$, this region $k\rho\gtrsim 1 $ starts deep inside the  near horizon region $\rho/r_0\ll1$, where the Schwarzschild metric can be approximated by Rindler space. Rindler space is described by the Iwasawa variables (\ref{dninet}), which correspond to Kasner indices (\ref{el}).  In the language of BKL dynamics, these values for the Kasner indices (\ref{el}) correspond to a `cusp' in $\beta_a$ space. Thus starting with exactly these values for the Kasner indices leads to no change in the indices as we move towards smaller $\rho$. This is of course just the statement that Rindler space is an exact  solution of Einstein's equations all the way to $\rho=0$.  

It is helpful to understand this solution in the language of BKL walls.  Consider the quantity $w\cdot \beta$ which appears in the exponent in  (\ref{eone}). With the Kasner indices of Rindler space, the only $\beta_a$ which varies is $\beta_t$, and we have $Exp[2\beta_t]=\rho^2$. This expression tends to zero as we evolve towards $\rho\r0$.  Thus at the outer edge of the Rindler region the potential $V$ in (\ref{eone})  does not become large, and we do not feel the effect of any curvature walls. 

But with the linear perturbations studied in section\,\ref{sec4}, we will have slight departures from the Kasner indices (\ref{el}), and the indices will then evolve over the space of allowed index sets. Since we start close to a cusp, the Kasner indices stay trapped near the cusp for several bounces; this behavior is sometimes called `chatter'. The motion then escapes the corner of $\{ p_a\}$ space defined by the cusp and  bounces off other walls. In our case there is also a `cliff', as noted in (B) above, and the evolution can take us over this cliff.

\b

(D) Let us now discuss the initial conditions on the radial evolution of the $\beta_a$.  We need the initial values and also the initial radial velocities of the $\beta_a$. The initial Kasner indices $p_a$  encode the initial velocities $\beta'_a$ through relations like (\ref{bthir}).  The requirement that the perturbation decay at infinity provides relations between the initial values of $\beta_a$ and initial velocities of the $\beta_a$, through  (\ref{efour.1})-(\ref{efour.3}). We also have to consider values and initial velocities for the off-diagonal components of the metric, which are given by the $n_{ab}$; again we have similar relations between the initial values and initial velocities of these variables, given in (\ref{efour.4}).

Consider the expression for $\t\beta_{i'}$ in (\ref{efour.1}). In the region $k\rho\ll 1$ where we set our initial conditions, we have $-\log ({k\rho\over 2})\gg 1$, and thus $-\log ({k\rho\over 2}) -\gamma\gg 1$. The velocity of ${d\over du} {\t\beta}_{i'}\equiv {\t\beta}'_{i'}$ is given by
\be
{\t\beta}'_{i'}=\dot{\t\beta}_{i'} {d\rho\over du}= -c_{i'} 
\label{efive}
\ee
where we have used $u\approx \log\rho$. Thus we see that if the value of $\t\beta_{i'}$ is positive (i.e. $c_{i'}$ is positive) then the velocity is negative, which means that $\t\beta_{i'}$ grows in the direction of smaller $\rho$.  (We can also see this from the full expression $\t\beta_{i'}=c_{i'}K_0(k\rho)$. The function $K_0(x)$ decreases monotonically with $x$ in the region $x>0$. So at any point $x>0$,  the slope ${d\over dx}K_0$ will be negative.)

We now note that the evolution towards smaller $\rho$ in the linear region does not take us towards any symmetry walls. Suppose we set the initial condition at a point $\rho=\rho_1$ in the linear regime. From (\ref{efour.1}) and (\ref{efive}) we see that the ratio of the slope ${\t\beta}'_{i'}$ to the value  $\t\beta_{i'}$ is independent of the strength of the perturbation $c_{i'}$.  With this information, we can compare the evolution of two different $\t\beta_{i'}$.  The directions $i'$ with the larger value of $\t\beta_{i'}$  will also be the direction with the  larger rate of growth of $\t\beta_{i'}$ (we are looking at the growth as we go towards smaller $\rho$, while still staying in the linear region).  Thus in the linear region the values of the $\t\beta_{i'}$ will diverge away from each other, and we will not approach a symmetry wall.  

From (\ref{efour.2}) we see that the ratio of velocity to value for $\t\beta_1$ is also determined by the falloff conditions at large $\rho$.  Since we are looking at $k\rho\ll1$, the value is mainly determined by the $\log$ term and not  by the additive constant $\gamma+1$. Thus we have, to leading order, the same  velocity to value ratio for $\t\beta_1$ that we had for the other $\t\beta_{i'}, \, i'=2, \dots (d-1)$.  Thus the above statement about not approaching any symmetry walls in the linear regime holds for $\t\beta_1$ as well.  Note that the overall strength of this perturbation $\bar c$ is related by the constraints to the  value of $\t\beta_{i'}$. 

The variables $\beta_i, \, i=1, \dots (d-1)$ are small, since the parameters $c_i$ are assumed to be small. For $\beta_t$, however, we have a nonzero value at leading order
\be
\beta_t=\log (k\rho) +\t\beta_t
\label{esix}
\ee
In the region $k\rho\ll1$, we have $\beta_t\ll 0$, and the velocity 
\be
\beta'_t= \dot\beta_t {d\rho\over du} \approx 1
\ee
Thus $\beta_t$ is very negative at the point $\rho_1$ where we set our initial conditions, and decreases quickly as we go inwards towards smaller $\rho$.  Thus in the linear region we will not hit any symmetry walls involving $\beta_t$ either.

To summarize, for the single-mode perturbations considered above, and for generic values of their coefficients, the leading logarithmic evolution separates the diagonal scale factors rather than bringing them together. Thus we do not expect symmetry-wall interactions to dominate the initial evolution in this approximation.

Note that the off-diagonal terms contained in the matrix $N$ can become significant before any of the $\beta_a$ become large, and take us away from the linear evolution.

\b

(E) Let us stay in the linear region, but now consider the approach towards different curvature walls.  Looking at the form of the potential (\ref{eone}), we see that there are three different cases for the strength of the potential terms:

\b

(a) The direction $t$ is not among the indices $a,b,c$ appearing in $C^a_{bc}$. In this case the potential has the form
\be
V\sim -|C^a_{bc}|^2 e^{4\t\beta_a+2\beta_t + \sum_{f\ne a,b,c,t}  2\t\beta_{f}}\sim -|C|^2 (k\rho)^2
\label{eseven}
\ee
Here we have set the coefficients $C^a_{bc}$ to all be of some order $|C|$, and noted that all the $\beta_a$ except $\beta_t$ are small in the linear region because the $c_{i'}$ are assumed to be small. Note the negative sign of the potential; this is the sign we observed in case (A) of  section\,\ref{sec3}, where we had a similar choice of the indices $a,b,c$. Since the linear region has $k\rho\ll1$, we see that such a potential term is small, suppressed by a factor $(k\rho)^2$, and getting smaller as we go inwards towards smaller $\rho$. Thus potential  terms like (\ref{eseven}) are not taking us towards a steep wall or a steep cliff  in the linear region.

\b

(b) The direction $t$ is the index $a$ appearing in $C^a_{bc}$. In this case the potential has the form
\be
V\sim |C^t_{bc}|^2 e^{4\beta_t +\sum_{f\ne b,c,t}  2\t\beta_{f}}\sim |C|^2 (k\rho)^4
\label{esevenp}
\ee
This choice of indices is similar to the choice in case (B) of section\,\ref{sec3}. The potential is positive, but vanishes as we go towards smaller $\rho$; this vanishing is even faster than the vanishing in case (a) above. Thus terms like (\ref{esevenp}) do not take us towards a potential wall in the linear region. 

\b

(c) The direction $t$ is one of the indices  $b,c$ appearing in $C^a_{bc}$. In this case the potential has the form
\be
V\sim |C^a_{tc}|^2 e^{4\t\beta_a+ \sum_{f\ne a,c,t}  2\t\beta_{f}}\sim |C|^2 
\label{esevenpp}
\ee
This choice of indices is similar to the choice in case (D) of section\,\ref{sec3}. The potential is positive, and not suppressed by a power of $\rho$ as we move inwards towards smaller $\rho$. But the curvature coefficients are themselves small, so terms like (\ref{esevenpp}) will not generate a wall until one of the variables $\t\beta$ become large. Thus we again do not find  a wall in the linear region.\footnote{Strictly speaking, to determine when the wall potential becomes relevant, we needs a comparison between the wall potential and the normal component of the Kasner velocity. In the explicit example we give in section\,\ref{secexample} below, we will find that the walls are indeed sharp.}

\b

To summarize, we find that the variables $\t\beta_a$ will continue to follow the linear evolution of (\ref{efour.1})-(\ref{efour.3}) without encountering symmetry or curvature walls, until one or more of the $\t\beta_a$ becomes of order unity. Since the $\t\beta_a$ start out as small in the linear region, we find that the BKL type behavior will not start until we get to quite a small value of $\rho$; i.e., until we get quite close to the ECO surface. Once some of the $\t\beta_a$ do become of order unity, we can feel the effects of curvature walls. The first walls we encounter will be of type (c) above, arising from coefficients of type $C^a_{tc}$, since the other walls or cliffs are suppressed by powers of $\rho$ in the linear region.

\b

(F) We now consider the nonlinear region at very small $k\rho$ where we expect BKL type behavior.  From what we saw in (E) above, the first potential effects will be those of   walls rather than cliffs. We had noted in (C) above that the Kasner indices that we start with in the linear regime are close to a cusp. Thus the first few wall interactions will give the `chatter' seen in the usual BKL analysis, where the Kasner indices $\{ p_a \}$ change by small amounts at each wall reflection. Eventually the system moves away from the cusp region, and the changes to the indices at each reflection can be large.

If all the potential interactions had the form of repulsive walls, the system would move chaotically  over the space of allowed Kasner indices, as long as the total number of spacetime directions is $d+1\le 10$. If $d+1>10$, the motion in usual cosmological BKL can eventually escape the walls, continuing further towards small $t$ with constant Kasner indices.  

But in our case we have some directions which are cliffs. These directions are those where $t$ is not  among the indices $a,b,c$ in $C^a_{bc}$. The number of such cliff terms is
\be
N_{\rm cliffs}=3~{}^{d-1}C_{3}
\ee
where we have used the fact that $a\ne b\ne c$ and that $C^a_{bc}$ is antisymmetric in $b,c$.  The total number of potential terms is
\be
N_{\rm potential}=3~ {}^{d}C_3
\ee
Thus the fraction of terms which are cliffs is
\be
{N_{\rm cliffs}\over N_{\rm potential}}={d-3\over d}
\ee
Now recall that in section\,\ref{secsymm3} we had noted two possible ways of keeping track of symmetry wall reflections.  Let us follow method (ii). Then each $\beta_a$ continues with its initial velocity past a symmetry wall, and also retains its value of $\eta_a$. Thus we can ignore the symmetry walls altogether, and focus on the curvature walls. As long as we hit only repulsive walls, the evolution will then be exactly as in the case of cosmological BKL where all $\eta_a=+1$. For $d+1\le 10$, and for general curvature perturbations, this evolution is expected to be chaotic, touching all possible curvature walls.  Thus in our case the motion will eventually reach one of the cliffs for $5\le d+1\le 10$.

Once the motion reaches a cliff, we get the runaway behavior discussed in section\, \ref{sec3.3.1}. We do not follow the evolution further in our present analysis. In the next section we will discuss some possible stringy effects which can happen when we have this runaway behavior.

\b

(G) Let us now note the behavior of the $\beta_a$ when the motion heads towards a cliff. This evolution is given by (\ref{bthreep1}),\,(\ref{btseven}),\,(\ref{bteight}). Note that we get a cliff when none of the indices appearing in $C^a_{bc}$ are timelike; i.e., $\eta_a=\eta_b=\eta_c=1$.  In the notation of section\,\ref{sec3.3.1}, this connection term is denoted $C^x_{yz}$.

From (\ref{bthreep1}) we have $\beta''_t=0,$ and  $\beta_a''=0, \, a=5, \dots d$. Using  (\ref{btseven}), we see that (\ref{bteight}) gives 
\be
\beta''_x={C^2\over 2}e^{4\beta}
\label{bteight2}
\ee
where $\beta= \beta_x + \h \beta_t+\h \sum_{a=5}^d \beta_a$. From (\ref{bthreep1}) we see that
\be
\beta''_y=-{C^2\over 2}e^{4\beta}, ~~~\beta''_z=-{C^2\over 2}e^{4\beta}
\label{bteight4}
\ee
Thus as the system goes over the cliff ($\beta\r\infty$), the metric in the  direction $x$ appearing in $C^x_{yz}$ increases towards infinity, and the metric in the directions $y,z$ shrinks towards zero. 

\subsection{An example of BKL-type evolution}\label{secexample}

Let us now give an explicit example of the dynamical evolution which is described qualitatively in section\,\ref{sec5.1} above. We proceed in the following steps:

\b

(a) We let the spacetime dimension be $4+1$; thus $d=4$ in our notation. One coordinate is the radial coordinate $\rho$, while the $4$ transverse coordinates are $x^1, x^2, x^3, x^4=t$.  
Thus $\eta_1=\eta_2=\eta_3=1, \eta_4=-1$.  

\b

(b) We will focus our attention on the  spatial point $x^1=x^2=x^3=0$.  We write the  metric  in the neighborhood of this point in the form (\ref{btwenty})
\be
ds^2=d\rho^2+\sum_{i=1}^3 e^{2\beta_i(u)}(\omega^{(i)})^2-e^{2\beta_4(u)}(\omega^{(4)})^2
\label{zzone}
\ee
For our example, we take the 1-forms as 
\be
\omega^{(1)}=dx^1+q x^3 dt, ~~~\omega^{(2)}=dx^2+ q x^1 dx^3+q x^1 dt , ~~~\omega^{(3)}=dx^3 + q x^2 dt, ~~~\omega^{(4)}=dt
\label{zztwo}
\ee
We find, at the point of interest $x^1=x^2=x^3=0$
\be
d\omega^1=q dx^3\wedge dt
\ee
\be
d\omega^2=q \omega^1\wedge dt+ q \omega^1\wedge \omega^3
\ee
\be
d\omega^3=q \omega^2\wedge dt
\ee
Using the definition (\ref{btwentyq})  we have
\be
C^1_{34}=q, ~~~C^2_{13}=q, ~~~C^2_{14}=q,~~~C^3_{24}=q
\label{zzthree}
\ee
The scalar curvature at $x^1=x^2=x^3=0$ is
\be
{}^{(d)}R={q^2\over 2}\left [- e^{2(\beta_2-\beta_1-\beta_3)} + e^{2(\beta_2-\beta_1-\beta_4)} + e^{2(\beta_3-\beta_2-\beta_4)} +e^{2(\beta_1-\beta_3-\beta_4)}\right ] 
\label{zzfour}
\ee
The Ricci tensor has diagonal components which contribute to the walls reflecting the $\beta_a$. But we also have off-diagonal terms ${}^{(d)}R^2{}_4, \, {}^{(d)}R^3{}_4$. 
The off-diagonal components of the Ricci tensor will in general generate a radial evolution of the off-diagonal variables $N_{ab}$. Thus the ansatz (\ref{zzone}),(\ref{zztwo})  does not give an exact solution of the Einstein equations.  Rather, we should consider it as an ansatz for the BKL approximation around the point $x=y=z=0$, where the diagonal elements of $R^a{}_b$ generate the wall reflections for the $\beta_a$.  

We can examine the relative importance of these off-diagonal curvature terms in the BKL approximation. 
Consider the the wall potentials $W_i$ defined below in (\ref{zztone}),(\ref{zzttwo}). 
Let $P_i=(q^2/2)\exp[2W_i]$.  Multiplying the diagonal curvature components  by $\exp[2\alpha]$, we find in the local orthonormal frame frame given by the $\omega^i$ at $x=y=z=0$
\bea
e^{2\alpha}R^{\hat 1}{}_{\hat 1}&=&P_1-P_3-P_4 \nn
e^{2\alpha}R^{\hat 2}{}_{\hat 2}&=&-P_1+P_2+P_4\nn
e^{2\alpha}R^{\hat 3}{}_{\hat 3}&=&-P_2+P_3-P_4\nn
e^{2\alpha}R^{\hat 4}{}_{\hat 4}&=&P_1+P_2+P_3
\eea
These terms govern the evolution of the diagonal variables $\beta_a$. In the orthonormal frame, the off-diagonal curvature components satisfy
\be
e^{2\alpha}R_{\hat 2\hat 4}=-\sqrt{P_3P_4},
\qquad
e^{2\alpha}R_{\hat 3\hat 4}=-\sqrt{P_1P_4}.
\ee
In the BKL approximation, we assume that at each encounter with a potential wall or cliff, one potential term $P_i$ dominates over all the others. The dominant diagonal curvature components are then of order $P_i$, while the off-diagonal curvature components are much smaller than $P_i$. Thus the off-diagonal curvature sources can be neglected to leading order in computing an isolated curvature-wall reflection.

This observation motivates neglecting these sources to leading order in computing an isolated curvature-wall reflection. The off-diagonal velocities generated by these sources may nevertheless become relevant at subsequent symmetry-wall interactions. In following the evolution below, we adopt description (ii) of section\,\ref{secsymm3}, tracking the principal Kasner directions through such interactions, and neglect possible modifications of the curvature-wall coefficients associated with changes of the transverse frame. Our example should thus be regarded as an illustration of the curvature-billiard dynamics rather than an exact solution of the full Einstein equations.

\b

(c)   In the perturbation (\ref{efour.1})-(\ref{efour.4}) we had assumed a dependence $Exp[ikx_1]$. We must take superpositions of such fourier modes, and then focus on the vicinity of one spatial point which we take as $x=0$. The logs appearing in (\ref{efour.1})-(\ref{efour.4}) had the form $\log(k\rho)$. We now choose a length scale $L$ to replace the particular fourier mode $k$,  writing $\log(\rho/L)$ in the evolution in the linear regime. Recall that functional forms in (\ref{efour.1})-(\ref{efour.4}) were valid for $k\rho\ll1$, which now gives $\rho/L\ll1$.  We choose the initial radius $\rho_0$ from where we begin our inward evolution to be given by 
\be
u_0\equiv \log (\rho_0/L)=-2
\label{hone}
\ee
We set $L=1$ in what follows; this corresponds to a uniform rescaling of coordinates at the initial point $u_0$ of our evolution.

For our case of $4+1$ dimensions, for the $\beta_a$ we can choose $c_2, c_3$. This determines $\bar c=c_2+c_3$, and fixes the initial values and velocities of all the $\beta_a$. We choose
\be
c_2=1/10=0.1, ~~~c_3=9/100=0.09
\label{htwo}
\ee
which gives $\bar c=c_2+c_3=0.19$. 
Then we find from (\ref{efour.1})-(\ref{efour.3}) and (\ref{qcfourt})
\be 
\beta_1(u_0)=-0.212, ~~~\beta_2(u_0)=0.212, ~~~\beta_3(u_0)=0.190,~~~\beta_4(u_0)=-1.810
\label{hsix}
\ee
The variable $\delta$ defined in  (\ref{xthree}) is $\delta=271/8100=.0334$. The Kasner velocities have the form
\be
(\beta'_1, \beta'_2, \beta'_3, \beta'_4)=(\bar c+\delta, -c_2,-c_3, 1)=({181\over 810}, -{1\over 10}, -{9\over 100}, 1)=(0.224, -0.1, -0.09, 1)
\label{zzfive}
\ee
where the relation $\beta'_4(u_0)=1$ captures the fact that at leading order  we have a nonzero value of $\bar\beta_4=\log(\rho/L)$.  \footnote{We have used our linear analysis of section\,\ref{sec4} to motivate the initial choices of variables. But the values we have taken for the initial perturbations are moderately large, so they do not strictly fall within the linear approximation. This will not matter for the analysis below since we will solve for the full nonlinear motion with these initial conditions (in the sharp wall approximation). If we had taken smaller values for the initial perturbations, then as noted in point (C) of section\,\ref{sec5.1}, the first several bounces would give a `chatter' that takes us from the regime of linear perturbations towards the nonlinear regime. We have avoided presenting these `chatter' reflections by starting with a larger initial perturbation.}

\b

(d) We now locate the walls for our example. The wall potential is, using (\ref{zzfour})
\be
e^{2\alpha} {}^{(d)} R= {q^2\over 2}\left [- e^{4\beta_2+2\beta_4} + e^{4\beta_2+2\beta_3} + e^{4\beta_3+2\beta_1} +e^{4\beta_1+2\beta_2}\right ] 
\label{zzseven}
\ee
We define the walls
\be
W_1=2\beta_2+\beta_3, ~~~W_2=2\beta_3+\beta_1, ~~~W_3=2\beta_1+\beta_2
\label{zztone}
\ee
and the cliff
\be
W_4=2\beta_2+\beta_4
\label{zzttwo}
\ee

\b

(e) In the constraint (\ref{bthreep}), we get no contribution from the variables $N$, at the initial point $u=u_0$, since we start with no derivatives for the $N_{ab}$.  This is the case because in our ansatz  (\ref{zzone}),(\ref{zztwo}), the 1-forms are independent of $\rho$; all $\rho$ dependence comes through the $\beta_a$. The constraint then becomes
\be
- \sum_a \dot\beta_a^2 +  (\sum_a\dot\beta_a)^2 - {}^{(d)}R=0
\label{zzsix}
\ee
We set $q=10^{-3}$ to make the spatial curvatures weak at our starting point $u=u_0$.  We find that the wall terms in (\ref{zzseven}) are $\sim 10^{-6}$. Thus they are ignorable compared to the kinetic terms of the $\beta_a$, and we are starting in a Kasner regime where all wall potentials are small.  Similarly, in   (\ref{zzsix}) we see that the potential term ${}^{(d)}R\sim 10^{-6}$ is ignorable compared to the kinetic terms. Thus the constraint  (\ref{zzsix}) implies  $\beta'\cdot\beta'\approx 0$. The initial velocities (\ref{zzfive}) have been chosen to  satisfy this Kasner constraint exactly. 

\b

(f) With this initial setup, we now follow the dynamical evolution. In a Kasner regime, the $\beta_a$ evolve linearly with $u$ as
\be
\beta_a=\beta^i_a + (u-u_0) \beta'^i_a
\label{zztwenty}
\ee
With this, we compute the value of the walls $W_1, W_2, W_3, W_4$ in (\ref{zztone}),(\ref{zzttwo}) as functions of $u$.  We find the following steps: 

(i) At the initial point $u=u_0$ we find
\be
W_1(u_0)=0.614, ~~~W_2(u_0)=0.169, ~~~W_3(u_0)=-0.213, ~~~W_4(u_0)=-1.387
\label{zztfive}
\ee
and from (\ref{zzfive}) 
\be
{dW_1\over du}(u_0)=-0.29, ~~~{dW_2\over du}(u_0)=0.044, ~~~{dW_3\over du}(u_0)=0.347,  ~~~{dW_4\over du}(u_0)=0.80
\label{zztsix}
\ee
We see that the only wall potential which increases as we go inwards (i.e., towards smaller $u$) is $W_1$. Thus we do not need to keep track of the individual wall potentials; we know that the first wall we meet will be the repulsive wall $W_1=2\beta_2+\beta_3$.  This wall has the normal $w^a=(-1, 1, 0, -1)$. Reflecting in this wall using the relation 
(\ref{aththtwo}) gives the new velocities
\be
\beta'_1=-0.067, ~~~\beta'_2=0.190 ~~~\beta'_3=-0.090,  ~~~\beta'_4=0.710
\label{zztsixp}
\ee

(ii) Using these velocities, we compute the new velocities of the walls:
\be
{dW_1\over du}=0.29, ~~~{dW_2\over du}=-0.247, ~~~{dW_3\over du}=0.057,  ~~~{dW_4\over du}=1.09
\label{zztsixpx}
\ee
We see that the only wall potential which increases as we go inwards (i.e., towards smaller $u$) is $W_2$. Thus the second wall we meet will be the repulsive wall $W_2=2\beta_3+\beta_1$. This wall has the normal $w^a=(0, -1, 1, -1)$. Reflecting in this wall  gives the new velocities
\be
\beta'_1=-0.067, ~~~\beta'_2=-0.057, ~~~\beta'_3=0.157,  ~~~\beta'_4=0.464
\label{zztsixppx}
\ee

(iii) Using these velocities, we compute the new velocities of the walls:
\be
{dW_1\over du}=0.044, ~~~{dW_2\over du}=0.247, ~~~{dW_3\over du}=-0.190,  ~~~{dW_4\over du}=0.350
\label{zztsixpp}
\ee
We see that the only wall potential which increases as we go inwards  is $W_3$. Thus the third wall we meet will be the repulsive wall $W_3=2\beta_1+\beta_2$. This wall has the normal $w^a=(1, 0, -1, -1)$. Reflecting in this wall  gives the new velocities
\be
\beta'_1=0.123, ~~~\beta'_2=-0.057, ~~~\beta'_3=-0.033,  ~~~\beta'_4=0.274
\label{zztsixpppx}
\ee

(iv) The new wall velocities are
\be
{dW_1\over du}=-0.146, ~~~{dW_2\over du}=0.057, ~~~{dW_3\over du}=0.190,  ~~~{dW_4\over du}=0.161
\label{zztsixppp}
\ee
The only wall potential which increases as we go inwards  is $W_1$. Thus the fourth wall we meet will be the repulsive wall $W_1=2\beta_2+\beta_3$.  This wall has the normal $w^a=(-1, 1, 0, -1)$. Reflecting in this wall  gives the new velocities
\be
\beta'_1=-0.023, ~~~\beta'_2=0.090, ~~~\beta'_3=-0.033,  ~~~\beta'_4=0.128
\label{zztsixppppx}
\ee

(v) The new wall velocities are
\be
{dW_1\over du}=0.146, ~~~{dW_2\over du}=-0.089, ~~~{dW_3\over du}=0.044,  ~~~{dW_4\over du}=0.307
\label{zztsixpppp}
\ee
The only wall potential which increases as we go inwards  is $W_2$. Thus the fifth wall we meet will be the repulsive wall $W_2=2\beta_3+\beta_1$.  This wall has the normal $w^a=(0, -1, 1, -1)$. Reflecting in this wall  gives the new velocities
\be
\beta'_1=-0.023, ~~~\beta'_2=0.00037, ~~~\beta'_3=0.056,  ~~~\beta'_4=0.038
\label{zztsixpppppx}
\ee

(vi) The new wall velocities are
\be
{dW_1\over du}=0.057, ~~~{dW_2\over du}=0.089, ~~~{dW_3\over du}=-0.046,  ~~~{dW_4\over du}=0.0391
\label{zztsixppppp}
\ee
The only wall potential which increases as we go inwards  is $W_3$. Thus the sixth wall we meet will be the repulsive wall $W_3=2\beta_1+\beta_2$.  This wall has the normal $w^a=(1, 0, -1, -1)$. Reflecting in this wall  gives the new velocities
\be
\beta'_1=0.023, ~~~\beta'_2=0.00037, ~~~\beta'_3=0.010,  ~~~\beta'_4=-0.0074
\label{zztsixpppppxx}
\ee
Note that the velocity $\beta'_4$, which started with the value $1$,  has now changed sign. 

(vii) The new wall velocities are
\be
{dW_1\over du}=0.011, ~~~{dW_2\over du}=0.044, ~~~{dW_3\over du}=0.046,  ~~~{dW_4\over du}=-0.0066
\label{zztsixppppppxxx}
\ee
The only wall potential which increases as we go inwards  is $W_4$. Thus the next potential we meet will be the cliff $W_4=2\beta_2+\beta_4$.

\section{Stringy physics at the ECO surface}\label{secstringy}

Our analysis of the previous sections indicates that as we approach the ECO surface, the metric starts to vary sharply with radial distance and also with angular position.  For any given angular position, some angular directions stretch and some contract, with the expanding and contracting axes changing quickly as we approach the ECO surface. This structure emerges when we assume that the classical vacuum Einstein equations $R_{\mu\nu}=0$ hold in the region of interest. 

But as we reach the ECO surface, some new physics must take over; if we just have classical Einstein's equations coupled to normal matter, then we would get gravitational collapse to the Schwarzschild solution (\ref{one}).  In this section we will comment on what this new physics could be if we assume our fundamental theory of quantum gravity to be string theory. 

In the last section we noted an important difference between radial  BKL-type evolution, and the usual BKL description of cosmology. For the cosmological case, all the potential terms are walls, reflecting the Kasner motion to new directions. But in the radial evolution near an ECO surface, one set of potential terms has the opposite sign, and act as `cliffs'. When the radial evolution reaches such a cliff, there is a runaway behavior: the metric diverges in some directions, and goes to zero in other directions.

In string theory, some of the space directions can be compact. Consider a compactification where $d_c$ spacelike directions $x^i$ are circles.   When the metric along one of these circles becomes small, we get a circle of very small radius, and when the metric along the circle becomes large, we get a circle of very large radius. In these situations, we find the following phenomena in string theory:

\b

(a) Suppose a compact circle has a very small length  $L$. Then a string that wraps this circle has a very small energy 
\be
E=T_S L={1\over 2\pi \alpha'} L
\label{gone}
\ee
where the string tension is $T_S\equiv 1/(2\pi\alpha')$.  Similarly, a $p$-dimensional brane with one direction wrapping this circle results in a $(p-1)$-dimensional brane in the noncompact directions, with tension
\be
T_{p-1}=T_p L
\label{gtwo}
\ee
Thus objects with very low energy or very low tension are produced when the size of a compact circle goes towards zero. 

\b

(b) We also get low energy states when the circle length $L$  becomes large. A graviton moving along this circle has energy in units of 
\be
E={2\pi \over L}
\label{gthree}
\ee
This energy becomes small at large $L$. The expression (\ref{gthree}) is related by T-duality to the expression (\ref{gone}). 

\b

(c) Suppose we have a compact circle of length $L$. Then we can make a Kaluza-Klein monopole by fibering this circle nontrivially over the noncompact directions. The energy of the KK-monopole is proportional to $L^2$, and thus becomes small at small $L$. KK-monopoles are related by dualities to the other objects described by (\ref{gone})-(\ref{gthree}).  

\b

Thus we need to think about the  physics of  circles with small or large length $L$, in the BKL-type radial evolution that we have found.

\subsection{The length of compact directions}

Let us investigate the size of compact circles in our BKL-type evolution. Consider a circle parametrized by a coordinate $y$. We will let
\be
0\le y<2\pi
\label{qcone}
\ee
Suppose the metric along the direction $y$ is $g_{yy}$. Then the length of the circle is
\be
L=2\pi (g_{yy})^\h 
\ee
Thus it appears that whenever $g_{yy}$ becomes small, we will get a circle of small length $L$ and when $g_{yy}$ becomes large, we will get a circle with large length $L$.

The situation is complicated however by the presence of  off-diagonal terms in $N_{ab}$ in our BKL-type evolution. 
To analyze this issue, we focus of two compact directions which we assume to be circles, \footnote{A similar analysis appeared in \cite{Dienes2002}. The mathematical properties of irrationals used here were noted in \cite{Dani1985}.} so that we have a torus $T^2$.  The coordinates along the two directions of this $T^2$ will be called $y_1, y_2$, with ranges
\be
0\le y_1<2\pi, ~~~0\le y_2<2\pi
\label{gfive}
\ee
We describe the metric along this $T^2$ using the Iwasawa form described in sec.\,\ref{sec2}
\be
ds^2=A_1^2(dy_1+N_{12} dy_2)^2 + A_2^2 dy_2^2
\label{gsix}
\ee
Thus we write
\be
g_{ij}=\begin{pmatrix}A_1^2 & A_1^2  N_{12}\\ A_1^2 N_{12} & A_1^2 N_{12}^2+A_2^2\\ \end{pmatrix}
\label{gseven}
\ee
and the inverse metric is
\be
g^{ij}=\begin{pmatrix}  {1\over A_1^2}+{N_{12}^2\over A_2^2} & -{N_{12}\over A_2^2}\\ -{N_{12}\over A_2^2}& {1\over A_2^2} \\ \end{pmatrix}
\label{geight}
\ee
The determinant  of the metric is $\sqrt{g}=A_1A_2$. We write $A_1=e^{\beta_1}, \, A_2=e^{\beta_2}$. 

The two cycles of the torus generate a lattice of vectors which give the possible cycles along which we can wrap a string. The cycle along the direction $y_1$ is $(1,0)$,  and the  cycle along the direction $y_2$ is $(0,1)$. The general cycle has the form $\vec q=(q^{(1)}, q^{(2)})$, where $q^{(1)}, q^{(2)}$ are integers.  The length of this cycle is
\be
L_{\vec q}^2= (2\pi)^2q^i q^j g_{ij}
= (2\pi)^2\Big (A_1^2 [q^{(1)}+N_{12} q^{(2)}]^2 +A_2^2 (q^{(2)})^2\Big )
\label{gnine}
\ee
To illustrate the effect of the off-diagonal terms,  let us set $\beta_1=-\beta_2$ for simplicity.  Then consider the limit  $\beta_1\r\infty $ and $\beta_2=-\beta_1\r -\infty$. This gives
\be
 A_1\r\infty, ~~~~\, A_2={1\over A_1}\r 0
 \label{gel}
 \ee
 If we did not have the off-diagonal term $N_{12}$, then in this limit the length of the cycle $(1,0)$ would go to  infinity and the length of the cycle $(0,1)$ would go to zero.  Thus we would get light branes wrapping the $(0,1)$ cycle. But in the presence of the term $N_{12}$, we need to be more careful. There are three cases:
 
 \b
 
 (i) Suppose $N_{12}$ is a rational number. Then we will have 
 \be
q^{(1)}+N_{12} q^{(2)}=0 ~~~\Rightarrow~~~N_{12}=-{q^{(1)}\over q^{(2)}}
\label{gfift}
\ee
for suitable $q^{(1)}, q^{(2)}$. Then we will get in the limit (\ref{gel})
\be
L_{\vec q}^2\approx  (2\pi)^2A_2^2 (q^{(2)})^2 \r 0
\label{gten}
\ee

\b

(ii) Suppose $N_{12}$ is an `badly approximable irrational'. In this case we get   $|q^{(1)}+N_{12} q^{(2)}|\ge  {c\over |q^{(2)}|}$, for some constant $c>0$, no matter how large we take $q^{(2)}$. Substituting this bound   in (\ref{gnine}), we find (using $A_2=1/A_1$)
\be
L_{\vec q}^2\ge (2\pi)^2 \Big [ c^2 A_1^2 {1\over (q^{(2)})^2}+ {1\over A_1^2} (q^{(2)})^2 \Big ]
\label{gthir}
\ee
Using the inequality $X+Y\ge 2\sqrt{XY}$, we find
\be
L_{\vec q}\ge 2\pi \sqrt{2c} 
\label{gfourt}
\ee
So we see that for such values of the off-diagonal term $N_{12}$ we cannot be sure of  finding any  cycles with vanishing length  in the limit (\ref{gel}). Thus we will not get string winding modes with vanishing energy (\ref{gone})  for the situation $\beta_1=-\beta_2$. 

\b

(iii) The above mentioned `badly approximable irrationals' form a set of measure zero. For the other irrationals, we can get a bound
\be
|q^{(1)}+N_{12} q^{(2)}|<{c\over |q^{(2)}|}
\label{gtwq}
\ee
for arbitrary small $c$. Using (\ref{gnine}), we find
\be
L_{\vec q}^2= (2\pi)^2q^i q^j g_{ij}
\le  (2\pi)^2\Big (A_1^2 {c^2\over |q^{(2)}|^2} +A_2^2 (q^{(2)})^2\Big )
\label{gnineqqx}
\ee
Choosing $c=(q^{(2)})^2/A_1^2$ gives
\be
L_{\vec q}\le 2\pi \sqrt{2}\sqrt{c} 
\label{gfourtq}
\ee
so that we will find  cycles with arbitrarily small length.

\b

We can also ask if we can get any momentum modes that have vanishing energy in the limit (\ref{gel}). Since momentum modes are related by T-duality to the winding modes of strings, we would expect again that for generic $N_{12}$ there are  momentum modes with vanishing energy. But it would be good to see directly as well. Thus consider a wavefunction on $T^2$
\be
\psi= e^{i (r_{(1)} y^1 +  r_{(2)} y^2)}
\label{gsixt}
\ee
Periodicity around the cycles of the torus requires that $r_{(1)}, r_{(2)} $ be integers.  The vector $\vec r=(r_{(1)}, r_{(2)})$  gives the covariant components of the momentum. The energy of the  mode is given through
\be
E^2_{\vec r}= r_i r_j g^{ij}={1\over A_1^2}(r_{(1)})^2+{1\over A_2^2} \left ( r_{(2)} - N_{12} r_{(1)}\right)^2
\label{gsevent}
\ee
An analysis similar to the above one for winding modes shows that we again have three cases. Rational $N_{12}=r_{(2)}/r_{(1)}$ will give low energy modes in the limit 
 (\ref{gel}). There wll not be low energy modes for `badly approximable irrationals'  and  arbitrarily light modes for the other irrationals.

 Now let us see what the above arguments imply for black hole microstates.  There are two relevant issues:
 
 \b
 
 (i) In the above discussion we assumed that $\beta_1=-\beta_2$, which means that the volume of our $T^2$ was fixed as $\beta_1\r\infty$. But in the BKL-type evolution the volume of the transverse space goes towards zero as we go to smaller $\rho$. This follows from (\ref{bfthree}), where $Exp[\alpha]$ governs the determinant of the metric on the directions transverse to $\rho$.  In particular, the  compact directions will  typically, on average,   become smaller as we go inwards towards the ECO surface.
 
If the average size of the compact directions gets smaller as we go inwards, we can expect that branes wrapping these directions will acquire lower tensions in general as we approach the fuzzball surface.

 \b
 
 (ii) We have seen in section\,\ref{sec4} that an important  boundary condition on our  metric comes from the requirement that the perturbations to the Schwarzschild geometry fall to zero  at $r\r\infty$. But we should also note that not every choice of linear perturbations (\ref{three}) is expected to correspond to a microstate of the black hole. This aspect was already noted in the simplest 2-charge extremal fuzzballs, where the classical geometry allowed an arbitrary conical defect angle $\gamma$, but the string theory microstates only existed for rational values $\gamma=1/n$ \cite{Maldacena:2000dr, Lunin:2001fv}. A similar situation was noted in the nonextremal 3-charge microstates of \cite{Jejjala:2005yu}, where the classical Einstein equations allowed solutions with several parameters, but actual string theory microstates were obtained only for special rational values of these parameters. Given this, it is plausible that black hole microstates arise only for those cases where off diagonal terms like $N_{12}$ in (\ref{gfift}) {\it do} take rational values at some point in the BKL-type oscillations.  At these points we will get directions that become very small. Branes wrapping these directions will acquire a very low tension, and generate stringy physics supporting the fuzzball interior.  We will incorporate this possibility into a postulate for the structure of generic fuzzballs in section\,\ref{secmodel} below.

\subsection{The behavior of stabilized moduli }

In the BKL-type behavior analyzed above, we have free Kasner motion in the intervals between the encounters with potential walls. In this Kasner motion the $\beta_a$ evolve linearly in the parameter $u$, feeling no potential.  This feature of `no potential' holds if the corresponding coordinate $x^a$ is noncompact. But if a direction $x^a$ is compact, then we can have extra terms in the effective quantum gravity Hamiltonian which stabilize the size of the compact direction. Since the radius of a compact direction  $x^a$ is given by $Exp[\beta_a]$,  a stabilized direction would have a value for $\beta_a$ which does not change with $u$.  

A compact direction whose radius is {\it not} stabilized gives rise to a massless scalar in the dimensionally reduced theory. Given that we do not see massless scalars in the real world, it is expected that in the corresponding string compactification all compact directions should have their moduli stabilized by an effective potential. We should therefore ask how our above analysis  is impacted by the existence of stabilized compact directions.

The compactified directions in string theory are usually taken to form a Calabi-Yau 3-fold, which has $6$ real dimensions.  In this case the complex structure moduli are stabilized by fluxes on various cycles of the  Calabi-Yau.  The Kahler moduli have a negative potential generated by nonperturbative effects. A positive potential is added in the construction of \cite{Kachru:2003aw, Kachru:2003sx}, so that the overall potential has a local minimum with positive energy, which gives de Sitter space.

For our discussion we will adopt a heuristic model of compactification where the compact directions form a torus $T^{n_c}$ where $n_c$ is the number of compact directions; the essential idea should extend to all compactifications. Let the torus be described by a metric $h_{AB}, ~~A,B=1, \dots n_c$. Moduli stabilization says that this metric is fixed to a value $h^*_{AB}$ by some potential $V_{ms}(h_{AB})$.  

The essential question we wish to address is the following. The stabilized metric $h^*_{AB}$ is typically a local minimum of the effective potential, and it is assumed that the time to tunnel out of this minimum is long. But can the violent BKL oscillations push the moduli out of the local potential well where they are trapped, into the region where they are no longer trapped by the potential? We will argue below that such a process can indeed happen, and thus all compact directions can get involved in BKL-type oscillations near the ECO surface.

We will work in 4+1 dimensions, with radial coordinate $\rho$ and transverse coordinates $x,y,z,t$. Let $z$ be a compact circle with $0\le z<2\pi$.  We can do a dimensional reduction on $z$ by writing the metric as
\be
ds^2=g_{\mu\nu} dx^\mu dx^\nu + e^{2\phi} (dz+A_\mu dx^\mu)^2
\label{xxone}
\ee
The length of the compact direction is $L=2\pi Exp[\phi]$. We define the 3+1 dimensional Einstein metric 
\be
g_{\mu\nu}^E=e^\phi g_{\mu\nu}
\label{xxtwo}
\ee
Then we get the action
\be
S={1\over 16\pi G_4} \int d^4 x \sqrt{-g_E} \Big [ R_E-{3\over 2} \p_\mu \phi \p^\mu\phi -{1\over 4} e^{3\phi}F_{\mu\nu}F^{\mu\nu} -U(\phi)\Big ]
\label{xxthree}
\ee
where we have added a moduli-stabilization potential $U(\phi)$. Let this potential have a minimum 
\be
U'(\phi_*)=0, ~~~{1\over 3} U''(\phi_*)\equiv m_z^2 >0
\label{xxfour}
\ee
Writing $\t\phi=\phi-\phi_*$, we find for small oscillations about this minimum
\be
(\square_E -m_z^2)\t\phi={1\over 4} e^{3(\phi_*+\t\phi)} F_{\mu\nu}F^{\mu\nu}
\label{xxfive}
\ee
and the equation for the gauge field 
\be
\left ( e^{3\phi} F^{\mu\nu}\right)_{;\nu}=0
\label{xxsix}
\ee

We immediately see that it is possible to have a solution where the noncompact directions $x,y,t$ undergo BKL oscillations while the compact direction $z$ stays at its minimum $\phi=\phi_*$. To obtain such a  solution we set $\t\phi=A_\mu=0$ in (\ref{xxfive}),(\ref{xxsix}). Then  the metric $g^E_{\mu\nu}$ can undergo BKL-type oscillations without modifying $\t\phi, A_\mu$.

But a generic set of perturbations to the Schwarzschild solution will have nonzero values of these fields $\t\phi, A_\mu$. In a string theory compactification, we expect the mass $m_z$ to be very large: it is set by the string scale or the planck scale. Thus the perturbations of $\t\phi$ will die off very quickly in the Rindler region, where we may assume $\phi\approx \phi_*$. But the gauge field $A_\mu$ is massless, and can have a tail in the Rindler region just like  the metric components along the noncompact directions. This does not mean that the ECO has an overall charge under $A_\mu$; it just means that locally we can have off-diagonal components $g_{iz}$, where $i=x,y,t$. If these components vary with either $\rho$ or with the transverse directions $x,y$, then we would get a nonzero local value for $F_{\mu\nu}$ in (\ref{xxfive}), which can lead to a source for $\t\phi$. We will now see that the process of BKL oscillations can make this source large, so that $\phi$ can get pushed out of its minimum (\ref{xxfour}). We will consider two examples:

\b

(A) Let us first consider the case where the source in (\ref{xxfive}) arises from a $\rho$ dependence of $A_\mu$. Let us study the dynamics using the Iwasawa variables (\ref{bfour}).  We order our transverse coordinates as $z,x,y,t$. Let there be only one off-diagonal component 
\be
N_{zi}(u)\equiv n(u),
\label{xxseven}
\ee
where $ i=x,y,{\rm or}\,  t$. Let us ignore the moduli stabilization potential, and write the Lagrangian following from the Einstein action. We get
\be
L=-\sum_a (\beta'_a)^2+\left ( \sum_a \beta'_a\right)^2-\h \eta_i e^{2(\beta_z-\beta_i) }(n')^2
\label{xxeight}
\ee
where $\eta_x=\eta_y=1, \,\eta_t=-1$. We have the conserved charge
\be
J={\p L\over \p n'}=-\eta_i e^{2(\beta_z-\beta_i)} n', ~~~\Rightarrow ~~~n'=-\eta_i J e^{-2(\beta_z-\beta_i)}
\label{xxnine}
\ee
Variation of $L$ wth respect to $\beta_z$ gives
\be
-2\beta''_z+2\alpha''+\eta_ie^{2(\beta_z-\beta_i)}(n')^2=0
\label{xxten}
\ee
We also get, as in (\ref{xxel}), the equation  $\alpha''=0$, which gives
\be
\beta''_z=\h \eta_i e^{2(\beta_z-\beta_i)}(n')^2=\h \eta_i J^2 e^{-2(\beta_z-\beta_i)}
\label{xxtw}
\ee
As an example, let $i=x$. Since we have ordered our coordinates as $z, x, y, t$, we would find in usual BKL evolution that $\beta_z>\beta_x$, and the RHS of (\ref{xxtw}) would remain bounded. But in our present case the radius of $z$ is actually stabilized, so we  $\beta_z\approx \beta_*$ for the initial stages of the radial evolution. The BKL oscillations of the noncompact directions can make $\beta_x$ large at some point, and then from (\ref{xxtw}) we get a large acceleration of $\beta_z$.  To see how this acceleration compares with the moduli stabilization potential, we look at the potential term $m_z^2$ in (\ref{xxfive}); the other terms in the equation are accounted for in (\ref{xxtw}) above with $\phi=\beta_z$. We find,
\be
\beta''_z=m_z^2 e^{2\alpha +\beta_z}\t\beta_z+\h \eta_i J^2 e^{-2(\beta_z-\beta_i)}
\label{xxtwp}
\ee
As observed above, the last term on the RHS can become large. The first term on the RHS has a factor $e^{2\alpha}$ which becomes small at small $\rho$ since $\alpha$ decreases as we go inwards. To leading order, we can set $\beta_z=\bar \beta_z=\phi_*$ in this term. Then we see that the second term on the RHS can overwhelm the first term on the RHS as we go towards the ECO surface.  Thus the stabilized modulus can get pushed out of its minimum, and engage in oscillations with the other directions. 

\b

(B) Let us now consider an example where the source in (\ref{xxfive}) arises from a dependence of $A_\mu$ on one of the transverse coordinates $x,y,t$. Consider a metric of the type (D) in section\,\ref{sec3.3}
\be
ds^2=d\rho^2-e^{2\beta_t} dt^2+e^{2\beta_x} dx^2+e^{2\beta_y} dy^2+e^{2\beta_z} (dz+Cxdt)^2
\label{xxthir}
\ee
Thus we have the gauge field $A_t=Cx$, with $F_{xt}=C$. We get a curvature wall with $C^z_{xt}=C$. We find
\be
\beta''_z=-{C^2\over 2}e^{4\beta_z+2\beta_y}
\label{xxfourt}
\ee
Restoring the potential term from (\ref{xxfive}), we find
\be
\beta''_z=m_z^2 e^{2\alpha +\beta_z}\t\beta_z-{C^2\over 2}e^{4\beta_z+2\beta_y}
\label{xxfourtp}
\ee
Again we have $\beta_z=\beta_{z*}$ in the initial stages of radial evolution, but $\beta_y$ can get large during the BKL oscillations of the noncompact directions, and this can push the stabilized modulus out of its minimum.

The above examples show that a potential stabilizing the radius of a compact circle does not require the KK gauge fields associated with this circle to vanish. The field strengths of these gauge fields act as sources for the modulus controlling the radius of the circle. During the BKL-type evolution, the expansion and contraction of the noncompact directions can greatly enhance these source terms. Further, in the logarithmic radial coordinate \(u\), the contribution of the moduli stabilization potential is multiplied by a factor which becomes small as the transverse volume density decreases. Thus it appears possible for compact directions which are stabilized far from the ECO to become involved in the BKL-type evolution near its surface. Whether this happens in a given compactification will depend on the stabilization potential and the strength and radial extent of the gauge field sources.

\subsection{A heuristic model for a generic black hole microstate}\label{secmodel}

In string theory we expect that black hole microstates are fuzzballs: horizon-sized quantum objects that have no horizon. The vast majority of fuzzball microstates that have been constructed in the past correspond to  states of extremal or near extremal holes. Let us now use our picture of BKL-type chaos near an ECO surface to conjecture a heuristic picture  for microstates of neutral holes. We describe this picture in the following steps:

\b

(A) Far from the surface of the fuzzball, the spacetime approaches the Schwarzschild geometry,  with small perturbations describing the multipole moments of the fuzzball as in (\ref{three}).  As we approach closer to the fuzzball surface, these perturbations evolve in the manner described by the linear solution (\ref{efour.1})-(\ref{efour.4}). Note that in this linear region, $g_{tt}$ becomes small as we go inwards towards smaller $\rho$,  since $\bar\beta_t=\log\rho$. Thus we reach a region of high redshift at the inner edge of this linear region.

\b

(B) As we go closer to the ECO surface, we encounter BKL oscillations of the metric components $h_{ab}$ in (\ref{xone}). The changes of the metric components are chaotic, varying rapidly with radial coordinate $\rho$ and also from one angular position to another. 

\b

(C) In the process of these oscillations, the scale factor associated with the timelike direction can stop decreasing as we go inwards and start increasing instead. Thus the monotonic increase in redshift characteristic of the Schwarzschild geometry need not persist in the nonlinear region. This behavior is compatible with the absence of a horizon in the fuzzball geometry.

\b

(D) As we go inwards towards smaller $\rho$, the BKL oscillations can encounter a cliff, where some $\beta_a$ can head to negative infinity. For suitable rational values of the $N_{ab}$, we can have a situation where a compact direction heads to zero size. Branes wrapping such a compact direction become light. While we have not considered quantum fluctuations in our present analysis, we expect that there will be  large virtual fluctuations of branes and antibranes wrapping such small circles. Thus the geometry at the inner edge of the BKL region will become very quantum and stringy.

\b

(E) Note that the quantity $\alpha=\sum_a \beta_a$ decreases as we go towards smaller $\rho$. Thus we expect that on average, the size of any given direction becomes smaller as we go inwards. In particular, the volume of the compact directions will tend to decrease as we go deeper into the fuzzball. In this sense the fuzzball has `no interior': there is a very small spatial volume in the region deep inside the fuzzball.\footnote{Note that one of the transverse directions included in $\alpha$ is time, which does not contribute to the space directions we need for our argument. Here we are assuming that due to the chaotic nature of the evolution, the overall decrease of $\alpha$ suggests a decrease in the average size of each transverse coordinate, and in particular the spatial coordinates.}

(Note that models for neutral fuzzballs have also been proposed in \cite{Bah:2021owp, Bah:2022yji, Heidmann:2022ehn, Heidmann:2025yzd}. There is a basic difference between the picture proposed here and the picture in these earlier works. A toy model for an object with no horizon can be obtained by taking a Euclidean-Schwarzschild geometry and adding a time direction \cite{Mathur:2016ffb}. But such a geometry does not allow fermions which are periodic at infinity around the compact circle of the Euclidean Schwarzcshild geometry.  (If fermions are not periodic at infinity then the spacetime  will have a nonzero cosmological constant \cite{Rohm:1983aq}.) The metrics of \cite{Bah:2021owp, Bah:2022yji, Heidmann:2022ehn, Heidmann:2025yzd} also typically have `caps' which do not allow periodic fermions at infinity.\footnote{It has been argued that suitable modifications to these geometries might allow periodic fermions.} By contrast,  in our construction above the compact directions do not `cap off'.  Instead, compact directions merely become small in the fuzzball interior, thus reducing the spatial volume to a small value in this interior. The squeezing of these compact directions arises because of the BKL-type behavior in the chaotic near-surface region which squeezes some directions while expanding others. Since compact directions do not `cap-off', we do not have the above mentioned difficulty with fermion boundary conditions.) 

\b

(F) We expect  a large number of possible configurations of the above type, due to the chaotic nature of the BKL structure. In this picture, quantizing the set of these solutions (after including the stringy excitations mentioned above) should account for the Bekenstein entropy of the Schwarzschild hole. De-exciting one such state to a state of lower energy will lead to radiation, which will become the Hawking radiation from the fuzzball. In particular, note that nonzero values of the $N_{it}$  can lead to ergoregions in the fuzzball interior. For simple examples of near extremal fuzzballs, it was found the Hawking radiation arises from ergoregion emission in such regions \cite{ChowdhuryMathur2008a, ChowdhuryMathur2008b, ChowdhuryMathur2009, ChakrabartyTurtonVirmani2015}. (As argued in \cite{Mathur:2023uoe, Mathur:2024mvo}, if the entropy of the fuzzball matches the Bekenstein entropy, and the surface of the fuzzball is at high redshift, then the spectrum of radiation from the fuzzball will automatically agree with the spectrum of Hawking radiation. There is no information paradox however, since the radiation does not arise from the process of pair creation at a vacuum horizon.)

\section{Discussion}\label{sec7}

We have examined the structure of extremely compact ECOs; i.e.  objects with high redshift (\ref{onep}) at their surface. We assumed that the classical vacuum Einstein equations $R_{ab}=0$ hold outside the surface of the ECO.  Far outside the ECO surface, the multipole moments of the ECO give perturbative corrections of the form (\ref{three}) to the Schwarzschild geometry (\ref{one}).  But closer to the ECO surface these corrections grow large and the fully nonlinear Einstein equations must be considered. 

We conjectured that the metric in this nonlinear region could be described by a BKL-type analysis, where we  replace the timelike coordinate $t$ in BKL's  cosmological ansatz with a spacelike radial  coordinate $\rho$ for the ECO.  In this picture, the metric components at different angular positions decouple from each other, and in any given angular direction $\{\theta,\phi\}$ we find a chaotic `billiard-ball' evolution of the metric in the radial direction $\rho$ as we approach the ECO surface. 

Interestingly, there is one difference between the cosmological BKL evolution and the BKL-type structure near the ECO surface, in the case where the spacetime dimensionality is larger than $3+1$. The curvature walls are captured by coefficients $C^a_{bc}$, with $a\ne b\ne c$. If the spacetime dimension is $3+1$, then the transverse directions  are $t, x_1, x_2$, and one of the indices $a,b,c$ must be the time $t$.  This situation gives a `wall' just as in the cosmological case: the equation for $\ddot\beta_a$ gets one change of sign compared to the cosmological case because the evolution in $t$ is replaced by evolution in $\rho$, and another change of sign because one index in $C^a_{bc}$ is time $t$ rather than a spacelike direction. If the spacetime dimension is larger than $3+1$, then all three indices in $C^a_{bc}$ can be spacelike, and then the $\ddot\beta_a$ change sign compared to the cosmological case; thus we get a potential `cliff' instead of a potential `wall'. When the `billiard-ball' motion reaches such a cliff, then we get runaway behavior where some directions head towards zero size and others head towards infinity. This change of sign was noted earlier in studies of BKL behavior with radial evolution, but the emphasis there was on an analysis of dynamics near the black hole singularity. Our interest, on the other hand is in the structure of spacetime as we approach the surface of an ECO which is assumed to lie just outside the {\it horizon} radius. 

In string theory we get new light  degrees of freedom when a compact circle becomes very small. The interior of the known fuzzball solutions has compact directions which squeeze to zero size to make Kaluza-Klein monopoles and antimonopoles.  Thus the presence of the chaotic BKL-type region suggests a resolution of a long-standing question about the nature of black hole microstates. Far outside the hole, the metric must approach the smooth Schwarzschild geometry. Inside the fuzzball we must have a messy quantum gravitational structure, where the compact directions do not form a direct product with the noncompact directions. But how exactly does this transition take place? If we  continue the  Schwarzschild geometry inwards to the horizon, then we stay in a region of low curvature. Thus  it is not clear how this smooth geometry would suddenly transition to a quantum gravitational region and yield a large number of microstates instead of the unique `no-hair' Schwarzschild solution. 
But our analysis suggests that there is a large class of solutions to the vacuum Einstein equations which exhibit BKL-type behavior as we approach the would-be horizon of the Schwarzschild geometry. In this chaotic region different directions  expand and  squeeze rapidly as we approach the horizon radius; further this chaotic structure is different at different angular positions.  Thus this classical chaotic region provides a natural interpolating region between the smooth Schwarzschild geometry far away and the fuzzball interior of the microstate inside the horizon radius. 

There are some obvious weaknesses in our analysis. First, recall that  the BKL ansatz in cosmology is a conjecture, rather than a rigorously derived behavior of Einstein's equations.  We note that  there are several  analytical  bounds  and also considerable numerical evidence for this conjecture. The analytical studies sometimes use the positivity of the square of the extrinsic curvature $K_{ab}K^{ab}$ in setting bounds on the ratio of space derivatives to time derivatives. For the ECO one of the coordinates $x^a$ is timelike, and  $K_{ab}K^{ab}$ is not necessarily positive.   A further difference is that the radial evolution of a stationary metric is not a standard Cauchy evolution problem. It will therefore be important to investigate the validity of the radial BKL approximation in the context of the boundary-value problem defined by the exterior geometry and the ECO surface. We hope to return elsewhere for an analytical study of bounds justifying a BKL-type approximation for the ECO case.  But for now we note that our analysis of the evolution near the walls and cliffs appears to be self-consistent, and it does appear that an analogue of the BKL picture can hold for the ECO. 

A second issue concerns the radial thickness of the region where the BKL-type dynamics is supposed to hold. In our analysis we need to assume some strength of the multipole moments of the ECO in the region $r\gg R_{ECO}$. As we move inwards, the nonlinear region starts at a radius that is determined by the strength of these multipole moments. One might argue that the fuzzball surface lies  a distance $\sim l_p$ outside the horizon radius $r=2GM$. Suppose further that the structure on this surface varies over the planck scale. Then the multipole moments will fall off rapidly if we move more than a few planck lengths outside the fuzzball surface. The nonlinear BKL-type region then becomes just a few planck lengths thick. In this situation one would not trust the classical Einstein equations in the nonlinear region, as quantum fluctuations would be as important here as the nonlinearity. We would then have to say that our BKL-type analysis gives a qualitative guide to how the smooth metric outside transitions to the stringy fuzzball interior, but we cannot describe this transition by an accurate classical analysis. 

A related issue concerns  vacuum energy.  In curved spacetime quantum fields generically have a nonvanishing vacuum energy, and this energy becomes larger when the curvature radius becomes small. When we get close to the ECO surface  the variations of the metric happen on very short radial scales, and at some point this vacuum energy can become relevant. Note that it is the backreaction of this vacuum energy that leads to the universal thermodynamics of extremely compact ECOs characterized by the condition (\ref{two}).

In spite of these difficulties, we believe that the BKL-type analysis presented in this paper is interesting to study. For an  ECO with $M/m_p\gg 1$ we expect to  find a range of strengths for the multipole moments  where the semiclassical and quantum gravitational effects mentioned above are ignorable, and the nonlinear  BKL-type dynamics describes a band around the ECO. For generic fuzzballs, this band may be narrow, and then we can consider the BKL picture as a qualitative description of the region near the fuzzball surface.

There are some obvious directions in which our analysis can be extended.  The low-energy classical limit of string theory is supergravity, so it will be important to extend the present analysis to include dilatons and antisymmetric tensor gauge fields. The effects of these fields on the cosmological BKL evolution have been extensively studied \cite{DamourHenneaux2000, DamourHenneauxNicolai2003, Damour:2009}. In the radial evolution considered here, it will be interesting to determine which of the additional potential terms generate reflecting walls and which generate cliffs, and whether these terms modify the conditions for the shrinking of compact directions.

We should also study the effect of semiclassical vacuum energy on the  BKL-type oscillations predicted by the classical field equations. In particular we would like to know if vacuum energy tends to damp out these oscillations or amplify them.

\newpage

 \section*{Acknowledgements}

The work of SF   is supported by the University of Waterloo, as well as the  Natural Sciences and Engineering Research Council of Canada, by the Government of Canada through the Department of Innovation, Science and Economic Development and by the Province of Ontario through the Ministry of Colleges and Universities at Perimeter Institute. The work of SDM is supported in part by DOE grant DE-SC0011726.  We  would like to thank Guido Festuccia and Madhur Mehta for  helpful discussions.  


\bibliographystyle{JHEP}
\bibliography{biblio}

@ARTICLE{2024arXiv241209495M,
       author = {{Mathur}, Samir D. and {Mehta}, Madhur},
        title = "{The Fuzzball Paradigm}",
      journal = {arXiv e-prints},
         year = 2024,
        month = dec,
          eid = {arXiv:2412.09495},
        pages = {arXiv:2412.09495},
          doi = {10.48550/arXiv.2412.09495},
archivePrefix = {arXiv},
       eprint = {2412.09495},
 primaryClass = {hep-th},
       adsurl = {https://ui.adsabs.harvard.edu/abs/2024arXiv241209495M}
}

@ARTICLE{2022arXiv220413113B,
       author = {{Bena}, Iosif and {Martinec}, Emil J. and {Mathur}, Samir D. and {Warner}, Nicholas P.},
        title = "{Fuzzballs and Microstate Geometries: Black-Hole Structure in String Theory}",
      journal = {arXiv e-prints},
         year = 2022,
        month = apr,
          eid = {arXiv:2204.13113},
        pages = {arXiv:2204.13113},
          doi = {10.48550/arXiv.2204.13113},
archivePrefix = {arXiv},
       eprint = {2204.13113},
 primaryClass = {hep-th},
       adsurl = {https://ui.adsabs.harvard.edu/abs/2022arXiv220413113B}
}

@article{Mathur:2009hf,
    author = "Mathur, Samir D.",
    editor = "Uranga, A. M.",
    title = "{The Information paradox: A Pedagogical introduction}",
    eprint = "0909.1038",
    archivePrefix = "arXiv",
    primaryClass = "hep-th",
    doi = "10.1088/0264-9381/26/22/224001",
    journal = "Class. Quant. Grav.",
    volume = "26",
    pages = "224001",
    year = "2009"
}

@article{Mathur:2023uoe,
    author = "Mathur, Samir D. and Mehta, Madhur",
    title = "{The universality of black hole thermodynamics}",
    eprint = "2305.12003",
    archivePrefix = "arXiv",
    primaryClass = "hep-th",
    reportNumber = "pub.1160810962",
    doi = "10.1142/S0218271823410031",
    journal = "Int. J. Mod. Phys. D",
    volume = "32",
    number = "14",
    pages = "2341003",
    year = "2023"
}

@article{Mathur:2024mvo,
    author = "Mathur, Samir D. and Mehta, Madhur",
    title = "{The universal thermodynamic properties of extremely compact objects}",
    eprint = "2402.13166",
    archivePrefix = "arXiv",
    primaryClass = "hep-th",
    doi = "10.1088/1361-6382/ad869e",
    journal = "Class. Quant. Grav.",
    volume = "41",
    number = "23",
    pages = "235011",
    year = "2024"
}

@article{Maldacena:2015waa,
    author = "Maldacena, Juan and Shenker, Stephen H. and Stanford, Douglas",
    title = "{A bound on chaos}",
    eprint = "1503.01409",
    archivePrefix = "arXiv",
    primaryClass = "hep-th",
    doi = "10.1007/JHEP08(2016)106",
    journal = "JHEP",
    volume = "08",
    pages = "106",
    year = "2016"
}

@article{Hawking:1975vcx,
    author = "Hawking, S. W.",
    editor = "Gibbons, G. W. and Hawking, S. W.",
    title = "{Particle Creation by Black Holes}",
    doi = "10.1007/BF02345020",
    journal = "Commun. Math. Phys.",
    volume = "43",
    pages = "199--220",
    year = "1975",
    note = "[Erratum: Commun.Math.Phys. 46, 206 (1976)]"
    }

@article{Mathur:2005zp,
    author = "Mathur, Samir D.",
    editor = "Kiritsis, E.",
    title = "{The Fuzzball proposal for black holes: An Elementary review}",
    eprint = "hep-th/0502050",
    archivePrefix = "arXiv",
    doi = "10.1002/prop.200410203",
    journal = "Fortsch. Phys.",
    volume = "53",
    pages = "793--827",
    year = "2005"
}

@article{Lunin:2001jy,
    author = "Lunin, Oleg and Mathur, Samir D.",
    title = "{AdS / CFT duality and the black hole information paradox}",
    eprint = "hep-th/0109154",
    archivePrefix = "arXiv",
    reportNumber = "OHSTPY-HEP-T-01-019",
    doi = "10.1016/S0550-3213(01)00620-4",
    journal = "Nucl. Phys. B",
    volume = "623",
    pages = "342--394",
    year = "2002"
}

@article{Kanitscheider:2007wq,
    author = "Kanitscheider, Ingmar and Skenderis, Kostas and Taylor, Marika",
    title = "{Fuzzballs with internal excitations}",
    eprint = "0704.0690",
    archivePrefix = "arXiv",
    primaryClass = "hep-th",
    reportNumber = "ITFA-2007-09",
    doi = "10.1088/1126-6708/2007/06/056",
    journal = "JHEP",
    volume = "06",
    pages = "056",
    year = "2007"
}

@article{Lunin:2002iz,
    author = "Lunin, Oleg and Maldacena, Juan Martin and Maoz, Liat",
    title = "{Gravity solutions for the D1-D5 system with angular momentum}",
    eprint = "hep-th/0212210",
    archivePrefix = "arXiv",
    month = "12",
    year = "2002"
}

@article{Mathur:1997wb,
    author = "Mathur, Samir D.",
    title = "{Emission rates, the correspondence principle and the information paradox}",
    eprint = "hep-th/9706151",
    archivePrefix = "arXiv",
    reportNumber = "MIT-CTP-2650",
    doi = "10.1016/S0550-3213(98)00336-8",
    journal = "Nucl. Phys. B",
    volume = "529",
    pages = "295--320",
    year = "1998"
}

@article{Guo:2017jmi,
    author = "Guo, Bin and Hampton, Shaun and Mathur, Samir D.",
    title = "{Can we observe fuzzballs or firewalls?}",
    eprint = "1711.01617",
    archivePrefix = "arXiv",
    primaryClass = "hep-th",
    doi = "10.1007/JHEP07(2018)162",
    journal = "JHEP",
    volume = "07",
    pages = "162",
    year = "2018"
}

@article{Bena:2017xbt,
    author = "Bena, Iosif and Giusto, Stefano and Martinec, Emil J. and Russo, Rodolfo and Shigemori, Masaki and Turton, David and Warner, Nicholas P.",
    title = "{Asymptotically-flat supergravity solutions deep inside the black-hole regime}",
    eprint = "1711.10474",
    archivePrefix = "arXiv",
    primaryClass = "hep-th",
    reportNumber = "IPHT-T17-135, QMUL-PH-17-26, YITP-17-127",
    doi = "10.1007/JHEP02(2018)014",
    journal = "JHEP",
    volume = "02",
    pages = "014",
    year = "2018"
}

@article{Belinskii:1972sg,
    author = "Belinskii, V. A. and Lifshitz, E. M. and Khalatnikov, I. M.",
    title = "{Construction of a General Cosmological Solution of the Einstein Equation with a Time Singularity}",
    journal = "Zh. Eksp. Teor. Fiz.",
    volume = "62",
    number = "5",
    pages = "1606--1613",
    year = "1972",
    note = "[Erratum: Zh.Eksp.Teor.Fiz. 68, (1975), Erratum: Sov.Phys.JETP 41, (1975)]"
}

@article{Candelas:1980zt,
    author = "Candelas, P.",
    title = "{Vacuum Polarization in Schwarzschild Space-Time}",
    doi = "10.1103/PhysRevD.21.2185",
    journal = "Phys. Rev. D",
    volume = "21",
    pages = "2185--2202",
    year = "1980"
}

@article{Cardoso:2019rvt,
    author = {Cardoso, Vitor and Pani, Paolo},
    title = {Testing the nature of dark compact objects:
             a status report},
    journal = {Living Rev. Relativ.},
    volume = {22},
    number = {1},
    pages = {4},
    year = {2019},
    doi = {10.1007/s41114-019-0020-4},
    eprint = {1904.05363},
    archivePrefix = {arXiv},
    primaryClass = {gr-qc}
}

@article{Carballo-Rubio:2018bmu,
    author = {Carballo-Rubio, Ra{\'u}l and
              Di Filippo, Francesco and
              Liberati, Stefano and
              Visser, Matt},
    title = {Phenomenological aspects of black holes
             beyond general relativity},
    journal = {Phys. Rev. D},
    volume = {98},
    number = {12},
    pages = {124009},
    year = {2018},
    doi = {10.1103/PhysRevD.98.124009},
    eprint = {1809.08238},
    archivePrefix = {arXiv},
    primaryClass = {gr-qc}
}

@article{DeLaurentisPani:2025,
    author = {De Laurentis, Mariafelicia and Pani, Paolo},
    title = {Testing the nature of compact objects
             and the black hole paradigm},
    journal = {Gen. Relativ. Gravit.},
    volume = {57},
    pages = {39},
    year = {2025},
    doi = {10.1007/s10714-025-03361-w}
}

@article{StromingerVafa1996,
    author = {Strominger, Andrew and Vafa, Cumrun},
    title = {Microscopic origin of the {Bekenstein-Hawking} entropy},
    journal = {Phys. Lett. B},
    volume = {379},
    pages = {99--104},
    year = {1996},
    doi = {10.1016/0370-2693(96)00345-0},
    eprint = {hep-th/9601029},
    archivePrefix = {arXiv}
}

@article{DasMathur1996,
    author = {Das, Sumit R. and Mathur, Samir D.},
    title = {Comparing decay rates for black holes and {D-branes}},
    journal = {Nucl. Phys. B},
    volume = {478},
    pages = {561--576},
    year = {1996},
    doi = {10.1016/0550-3213(96)00453-1},
    eprint = {hep-th/9606185},
    archivePrefix = {arXiv}
}

@article{MaldacenaStrominger1997,
    author = {Maldacena, Juan and Strominger, Andrew},
    title = {Black hole greybody factors and {D-brane} spectroscopy},
    journal = {Phys. Rev. D},
    volume = {55},
    pages = {861--870},
    year = {1997},
    doi = {10.1103/PhysRevD.55.861},
    eprint = {hep-th/9609026},
    archivePrefix = {arXiv}
}

@article{Buchdahl1959,
    author = {Buchdahl, H. A.},
    title = {General Relativistic Fluid Spheres},
    journal = {Phys. Rev.},
    volume = {116},
    number = {4},
    pages = {1027--1034},
    year = {1959},
    doi = {10.1103/PhysRev.116.1027}
}

@article{BKL1970,
    author = {Belinskii, V. A. and Khalatnikov, I. M.
              and Lifshitz, E. M.},
    title = {Oscillatory approach to a singular point
             in the relativistic cosmology},
    journal = {Adv. Phys.},
    volume = {19},
    pages = {525--573},
    year = {1970},
    doi = {10.1080/00018737000101171}
}

@article{BKL1982,
    author = {Belinskii, V. A. and Khalatnikov, I. M.
              and Lifshitz, E. M.},
    title = {A general solution of the {Einstein}
             equations with a time singularity},
    journal = {Adv. Phys.},
    volume = {31},
    pages = {639--667},
    year = {1982},
    doi = {10.1080/00018738200101428}
}

@article{DamourHenneauxNicolai2003,
    author = {Damour, Thibault and Henneaux, Marc
              and Nicolai, Hermann},
    title = {Cosmological billiards},
    journal = {Class. Quant. Grav.},
    volume = {20},
    pages = {R145--R200},
    year = {2003},
    doi = {10.1088/0264-9381/20/9/201},
    eprint = {hep-th/0212256},
    archivePrefix = {arXiv}
}

@article{DamourHenneaux2000,
    author = {Damour, Thibault and Henneaux, Marc},
    title = {Chaos in superstring cosmology},
    journal = {Phys. Rev. Lett.},
    volume = {85},
    pages = {920--923},
    year = {2000},
    doi = {10.1103/PhysRevLett.85.920},
    eprint = {hep-th/0003139},
    archivePrefix = {arXiv}
}

@article{DamourHenneaux2001,
    author = {Damour, Thibault and Henneaux, Marc},
    title = {{$E_{10}$}, {$BE_{10}$} and arithmetical
             chaos in superstring cosmology},
    journal = {Phys. Rev. Lett.},
    volume = {86},
    pages = {4749--4752},
    year = {2001},
    doi = {10.1103/PhysRevLett.86.4749},
    eprint = {hep-th/0012172},
    archivePrefix = {arXiv}
}

@article{DamourHenneauxJuliaNicolai2001,
    author = {Damour, Thibault and Henneaux, Marc
              and Julia, Bernard and Nicolai, Hermann},
    title = {Hyperbolic {Kac-Moody} algebras and chaos
             in {Kaluza-Klein} models},
    journal = {Phys. Lett. B},
    volume = {509},
    pages = {323--330},
    year = {2001},
    doi = {10.1016/S0370-2693(01)00498-1},
    eprint = {hep-th/0103094},
    archivePrefix = {arXiv}
}

@article{HenneauxPerssonSpindel2008,
    author = {Henneaux, Marc and Persson, Daniel
              and Spindel, Philippe},
    title = {Spacelike singularities and hidden
             symmetries of gravity},
    journal = {Living Rev. Relativ.},
    volume = {11},
    pages = {1},
    year = {2008},
    doi = {10.12942/lrr-2008-1},
    eprint = {0710.1818},
    archivePrefix = {arXiv},
    primaryClass = {hep-th}
}

@article{ShaghoulianWang2016,
    author = {Shaghoulian, Edgar and Wang, Huajia},
    title = {Timelike {BKL} singularities and chaos
             in {AdS/CFT}},
    journal = {Class. Quant. Grav.},
    volume = {33},
    pages = {125020},
    year = {2016},
    doi = {10.1088/0264-9381/33/12/125020},
    eprint = {1601.02599},
    archivePrefix = {arXiv},
    primaryClass = {hep-th}
}

@article{Parnovsky1980,
    author = {Parnovsky, S. L.},
    title = {Gravitation fields near the naked
             singularities of the general type},
    journal = {Physica A},
    volume = {104},
    pages = {210--222},
    year = {1980},
    doi = {10.1016/0378-4371(80)90082-5}
}

@article{Klinger2016,
    author = {Klinger, Paul},
    title = {Timelike singularities and Hamiltonian
             cosmological billiards},
    journal = {Class. Quant. Grav.},
    volume = {33},
    pages = {117002},
    year = {2016},
    doi = {10.1088/0264-9381/33/11/117002},
    eprint = {1512.03302},
    archivePrefix = {arXiv},
    primaryClass = {gr-qc}
}

@article{ParnovskyPiechocki2017,
    author = {Parnovsky, S. L. and Piechocki, W.},
    title = {Classical dynamics of the {Bianchi IX}
             model with timelike singularity},
    journal = {Gen. Rel. Grav.},
    volume = {49},
    pages = {87},
    year = {2017},
    doi = {10.1007/s10714-017-2249-0},
    eprint = {1605.03696},
    archivePrefix = {arXiv},
    primaryClass = {gr-qc}
}

@article{Parnovsky1990,
    author = {Parnovsky, S. L.},
    title = {A general solution of gravitational
             equations near their singularities},
    journal = {Class. Quant. Grav.},
    volume = {7},
    pages = {571--575},
    year = {1990},
    doi = {10.1088/0264-9381/7/4/008}
}

@article{Parnovsky2012,
    author = {Parnovsky, Serge L.},
    title = {Time-like singularities in General Relativity},
    year = {2012},
    eprint = {1209.3499},
    archivePrefix = {arXiv},
    primaryClass = {gr-qc}
}

@article{DeClerckHartnollSantos2024,
    author = {De Clerck, Marine and Hartnoll, Sean A.
              and Santos, Jorge E.},
    title = {Mixmaster chaos in an {AdS} black hole interior},
    journal = {JHEP},
    volume = {07},
    pages = {202},
    year = {2024},
    doi = {10.1007/JHEP07(2024)202},
    eprint = {2312.11622},
    archivePrefix = {arXiv}
}

@article{HartnollNeogi2023,
    author = {Hartnoll, Sean A. and Neogi, Navonil},
    title = {{AdS} black holes with a bouncing interior},
    journal = {SciPost Phys.},
    volume = {14},
    pages = {074},
    year = {2023},
    doi = {10.21468/SciPostPhys.14.4.074},
    eprint = {2209.12999},
    archivePrefix = {arXiv}
}

@article{FrenkelHartnollKruthoffShi2020,
    author = {Frenkel, Alexander and Hartnoll, Sean A.
              and Kruthoff, Jorrit and Shi, Zhengyan D.},
    title = {Holographic flows from {CFT} to the
             {Kasner} universe},
    journal = {JHEP},
    volume = {08},
    pages = {003},
    year = {2020},
    doi = {10.1007/JHEP08(2020)003},
    eprint = {2004.01192},
    archivePrefix = {arXiv}
}

@article{DeClerckHartnollYang2025,
    author = {De Clerck, Marine and Hartnoll, Sean A.
              and Yang, Ming},
    title = {{Wheeler-DeWitt} wavefunctions for 5d {BKL}
             dynamics, automorphic {L}-functions
             and complex primon gases},
    journal = {JHEP},
    volume = {11},
    pages = {160},
    year = {2025},
    doi = {10.1007/JHEP11(2025)160},
    eprint = {2507.08788},
    archivePrefix = {arXiv}
}

@article{DemaretHenneauxSpindel1985,
    author = {Demaret, J. and Henneaux, M.
              and Spindel, P.},
    title = {Nonoscillatory behaviour in vacuum
             {Kaluza-Klein} cosmologies},
    journal = {Phys. Lett. B},
    volume = {164},
    pages = {27--30},
    year = {1985},
    doi = {10.1016/0370-2693(85)90024-3}
}

@article{ChowdhuryMathur2008a,
    author = {Chowdhury, Borun D. and Mathur, Samir D.},
    title = {Radiation from the non-extremal fuzzball},
    journal = {Class. Quant. Grav.},
    volume = {25},
    pages = {135005},
    year = {2008},
    doi = {10.1088/0264-9381/25/13/135005},
    eprint = {0711.4817},
    archivePrefix = {arXiv},
    primaryClass = {hep-th}
}

@article{ChowdhuryMathur2008b,
    author = {Chowdhury, Borun D. and Mathur, Samir D.},
    title = {Pair creation in non-extremal fuzzball geometries},
    journal = {Class. Quant. Grav.},
    volume = {25},
    pages = {225021},
    year = {2008},
    doi = {10.1088/0264-9381/25/22/225021},
    eprint = {0806.2309},
    archivePrefix = {arXiv},
    primaryClass = {hep-th}
}

@article{ChowdhuryMathur2009,
    author = {Chowdhury, Borun D. and Mathur, Samir D.},
    title = {Non-extremal fuzzballs and ergoregion emission},
    journal = {Class. Quant. Grav.},
    volume = {26},
    pages = {035006},
    year = {2009},
    doi = {10.1088/0264-9381/26/3/035006},
    eprint = {0810.2951},
    archivePrefix = {arXiv},
    primaryClass = {hep-th}
}

@article{ChakrabartyTurtonVirmani2015,
    author = {Chakrabarty, Bidisha and Turton, David
              and Virmani, Amitabh},
    title = {Holographic description of non-supersymmetric
             orbifolded {D1-D5-P} solutions},
    journal = {JHEP},
    volume = {11},
    pages = {063},
    year = {2015},
    doi = {10.1007/JHEP11(2015)063},
    eprint = {1508.01231},
    archivePrefix = {arXiv},
    primaryClass = {hep-th}
}

@article{Shenker:2013pqa,
    author = "Shenker, Stephen H. and Stanford, Douglas",
    title = "{Black holes and the butterfly effect}",
    eprint = "1306.0622",
    archivePrefix = "arXiv",
    primaryClass = "hep-th",
    reportNumber = "SU-ITP-13-08",
    doi = "10.1007/JHEP03(2014)067",
    journal = "JHEP",
    volume = "03",
    pages = "067",
    year = "2014"
}

@article{Zipoy:1966,
    author  = {Zipoy, D. M.},
    title   = {Topology of Some Spheroidal Metrics},
    journal = {J. Math. Phys.},
    volume  = {7},
    pages   = {1137--1143},
    year    = {1966},
    doi     = {10.1063/1.1705005}
}

@article{Voorhees:1970,
    author  = {Voorhees, B. H.},
    title   = {Static Axially Symmetric Gravitational Fields},
    journal = {Phys. Rev. D},
    volume  = {2},
    pages   = {2119--2122},
    year    = {1970},
    doi     = {10.1103/PhysRevD.2.2119}
}

@article{Quevedo:2010ii,
    author        = {Quevedo, Hernando},
    title         = {Mass Quadrupole as a Source of Naked Singularities},
    journal       = {Int. J. Mod. Phys. D},
    volume        = {20},
    pages         = {1779--1787},
    year          = {2011},
    doi           = {10.1142/S0218271811019852},
    eprint        = {1012.4030},
    archivePrefix = {arXiv},
    primaryClass  = {gr-qc}
}

@article{Belinskii:1971Rotation,
    author = {Belinskii, V. A. and Lifshitz, E. M.
              and Khalatnikov, I. M.},
    title = {The oscillatory mode of approach to a
             singularity in homogeneous cosmological
             models with rotating axes},
    journal = {Sov. Phys. JETP},
    volume = {33},
    pages = {1061--1066},
    year = {1971}
}

@article{Ryan:1972BKL,
    author = {Ryan, Michael P.},
    title = {The oscillatory regime near the singularity
             in Bianchi-type IX universes},
    journal = {Annals Phys.},
    volume = {70},
    pages = {301--322},
    year = {1972},
    doi = {10.1016/0003-4916(72)90269-2}
}

@article{Kiefer:2018BKL,
    author = {Kiefer, Claus and Kwidzinski, Nick
              and Piechocki, Wodzimierz},
    title = {On the dynamics of the general Bianchi IX
             spacetime near the singularity},
    journal = {Eur. Phys. J. C},
    volume = {78},
    pages = {691},
    year = {2018},
    doi = {10.1140/epjc/s10052-018-6155-8},
    eprint = {1807.06261},
    archivePrefix = {arXiv},
    primaryClass = {gr-qc}
}

@article{Garfinkle2004,
    author = {Garfinkle, David},
    title = {Numerical simulations of generic singularities},
    journal = {Phys. Rev. Lett.},
    volume = {93},
    pages = {161101},
    year = {2004},
    doi = {10.1103/PhysRevLett.93.161101},
    eprint = {gr-qc/0312117},
    archivePrefix = {arXiv}
}

@article{BergerEtAl1998,
    author = {Berger, Beverly K. and Garfinkle, David
              and Isenberg, James and Moncrief, Vincent
              and Weaver, Marsha},
    title = {The singularity in generic gravitational collapse
             is spacelike, local, and oscillatory},
    journal = {Mod. Phys. Lett. A},
    volume = {13},
    pages = {1565--1573},
    year = {1998},
    eprint = {gr-qc/9805063},
    archivePrefix = {arXiv}
}

@article{BergerIsenbergWeaver2001,
    author = {Berger, Beverly K. and Isenberg, James
              and Weaver, Marsha},
    title = {Oscillatory approach to the singularity
             in vacuum spacetimes with {$T^2$} isometry},
    journal = {Phys. Rev. D},
    volume = {64},
    pages = {084006},
    year = {2001},
    doi = {10.1103/PhysRevD.64.084006}
}

@article{UgglaEtAl2003,
    author = {Uggla, Claes and van Elst, Henk
              and Wainwright, John and Ellis, George F. R.},
    title = {The past attractor in inhomogeneous cosmology},
    journal = {Phys. Rev. D},
    volume = {68},
    pages = {103502},
    year = {2003},
    doi = {10.1103/PhysRevD.68.103502},
    eprint = {gr-qc/0304002},
    archivePrefix = {arXiv}
}

@article{AshtekarHendersonSloan2011,
    author = {Ashtekar, Abhay and Henderson, Adam
              and Sloan, David},
    title = {Hamiltonian formulation of the
             {Belinskii-Khalatnikov-Lifshitz} conjecture},
    journal = {Phys. Rev. D},
    volume = {83},
    pages = {084024},
    year = {2011},
    doi = {10.1103/PhysRevD.83.084024},
    eprint = {1102.3474},
    archivePrefix = {arXiv},
    primaryClass = {gr-qc}
}

@article{Ringstrom2001,
    author = {Ringstr{\"o}m, Hans},
    title = {The {Bianchi IX} attractor},
    journal = {Ann. Henri Poincare},
    volume = {2},
    pages = {405--500},
    year = {2001},
    doi = {10.1007/PL00001041},
    eprint = {gr-qc/0006035},
    archivePrefix = {arXiv}
}

@misc{ReitererTrubowitz2010,
    author = {Reiterer, Michael and Trubowitz, Eugene},
    title = {The {BKL} Conjectures for Spatially
             Homogeneous Spacetimes},
    year = {2010},
    eprint = {1005.4908},
    archivePrefix = {arXiv},
    primaryClass = {gr-qc},
    howpublished = {arXiv:1005.4908 [gr-qc]}
}

@misc{Brehm2016,
    author = {Brehm, Bernhard},
    title = {{Bianchi VIII and IX} vacuum cosmologies:
             Almost every solution forms particle
             horizons and converges to the
             {Mixmaster} attractor},
    year = {2016},
    eprint = {1606.08058},
    archivePrefix = {arXiv},
    primaryClass = {gr-qc},
    howpublished = {arXiv:1606.08058 [gr-qc]}
}

@article{Ringstrom2025,
    author = {Ringstr{\"o}m, Hans},
    title = {Cosmology, the big bang and the {BKL} conjecture},
    journal = {C. R. Mecanique},
    volume = {353},
    pages = {53--78},
    year = {2025},
    doi = {10.5802/crmeca.277}
}

@article{Berger2002,
    author = {Berger, Beverly K.},
    title = {Numerical approaches to spacetime singularities},
    journal = {Living Rev. Relativ.},
    volume = {5},
    pages = {1},
    year = {2002},
    doi = {10.12942/lrr-2002-1}
}

@article{BelinskiiKhalatnikov1973,
    author = {Belinskii, V. A. and Khalatnikov, I. M.},
    title = {Effect of scalar and vector fields on the
             nature of the cosmological singularity},
    journal = {Sov. Phys. JETP},
    volume = {36},
    pages = {591--597},
    year = {1973}
}

@article{AnderssonRendall2001,
    author = {Andersson, Lars and Rendall, Alan D.},
    title = {Quiescent cosmological singularities},
    journal = {Commun. Math. Phys.},
    volume = {218},
    pages = {479--511},
    year = {2001},
    doi = {10.1007/s002200100406},
    eprint = {gr-qc/0001047},
    archivePrefix = {arXiv}
}

@article{Damour:2009,
  author        = {Damour, Thibault and Hillmann, Christian},
  title         = {Fermionic Kac-Moody Billiards and
                   Supergravity},
  journal       = {JHEP},
  volume        = {08},
  pages         = {100},
  year          = {2009},
  eprint        = {0906.3116},
  archivePrefix = {arXiv},
  primaryClass  = {hep-th},
  doi           = {10.1088/1126-6708/2009/08/100}
}

@article{Maldacena:2000dr,
    author = "Maldacena, Juan Martin and Maoz, Liat",
    title = "{Desingularization by rotation}",
    eprint = "hep-th/0012025",
    archivePrefix = "arXiv",
    doi = "10.1088/1126-6708/2002/12/055",
    journal = "JHEP",
    volume = "12",
    pages = "055",
    year = "2002"
}

@article{Lunin:2001fv,
    author = "Lunin, Oleg and Mathur, Samir D.",
    title = "{Metric of the multiply wound rotating string}",
    eprint = "hep-th/0105136",
    archivePrefix = "arXiv",
    reportNumber = "OHSTPY-HEP-T-01-014",
    doi = "10.1016/S0550-3213(01)00321-2",
    journal = "Nucl. Phys. B",
    volume = "610",
    pages = "49--76",
    year = "2001"
}

@article{Jejjala:2005yu,
    author = "Jejjala, Vishnu and Madden, Owen and Ross, Simon F. and Titchener, Georgina",
    title = "{Non-supersymmetric smooth geometries and D1-D5-P bound states}",
    eprint = "hep-th/0504181",
    archivePrefix = "arXiv",
    reportNumber = "DCPT-05-17",
    doi = "10.1103/PhysRevD.71.124030",
    journal = "Phys. Rev. D",
    volume = "71",
    pages = "124030",
    year = "2005"
}

@article{Kachru:2003aw,
    author = "Kachru, Shamit and Kallosh, Renata and Linde, Andrei D. and Trivedi, Sandip P.",
    title = "{De Sitter vacua in string theory}",
    eprint = "hep-th/0301240",
    archivePrefix = "arXiv",
    reportNumber = "SLAC-PUB-9630, SU-ITP-03-01, TIFR-TH-03-03",
    doi = "10.1103/PhysRevD.68.046005",
    journal = "Phys. Rev. D",
    volume = "68",
    pages = "046005",
    year = "2003"
}

@article{Kachru:2003sx,
    author = "Kachru, Shamit and Kallosh, Renata and Linde, Andrei D. and Maldacena, Juan Martin and McAllister, Liam P. and Trivedi, Sandip P.",
    title = "{Towards inflation in string theory}",
    eprint = "hep-th/0308055",
    archivePrefix = "arXiv",
    reportNumber = "SLAC-PUB-9669, SU-ITP-03-18, TIFR-TH-03-06",
    doi = "10.1088/1475-7516/2003/10/013",
    journal = "JCAP",
    volume = "10",
    pages = "013",
    year = "2003"
}

@article{Misner:1969hg,
    author  = "Misner, Charles W.",
    title   = "{Mixmaster Universe}",
    journal = "Phys. Rev. Lett.",
    volume  = "22",
    pages   = "1071--1074",
    year    = "1969",
    doi     = "10.1103/PhysRevLett.22.1071"
}

@article{Page:1976df,
    author  = "Page, Don N.",
    title   = "{Particle emission rates from a black hole:
               Massless particles from an uncharged,
               nonrotating hole}",
    journal = "Phys. Rev. D",
    volume  = "13",
    pages   = "198--206",
    year    = "1976",
    doi     = "10.1103/PhysRevD.13.198"
}

@article{Unruh:1976fm,
    author  = "Unruh, W. G.",
    title   = "{Absorption cross section of small black holes}",
    journal = "Phys. Rev. D",
    volume  = "14",
    pages   = "3251--3259",
    year    = "1976",
    doi     = "10.1103/PhysRevD.14.3251"
}

@misc{FarajiMathur2026ECO,
  author = {Faraji, Shokoufe and Mathur, Samir D.},
  title = {Approaching the surface of an {Exotic Compact Object}},
  year = {2026},
  eprint = {2605.20013},
  archivePrefix = {arXiv},
  url = {https://arxiv.org/abs/2605.20013}
}

@misc{HennigarPatra2026,
  author = {Hennigar, Robie A. and Patra, Ayan K.},
  title = {Chaotic singularities inside vacuum black holes},
  year = {2026},
  eprint = {2611.33287},
  archivePrefix = {arXiv},
  url = {https://arxiv.org/abs/2611.33287}
}

@article{AzregAinouClement1996,
  author = {Azreg-A{\"i}nou, Mustapha and Cl{\'e}ment, G{\'e}rard},
  title = {{Kaluza--Klein} and {Gauss--Bonnet} cosmic strings},
  journal = {Class. Quantum Grav.},
  volume = {13},
  pages = {2635--2650},
  year = {1996},
  doi = {10.1088/0264-9381/13/10/004},
  eprint = {gr-qc/9603059},
  archivePrefix = {arXiv}
}

@incollection{Petrov1962,
  author = {Petrov, A. Z.},
  title = {Gravitational field geometry as the geometry of automorphisms},
  booktitle = {Recent Developments in General Relativity},
  publisher = {Pergamon Press},
  address = {Oxford},
  year = {1962}
}

@article{GibbonsGielen2008,
  author = {Gibbons, Gary W. and Gielen, Steffen},
  title = {The {Petrov} and {Kaigorodov--Ozsv{\'a}th} solutions: spacetime as a group manifold},
  journal = {Class. Quantum Grav.},
  volume = {25},
  pages = {165009},
  year = {2008},
  doi = {10.1088/0264-9381/25/16/165009},
  eprint = {0802.4082},
  archivePrefix = {arXiv},
  primaryClass = {gr-qc}
}

@phdthesis{Klinger2018Thesis,
  author = {Klinger, Paul},
  title = {Asymptotic problems in non-spatially symmetric spacetimes},
  school = {University of Vienna},
  year = {2018},
  url = {https://paulklinger.com/thesis.pdf},
  note = {See Sec.~6.1}
}

@article{RaposoPaniEmparan2019,
  author = {Raposo, Guilherme and Pani, Paolo and Emparan, Roberto},
  title = {Exotic compact objects with soft hair},
  journal = {Phys. Rev. D},
  volume = {99},
  pages = {104050},
  year = {2019},
  doi = {10.1103/PhysRevD.99.104050},
  eprint = {1812.07615},
  archivePrefix = {arXiv},
  primaryClass = {gr-qc}
}

@article{Dienes2002,
  author = {Dienes, Keith R.},
  title = {Shape versus volume: Making large flat extra dimensions invisible},
  journal = {Phys. Rev. Lett.},
  volume = {88},
  pages = {011601},
  year = {2002},
  doi = {10.1103/PhysRevLett.88.011601},
  eprint = {hep-ph/0108115},
  archivePrefix = {arXiv}
}

@article{Dani1985,
  author = {Dani, S. G.},
  title = {Divergent trajectories of flows on homogeneous spaces and {Diophantine} approximation},
  journal = {J. Reine Angew. Math.},
  volume = {359},
  pages = {55--89},
  year = {1985}
}

@article{Bah:2022yji,
    author = "Bah, Ibrahima and Heidmann, Pierre and Weck, Peter",
    title = "{Schwarzschild-like topological solitons}",
    eprint = "2203.12625",
    archivePrefix = "arXiv",
    primaryClass = "hep-th",
    doi = "10.1007/JHEP08(2022)269",
    journal = "JHEP",
    volume = "08",
    pages = "269",
    year = "2022"
}

@article{Bah:2021owp,
    author = "Bah, Ibrahima and Heidmann, Pierre",
    title = "{Smooth bubbling geometries without supersymmetry}",
    eprint = "2106.05118",
    archivePrefix = "arXiv",
    primaryClass = "hep-th",
    doi = "10.1007/JHEP09(2021)128",
    journal = "JHEP",
    volume = "09",
    pages = "128",
    year = "2021"
}

@article{Heidmann:2022ehn,
    author = "Heidmann, Pierre and Bah, Ibrahima and Berti, Emanuele",
    title = "{Imaging topological solitons: The microstructure behind the shadow}",
    eprint = "2212.06837",
    archivePrefix = "arXiv",
    primaryClass = "gr-qc",
    doi = "10.1103/PhysRevD.107.084042",
    journal = "Phys. Rev. D",
    volume = "107",
    number = "8",
    pages = "084042",
    year = "2023"
}

@article{Heidmann:2025yzd,
    author = "Heidmann, Pierre and Patashuri, Gela",
    title = "{Tidal disruption in topological solitons and the emergence of an effective horizon}",
    eprint = "2506.05463",
    archivePrefix = "arXiv",
    primaryClass = "hep-th",
    doi = "10.1103/k1br-81hm",
    journal = "Phys. Rev. D",
    volume = "112",
    number = "6",
    pages = "066020",
    year = "2025"
}

@article{Mathur:2016ffb,
    author = "Mathur, Samir D.",
    title = "{What prevents gravitational collapse in string theory?}",
    eprint = "1609.05222",
    archivePrefix = "arXiv",
    primaryClass = "hep-th",
    doi = "10.1142/S0218271816440181",
    journal = "Int. J. Mod. Phys. D",
    volume = "25",
    number = "12",
    pages = "1644018",
    year = "2016"
}

@article{Rohm:1983aq,
    author = "Rohm, Ryan",
    title = "{Spontaneous Supersymmetry Breaking in Supersymmetric String Theories}",
    reportNumber = "Print-83-0932 (PRINCETON)",
    doi = "10.1016/0550-3213(84)90007-5",
    journal = "Nucl. Phys. B",
    volume = "237",
    pages = "553--572",
    year = "1984"
}

\end{document}